\documentclass[12pt]{article}
\usepackage[a4paper,margin=0.8in]{geometry}

\usepackage[round]{natbib}

\usepackage{xcolor}
\usepackage{amsmath}
\usepackage{amssymb}
\usepackage{amsthm}
\usepackage{mathtools}
\DeclarePairedDelimiter{\norm}{\lVert}{\rVert}
\usepackage{algorithm}
\usepackage{algpseudocode}
\newtheorem{theorem}{Theorem}
\usepackage[colorlinks=true,linkcolor=blue,citecolor=blue,urlcolor=blue]{hyperref} 
\usepackage{cleveref}
\usepackage{graphicx}
\usepackage{subcaption}
\usepackage{booktabs} 
\usepackage{arydshln}
\usepackage{enumitem} 

\usepackage{authblk}

\definecolor{outerline}{HTML}{4A5568}
\definecolor{sieveone}{HTML}{174A7E}
\definecolor{sievetwo}{HTML}{2B78B8}
\definecolor{sievethree}{HTML}{7DB7DD}

\crefname{appendix}{appendix}{appendices}
\Crefname{appendix}{Appendix}{Appendices}

\definecolor{darkgreen}{HTML}{005500}
\definecolor{brightgreen}{HTML}{00A800}
\definecolor{lightgreengrey}{HTML}{9EB8A0}
\definecolor{mint}{HTML}{ADEBC8}
\definecolor{steelblue}{HTML}{3776ab}
\definecolor{grey}{HTML}{808080}
\definecolor{greengrey}{HTML}{6C936C}
\definecolor{lightgreengrey}{HTML}{9EB8A0}
\definecolor{bluemint}{HTML}{ADEBDC}
\definecolor{lightgreyblue}{HTML}{9dc3c2}
\definecolor{darkgreyblue}{HTML}{4d7298}
\definecolor{palered}{HTML}{F4A6A6}

\newcommand{\paramdim}{d_\Theta}

\newcommand{\trueprior}{\Pi_\text{ref}}
\newcommand{\truepriordensity}{\pi_\text{ref}}
\newcommand{\candidateprior}{\Pi}

\newcommand{\approxprior}{\Pi_K}
\newcommand{\trueposterior}{\tilde{\Pi}_\text{ref}}
\newcommand{\FD}{\mathrm{FD}}

\newtheorem{proposition}{Proposition}

\newtheorem{assumption}{Assumption}
\newtheorem{lemma}{Lemma}
\newtheorem{definition}{Definition}

\DeclareMathOperator*{\op}{op}

\title{FDsens+: Tractable Bayesian global sensitivity with nonparametric neighbourhoods}
\author[1]{Arina Odnoblyudova\thanks{Corresponding author: arina.odnoblyudova.24@ucl.ac.uk}}
\author[1]{Charita Dellaporta}
\author[1]{Fran\c{c}ois-Xavier Briol}
\affil[1]{Department of Statistical Science, University College London}

\begin{document}

\date{\vspace{-6ex}}

\maketitle

\begin{abstract}
    Assessing the sensitivity of posterior inferences to the prior is central to the Bayesian workflow, yet it is often neglected due to its computational cost. \Citet{Odnoblyudova2026} recently introduced \texttt{FDsens}, a Bayesian global sensitivity measure based on the Fisher divergence and whose computational cost is typically negligible relative to that of running Markov chain Monte Carlo. 
    However, their approach is limited to priors within a parametric family.
    In this paper, we propose \texttt{FDsens+}, a generalisation that substantially broadens this framework by allowing candidate priors to lie within a divergence ball around a reference prior, thereby enabling more flexible sensitivity analysis.
    Crucially, the proposed method retains many of the computational benefits of the original approach, making it practical for a wide range of modern applications. 
\end{abstract}


\section{INTRODUCTION}
In Bayesian inference, the choice of prior can substantially influence the posterior and consequently has a pronounced impact on downstream decisions,  uncertainty quantification and predictive performance \citep{gelman1996physiological, depaoli2017using, van2018prior}. 
Assessing prior sensitivity is therefore a critical component of the Bayesian workflow   \citep{gelman2013bayesian,depaoli2020importance}. This is the remit of Bayesian sensitivity analysis, within which global sensitivity analysis is seen as the gold standard  \citep{berger1986robust, berger1990robust, moreno2000global}. Global sensitivity analysis evaluates the maximal variation of a posterior quantity of interest over a neighbourhood of plausible alternative priors. 

Despite being first proposed over 40 years ago, Bayesian global sensitivity analysis \emph{is rarely used in practice} due to its substantial computational cost. Indeed, it typically requires expensive Monte Carlo methods to repeatedly estimate the sensitivity measure, along with numerical optimisation routines to solve challenging non-convex problems \citep{kurtek2015bayesian, ghaderinezhad2022wasserstein, mingo2026bayesian, ho2023global}. As a result, global sensitivity analysis becomes particularly demanding for posteriors in mid- to high-dimensions, where the cost can far exceed that of the original Bayesian analysis. Furthermore, whilst this lack of tractable Bayesian sensitivity tools has long been a problem, it is becoming ever more so due to the increasing prevalence of agentic AI tools automating statistical analysis and probabilistic machine learning.

\begin{figure}[t!]
    \centering
\includegraphics[width=0.75\linewidth]{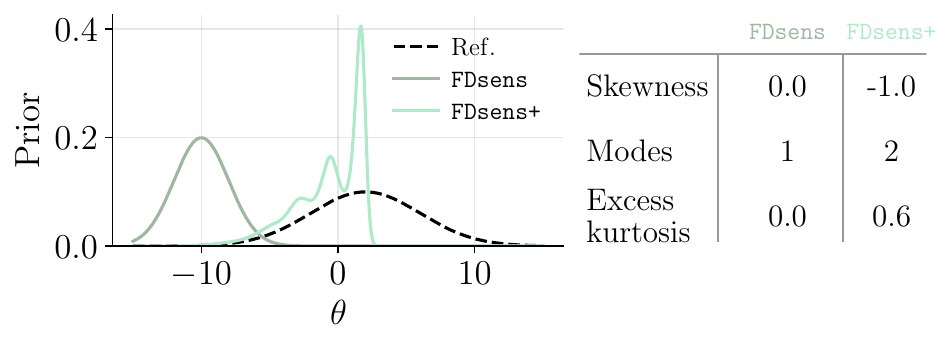}  
    \caption{Worst-case priors  for a Gaussian location model. \texttt{FDsens} with a Gaussian prior family is not able to detect the potential impact of skewness, but this is straightforwardly captured by \texttt{FDsens+}.}
\label{fig:gaussian_1d_location_model_param_nonparam_skewness_comparison}
\end{figure}

\citet{Odnoblyudova2026} recently made significant progress on this challenge by introducing  \texttt{FDsens}, a global sensitivity measure based on the Fisher divergence (FD, \cite{hyvarinen2005estimation}). Rather than repeatedly running Markov chain Monte Carlo (MCMC) for different candidate priors, the method requires only a single run from a reference posterior. It accommodates complex posteriors naturally via score functions, can be estimated at a rate independent of parameter dimension, and yields a convex optimisation problem when restricted to exponential family priors. However, a key limitation remains: \texttt{FDsens} considers only sensitivity to  perturbations of prior hyperparameters.

Parametric classes of priors are popular for their interpretability and ease of elicitation \citep{berger1994overview, coolen1993imprecise,kurtek2015bayesian, ghaderinezhad2022wasserstein, mingo2026bayesian}, but the resulting sensitivity analysis depends strongly on the chosen parametrisation. For example, varying only the mean and variance within a Gaussian family cannot capture the impact of multimodality, heavy tails, or skewness; see \Cref{fig:gaussian_1d_location_model_param_nonparam_skewness_comparison} for an illustration.
This has motivated the use of nonparametric neighbourhoods \citep{sivaganesan1989ranges, basu2000bayesian}, such as Huber contamination models \citep{huber1965robust, huber1992robust} or density band models \citep{kassam1981robust, moreno1992bands}, which offer greater flexibility but make the optimisation considerably more challenging and costly. 

The goal of this paper is to extend  \texttt{FDsens} to nonparametric neighbourhoods while maintaining computational tractability. We propose \texttt{FDsens+}, which replaces parametric perturbations with a nonparametric neighbourhood defined by a ball centred at a reference prior. This ball is also constructed through an FD, which allows for a closed-form solution (\Cref{thm:exact-fd-sensitivity}). Since this solution requires quantities which may not be tractable, we also propose a sieve estimator; i.e. an estimator using a basis function expansion whose accuracy improves with the size of the expansion. 

There are several  theoretical and computational advantages to this approach.   Theoretically, we show that the sieve estimator is consistent (\Cref{prop:kef-validity-richness}) and propose an approach which aims to make our sensitivity measure conservative, in terms of \emph{controlling sensitivity within exponential family neighbourhoods} (\Cref{prop:fd-ball-controls-parametric-exp-family}) and \emph{Huber contamination neighbourhoods} (\Cref{prop:fd-ball-controls-huber}). Computationally, the resulting optimisation problem needed for the sieve estimator reduces to a quadratically constrained quadratic programming problem (\Cref{prop:quadratic-form}) that \emph{we solve through a generalised eigenvalue problem}, and our estimates \emph{converge at a Monte Carlo rate} in both the number of reference prior and reference posterior samples (\Cref{thm:finite}). These advantages are illustrated through extensive experiments on problems including time-series modelling and Bayesian deep learning, where  computational scalability and flexibility of the neighbourhood prove to be essential.

\section{BACKGROUND}

We first review Bayesian global sensitivity analysis and nonparametric neighbourhoods, then introduce \texttt{FDsens}. Our setting consists of a dataset $x_{1:n} = \{x_i\}_{i=1}^n$ in $\mathcal{X} \subseteq \mathbb{R}^{d_{\mathcal{X}}}$, with likelihood $\ell(\cdot;x_{1:n}):\Theta \to \mathbb{R}^+$, where parameters are in some continuous space $\theta \in \Theta \subseteq \mathbb{R}^{\paramdim}$. Throughout, $\mathcal{P}(\Theta)$ will denote the set of probability measures on $\Theta$. The Bayesian modeller must specify a prior  $\candidateprior \in \mathcal{P}(\Theta)$, with density $\pi$, representing initial beliefs about $\theta$.  Inference then proceeds through the posterior $\tilde{\Pi} \in \mathcal{P}(\Theta)$ with density
\begin{align} \label{eq:bayesianinference}
    \tilde{\pi} (\theta|x_{1:n}) = \frac{\ell(\theta;x_{1:n}) \pi(\theta)}{Z} \propto   \ell(\theta;x_{1:n}) \pi(\theta), 
\end{align}
where $Z$ is the normalisation constant, and $\propto$ denotes proportionality up to multiplicative constants. Our aim is to quantify the sensitivity of $\tilde{\Pi}$ to the prior $\Pi$. 

\paragraph{Sensitivity Analysis.} We consider Bayesian global sensitivity analysis as proposed by \citet{berger1982robust} and reviewed by \citet{moreno2000global}. This requires two components. The first is a quantity of interest (QoI); i.e. a functional $\rho: \mathcal{P}(\Theta) \to \mathbb{R}$. This could be a posterior expectation $\rho(\Pi) := \mathbb{E}_{\theta \sim \tilde{\Pi}}[\tau(\theta)]$ that arises for a prior $\Pi$ for some function $\tau: \Theta \to \mathbb{R}$ \citep{lavine1991sensitivity, moreno2000global, ho2023global}, or the discrepancy of a posterior to some reference posterior $\tilde{\Pi}_{\text{ref}}\in \mathcal{P}(\Theta)$; i.e.  $\rho(\Pi) := D(\tilde{\Pi}_{\text{ref}}||\tilde{\Pi})$ where $D:\mathcal{P}(\Theta)\times \mathcal{P}(\Theta) \rightarrow \mathbb{R}$ is a statistical divergence \citep{kurtek2015bayesian, ghaderinezhad2022wasserstein}. The second component is a neighbourhood of plausible priors $\mathcal{Q} \subset \mathcal{P}(\Theta)$.
Given these components, the global prior sensitivity is defined as the largest possible change in the QoI over the neighbourhood:
\begin{align}
\label{eq:posterior_imprecision}
S(\mathcal{Q}) := \sup_{\Pi \in \mathcal{Q}} \rho(\Pi) - \inf_{\Pi \in \mathcal{Q}} \rho(\Pi).
\end{align}
Finding $S(\mathcal{Q})$ is usually a challenging computational problem: it involves evaluating or approximating the QoI, and solving two  optimisation problems over a potentially large class of distributions. These challenges have significantly limited the broader adoption of global prior sensitivity analysis in practice.

\paragraph{Neighbourhood Selection.} 
A  neighbourhood can be defined by selecting a parametric class and considering perturbations of the hyperparameters:
\begin{align*}
\mathcal{Q}_{\text{param}} := \{\Pi_\eta \in \mathcal{P}(\Theta): \pi_\eta(\theta) = \pi(\theta \mid \eta),\ \eta \in \Gamma \}.
\end{align*}
For instance, \citet{Odnoblyudova2026} consider sets $\Gamma$ defined through bounded convex polytope constraints. However, such neighbourhoods restrict the analysis to sensitivity within a single parametric family of distributions, potentially missing qualitatively different forms of prior misspecification. 

The literature has therefore considered more flexible neighbourhoods, and existing approaches can be broadly categorised into two classes which differ in how they constrain deviation from some reference prior $\Pi_{\text{ref}} \in \mathcal{P}(\Theta)$.
The first, and most widely used, is the Huber contamination neighbourhood \citep{huber1992robust}
\begin{align*}
\mathcal{Q}_\text{Huber} = \Big\{ \candidateprior \in \mathcal{P}(\Theta): 
\Pi =(1-\varepsilon)\trueprior + \varepsilon U,\; U \in \mathcal{U},\; 0 \leq \varepsilon < \frac{1}{2}\Big\},
\end{align*}
where  $\varepsilon$ controls the magnitude of the deviation from $\trueprior$ and $\mathcal{U} \subseteq \mathcal{P}(\Theta)$ is a class of  contaminations \citep{berger1986robust,o1988ranges,sivaganesan1989ranges,moreno1991robust}. 

A second approach defines the neighbourhood as a divergence ball around the reference prior $\Pi_{\text{ref}}$,
\begin{align*}
    \mathcal{Q}_{\text{div}} = \left\{ \candidateprior \in \mathcal{P}(\Theta) : \mathrm{D}(\trueprior \| \Pi) \leq r \right\},
\end{align*}
where $r > 0$ is the radius. Such neighbourhoods are appealing because divergences provide global control over deviations from the reference prior, and numerous choices of divergence have been proposed \citep{gelfand1991bayesian,dey1994robust, ho2023global}.

For both classes of neighbourhood above, the main barrier to their use is computation: solving the optimisation problems in \Cref{eq:posterior_imprecision} becomes intractable beyond simple, often univariate, settings.  We will tackle this by providing a flexible neighbourhood which leads to  computationally tractable optimisation when combined with an FD sensitivity measure.

\paragraph{Prior Sensitivity with the FD.} The Fisher divergence (FD; \cite{hyvarinen2005estimation}) quantifies the discrepancy between two distributions by comparing their score functions.
\citet{Odnoblyudova2026} proposed \texttt{FDsens}, which uses the FD for sensitivity analysis:
\begin{equation}
\begin{aligned}\label{eq:FD_definition}
 \rho^{\FD}(\candidateprior) & := \mathbb{E}_{\theta \sim \trueposterior}\left[ 
        \big\| s_{\tilde{\pi}_\text{ref}}(\theta) - s_{\tilde{\pi}}(\theta)\big\|_2^2 
        \right] \\
&= \mathbb{E}_{\theta \sim \trueposterior}\left[ 
        \big\| s_{\pi_\text{ref}}(\theta) - s_{\pi}(\theta) \big\|_2^2 
        \right], 
\end{aligned}
\end{equation}
where $s_p := \nabla_\theta \log p(\theta)$ denotes the score function corresponding to some density $p$, and the equality follows since $s_{\tilde{\pi}_\text{ref}}(\theta) - s_{\tilde{\pi}}(\theta) = s_{\pi_\text{ref}}(\theta) - s_{\pi}(\theta) $ for all $\theta \in \Theta$ when the likelihoods are the same for the candidate and reference posteriors. Under mild regularity conditions (see \Cref{prop:fd-div} below), the FD is a statistical divergence and therefore $\rho^{\FD}$ can distinguish candidate priors from the reference prior $\Pi_\text{ref}$. Crucially, the FD sensitivity measure is broadly computationally tractable. It can be estimated through:
\begin{align}\label{eq:MCMC_estimator_FD}
\hat{\rho}^{\FD}_m(\Pi) &:= \frac{1}{m} \sum_{i=1}^m \left\| s_{\pi_\text{ref}}(\tilde{\theta}_i) - s_{\pi}(\tilde{\theta}_i) \right\|_2^2, 
\end{align}
where $\tilde{\theta}_1,\ldots, \tilde{\theta}_m$ are samples from an MCMC sampler targeting $\trueposterior$. Under mild assumptions, this estimator converges at a rate which is independent of $d_\Theta$ \citep[Theorems 1 and 2]{Odnoblyudova2026}, making the method applicable in higher dimensions. The use of scores also ensures it can be computed without any knowledge of normalisation constants of the densities involved. Moreover, when considering sensitivity in a natural exponential family, the FD admits a convex quadratic representation in the hyperparameters \citep[Proposition 2]{Odnoblyudova2026}. As a result, for exponential family neighbourhoods with parameters in a bounded convex polytope, the optimisation problem in \Cref{eq:posterior_imprecision} is straightforward to solve. Nevertheless, extending the approach to more flexible, nonparametric neighbourhoods remains an open problem.

\section{SENSITIVITY WITH FD-BASED PRIOR NEIGHBOURHOODS}\label{sec:sensitivity_with_fd_based_prior_neighbourhoods}
In this section, we define \texttt{FDsens+}, a global sensitivity measure constructed through a neighbourhood induced by an FD-ball centred at a reference prior $\trueprior$, and establish its connection to exponential-family neighbourhoods and Huber neighbourhoods. 

\paragraph{FD-based Neighbourhoods.}
For $\Theta \subseteq \mathbb{R}^{d_\Theta}$, $\Pi \in \mathcal{P}(\Theta)$ and $p\in[1,\infty)$, $L^p(\Pi):= \{f: \Theta \rightarrow \mathbb{R}^q: \|f\|_{L^p(\Pi)} = (\mathbb{E}_{\theta\sim\Pi}[\|f(\theta)\|_2^p])^{1/p} < \infty \}$,  $L^\infty(\Pi) := \{f: \Theta \rightarrow \mathbb{R}^q: \|f\|_{L^\infty(\Pi)} = \text{ess}\sup_{\theta \sim \Pi} \|f(\theta)\|_2 < \infty \}$, and $C^p(\Theta)$ denotes the space of $p$-times continuously differentiable functions on $\Theta$. We can now discuss our assumptions on the reference prior and likelihood. 
\begin{assumption}\label{assump:fd}\;
\begin{itemize}[leftmargin=10pt, topsep=0pt,itemsep=0pt]
    \item \textbf{(A1.1)} The reference prior $\trueprior$ has support $\text{supp}(\pi_\mathrm{ref})$ on an open connected non-empty subset of $\Theta$, and satisfies $\pi_{\text{ref}} \in C^1(\Theta)$ and  $s_{\pi_{\text{ref}}} \in L^2(\trueprior)$. 
    
    \item \textbf{(A1.2)} Given the dataset $x_{1:n}$, the likelihood is such that
    $\ell(\cdot;x_{1:n}) \in C^0(\Theta) \cap L^\infty(\trueprior)$ and
    $\ell(\theta;x_{1:n})>0$ for $\trueprior$-almost every $\theta$.
\end{itemize}
\end{assumption}
These assumptions can be used to ensure $\rho^{\FD}$ has the strength of a statistical divergence. To show this, we denote by $\mathcal{P}_\FD(\Theta)
        :=
        \{
        \candidateprior \in \mathcal P(\Theta)
        :
        \text{supp}(\pi)=\text{supp}(\pi_\mathrm{ref}),
        \;
        \pi \in C^1(\Theta),
        \;
        s_\pi \in L^2(\Pi_{\mathrm{ref}})
        \}$ the space of prior distributions for which the FD is well-defined, and provide the following result, which is a corollary of Proposition 1 in \citet{Odnoblyudova2026}; see \Cref{appsubsec:fd-divergence} for the proof.
\begin{proposition}\label{prop:fd-div}
    Suppose \Cref{assump:fd} holds and $\Pi \in \mathcal{P}_{\FD}(\Theta)$. Then, 
    $\rho^{\FD}(\candidateprior)=0 \Leftrightarrow \trueprior \equiv \candidateprior$.
\end{proposition}
The conditions on $\trueprior$ in \Cref{assump:fd} are satisfied by many commonly used priors, including Gaussian, Student-$t$, exponential, and Gamma/Beta distributions (the latter under suitable shape-parameter conditions). The boundedness condition on the likelihood is mild, requiring only that it hold almost everywhere. 
We can now define our FD-induced nonparametric prior neighbourhood as
\begin{align*}
    \mathcal{Q}_r := \left\{ \candidateprior \in \mathcal{P}_\FD(\Theta) : \FD(\trueprior \| \Pi) \leq r \right\},
\end{align*}
where  $r > 0$ controls the size of the neighbourhood. We then define the  \texttt{FDsens+} sensitivity measure as
\begin{align}\label{eq:global_sensitivity_nonparametric}
S^{\FD}(\mathcal{Q}_r) = \sup_{\Pi \in \mathcal{Q}_r} \rho^{\FD}(\Pi) - \inf_{\Pi \in \mathcal{Q}_r} \rho^{\FD}(\Pi).
\end{align}
We emphasise that we use the FD twice: we use it to distinguish distributions from the reference posterior $\trueposterior$ (through $\rho^{\FD}$), and also to distinguish candidate priors from the reference prior $\trueprior$ (through the constraint in $\mathcal{Q}_r$). 
This repeated use allows for a closed-form solution; see \Cref{appsec:exact-fd-sensitivity} for the proof.
\begin{theorem}\label{thm:exact-fd-sensitivity}
Suppose \Cref{assump:fd} holds and let $Z_{\mathrm{ref}}= \int_{\Theta} \ell(\theta;x_{1:n}) \truepriordensity(\theta) d\theta>0$ denote the normalisation constant of $\trueposterior$. Then, for every $r>0$,
\begin{equation}
\begin{aligned}\label{eq:exact_sensitivity}
    S^{\FD}(\mathcal{Q}_r)
   & = r \left\| \frac{\tilde{\pi}_{\mathrm{ref}}(\theta)}{\pi_{\mathrm{ref}}(\theta)}\right\|_{L^\infty(\Pi_{\mathrm{ref}})}
   = r\, Z_{\mathrm{ref}}^{-1} \left\| \ell(\cdot\,;x_{1:n}) \right\|_{L^\infty(\Pi_{\mathrm{ref}})} .
\end{aligned}
\end{equation}
\end{theorem}
The proof shows that \Cref{eq:exact_sensitivity} can be attained by a sequence of priors which are exponential tilts of $\trueprior$  and become increasingly concentrated at the maximum of the likelihood. \Cref{eq:exact_sensitivity} further shows that the sensitivity grows linearly with $r$ and depends on the reference prior through both the $L^\infty(\Pi_{\mathrm{ref}})$ norm and $Z_{\mathrm{ref}}$. Although we have a closed-form solution, it may not be tractable in more challenging applications. Firstly, the normalisation constant $Z_{\text{ref}}$ is well known to be challenging to estimate \citep{gelman1998simulating, llorente2023marginal}, and naive Monte Carlo estimators are known to behave poorly in high dimensions and whenever the likelihood is substantially
more concentrated than the prior \citep[Section 4]{kass1995bayes}. Secondly, 
$\|\ell(\cdot;x_{1:n})\|_{L^\infty(\Pi_{\mathrm{ref}})}$ may be intractable and challenging to estimate for some high-dimensional and non-convex likelihoods.
For these reasons, we treat \Cref{thm:exact-fd-sensitivity} primarily as a theoretical benchmark and propose a sieve estimator.

\paragraph{Sieve estimator.}
  Our estimator is constructed by computing the FD-sensitivity over an approximation of $\mathcal{Q}_r$ constructed through a kernel exponential family model \citep{canu2006kernel, fukumizu2009exponential,sriperumbudur2017}. Suppose $\mathcal{H}$ is a reproducing kernel Hilbert space (RKHS) \citep{Berlinet2004} with kernel $\kappa: \mathbb{R}^{d_\Theta} \times  \mathbb{R}^{d_\Theta} \to \mathbb{R}$ satisfying the following regularity conditions. 

\begin{assumption}\label{ass:kernel}
The kernel $\kappa$ is translation invariant, twice continuously differentiable, and has a continuous, everywhere strictly positive spectral density.
\end{assumption}

The assumption is mild and is satisfied by many commonly used kernels, including the Gaussian kernel and Mat\'{e}rn kernels with smoothness parameter greater than $1$; see Chapter 4 of \citet{rasmussengps} for the corresponding spectral densities. Given the first $K$ elements $\bar{\theta}_1,\ldots,\bar{\theta}_K$ of a sequence $\{\bar\theta_k\}_{k\geq1} \subset \Theta$, we consider prior neighbourhoods of the form
\begin{align*}
\mathcal{Q}_{r}^{K} := & \Big\{ \approxprior :  \pi_K(\theta)
\propto\exp\big(
\textstyle\sum_{i=1}^K \lambda_i \kappa(\bar{\theta}_i,\theta)\big)
\pi_{\text{ref}}(\theta),\\
& \; 
\FD(\trueprior \| \approxprior) \leq r, \; \lambda=(\lambda_1,\ldots,\lambda_K)^\top \in \mathbb{R}^K \Big\}. 
\end{align*}
Similarly to the sequence of priors used in the proof of \Cref{thm:exact-fd-sensitivity}, the distributions in $\mathcal{Q}_{r}^{K}$ are exponential tilts of $\trueprior$. We treat these neighbourhoods as a sieve approximation: as $K$ increases, $\mathcal{Q}_{r}^{K}$ becomes increasingly rich and $S^{\FD}(\mathcal{Q}^K_r)$ converges to $S^{\FD}(\mathcal{Q}_r)$. 

\begin{theorem}\label{prop:kef-validity-richness}
Suppose Assumptions \ref{assump:fd} and \ref{ass:kernel} hold, and let $(\bar\theta_k)_{k\geq1}$ be a sequence of distinct centres dense in $\Theta$. Then, for every $r>0$, we have that
\begin{enumerate}[itemsep=0pt]
    \item [(i)] For every $K \in \mathbb{N}$ and $\lambda \in \mathbb{R}^K$, $\pi_K$ is a well-defined probability density function.
    \item [(ii)] $\mathcal{Q}_r^K \subseteq \mathcal{Q}_r \subseteq \mathcal{P}_{\text{FD}}(\Theta)$ for every $K \in \mathbb{N}$.
    \item [(iii)] $
 S^{\FD}(\mathcal Q_r^K)\uparrow S^{\FD}(\mathcal Q_r)$ as $K\to\infty$.
\end{enumerate}
  \end{theorem}
See \Cref{appsubsec:approx_with_kef} for the proof.  This result holds under mild conditions which are easy to verify in practice, but does not provide a rate in the number of centres $K$. In practice, the value of $K$ and the choice of where to place the centres will typically dictate a trade-off between accuracy and computational cost discussed at the end of the section.

\begin{figure}[t]
  \centering    
  \includegraphics[width=0.5\linewidth]{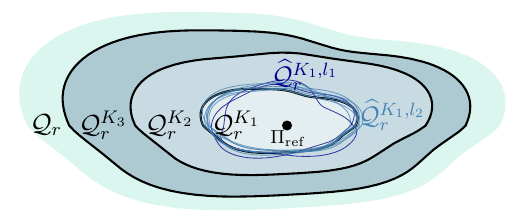}
  \caption{Sieve approximation with $K_1 \leq K_2 \leq K_3$, so that we have an increasingly rich approximation of $\mathcal {Q}_r$; i.e. $\mathcal {Q}^{K_1}_r \subset \mathcal {Q}^{K_2}_r \subset \mathcal {Q}^{K_3}_r \subseteq \ldots \subseteq \mathcal {Q}_r$. For a fixed number of centres $K_1$, we also illustrate the estimate  of $\mathcal {Q}^{K_1}_r$ for different values of $l$.}
  \label{fig:sieve_and_mc}
\end{figure}

To estimate $S^{\FD}(\mathcal{Q}_{r}^{K})$, we need to approximate the FD term in the neighbourhood constraint. We do this using standard Monte Carlo; i.e. given $\theta_1,\ldots,\theta_l \sim \trueprior$, we use $\widehat{\FD}_{l}(\trueprior \| \approxprior) = \frac{1}{l} \sum_{j=1}^l \| s_{\pi_\text{ref}}(\theta_j) - s_{\pi_K}(\theta_j) \|_2^2$. This gives a second sequence of neighbourhoods
\begin{align*}
\widehat{\mathcal{Q}}_{r}^{K,l} := & \Big\{ \approxprior :  \pi_K(\theta)
\propto\exp\big(
\textstyle \sum_{i=1}^K \lambda_i \kappa(\bar{\theta}_i,\theta)\big)
\pi_{\text{ref}}(\theta),\\
& \; 
\widehat{\FD}_{l}(\trueprior \| \approxprior) \leq r, \; \lambda=(\lambda_1,\ldots,\lambda_K)^\top \in \mathbb{R}^K \Big\},
\end{align*}
where there are now two levels of approximation controlled by $K$ and $l$; see \Cref{fig:sieve_and_mc}. In practice, we will need to grow these simultaneously to estimate $S^{\FD}(\mathcal{Q}_r)$. Note that although $\mathcal{Q}_r^K \subseteq \mathcal{Q}_r$, we have no guarantee that  $\widehat{\mathcal{Q}}_r^{K,l} \subseteq \mathcal{Q}_r^K$ nor that $\widehat{\mathcal{Q}}_r^{K,l} \subseteq \mathcal{Q}_r$ since our estimator of the constraint could over- or under-estimate the FD between priors.

With our approximate neighbourhoods now in place, we move on to estimating the sensitivity.
Following \citet{Odnoblyudova2026}, we estimate $S^{\FD}(\mathcal{Q}_{r}^{K})$ using MCMC samples $\tilde{\theta}_1,\ldots,\tilde{\theta}_m$ from $\trueposterior$ (as per \Cref{eq:MCMC_estimator_FD}). Thanks to our choice of sieve estimator and QoI, both the objective and constraint are quadratic in $\lambda$, reducing the optimisation to a generalised eigenvalue problem. Moreover, the constraint is strongly convex under a suitable non-degeneracy condition on $
J(\theta):=(\nabla_\theta\kappa(\bar{\theta}_1,\theta),\ldots,\nabla_\theta\kappa(\bar{\theta}_K,\theta))
\in\mathbb{R}^{d_\Theta\times K}$.

\begin{theorem}\label{prop:quadratic-form}
Suppose Assumptions~\ref{assump:fd} and \ref{ass:kernel} hold. Then, the objective and the constraint are quadratic:
\begin{align*}
    \hat{\rho}_m^{\FD}(\approxprior) = \lambda^\top \hat{A} \lambda \text{ and }
    \widehat{\FD}_{l}(\trueprior \| \approxprior) = \lambda^\top \hat{A}_c \lambda,
\end{align*}
where  the matrices  $\hat{A} := \frac{1}{m} \sum_{i=1}^m J(\tilde{\theta}_i)^\top J(\tilde{\theta}_i)$ and $\hat{A}_c := \frac{1}{l} \sum_{j=1}^l J(\theta_j)^\top J(\theta_j)$ are positive semi-definite and the corresponding quadratics are convex. 

Moreover, if $\hat{A}_c \succ 0$, the corresponding quadratic is strongly convex, and
\begin{align*}
\widehat{S}_m^{\FD}(\widehat{\mathcal{Q}}_{r}^{K,l})
= \lambda_{\sup}^\top\hat A\lambda_{\sup} = r\,\mu_{\sup},
\end{align*}
where $\lambda_{\sup} = \sqrt{r}\,(v_{\sup}^\top\hat A_c v_{\sup})^{-1/2}\,v_{\sup}$, and $(\mu_{\sup}, v_{\sup})$ are the generalised eigenvalue/eigenvector corresponding to the largest generalised eigenvalue of the system $\hat A v = \mu\,\hat A_c v$.
\end{theorem}
See \Cref{appsubsec:quadratic-form-estimation} for the proof. The first part of the  result shows $\widehat{S}_m^{\FD}(\widehat{\mathcal{Q}}_{r}^{K,l})   = \sup_{\lambda\in \mathbb{R}^K:\,\lambda^\top\hat{A}_c \lambda\leq r} \lambda^\top \hat{A} \lambda$, where the constraint $\frac{1}{r} \lambda^\top\hat A_c\lambda\le 1$ defines an ellipsoid of admissible prior perturbations, and $\lambda^\top\hat A\lambda$ measures their impact on the posterior. We note that the maximiser is not unique, e.g. $-\lambda_{\sup}$ attains the same sensitivity but yields a different prior.
A necessary condition for $\hat A_c\succ 0$ is $l\paramdim \geq K$, which constrains how $l$ and $K$ are chosen and scaled.
In practice, $\hat{A}_c \succ 0$  can be checked numerically by verifying that the columns of
$(J(\theta_1)^\top,\ldots,J(\theta_l)^\top)^\top \in \mathbb{R}^{l\paramdim\times K}$
are linearly independent; if the numerical check fails, the centres $\bar\theta_1,\ldots,\bar\theta_K$ can be adjusted until the condition holds. If \Cref{ass:kernel} holds, $\mathrm{supp}(\pi_{\mathrm{ref}})=\mathbb{R}^{\paramdim}$ and the centres are
distinct, then $\hat A_c\succ0$ with probability one for all sufficiently large $l$ (see \Cref{app:lemma_linearly_indep}).

\begin{algorithm}[t]
\caption{Estimation for \texttt{FDsens+}}
\label{alg:fdsens-plus}
\begin{algorithmic}[1]
\Require Kernel $\kappa$, radius $r$, samples $\tilde{\theta}_{1:m}\sim\tilde{\Pi}_{\rm ref}$ and
$\theta_{1:l}\sim\Pi_{\rm ref}$, and centres $\bar{\theta}_{1:K}$ such that $\hat A_c\succ0$.

\State Form the matrices $
\hat A$ and $
\hat A_c$ using \Cref{prop:quadratic-form}.

\State Compute the leading generalised eigenpair  $(\mu_{\sup},v_{\sup})$ from  
$\hat A v=\mu\hat A_c v$.

\State Estimate the sensitivity $
\widehat{S}^{\mathrm{FD}}_m(\widehat{\mathcal{Q}}_{r}^{K,l})
= r \mu_{\sup}$.

\State Compute the worst-case parameter given by $
\lambda_{\sup} = \sqrt{r}  
(v_{\sup}^\top\hat A_c v_{\sup})^{-\frac{1}{2}}\, \,v_{\sup}$. 

\State \Return
The estimated global sensitivity $\widehat{S}^{\mathrm{FD}}_m(\widehat{\mathcal{Q}}_{r}^{K,l})$ and the worst-case parameter $\lambda_{\sup}$.
\end{algorithmic}
\end{algorithm}
The implementation of \texttt{FDsens+} is summarised in \Cref{alg:fdsens-plus}.
Assuming $O(d_\Theta)$ cost per evaluation of the gradient of the kernel, the computational complexity of this estimator is $O((m+l) \paramdim K^2)$. This is driven by the cost of constructing the matrices $\hat{A}$ and $\hat{A}_c$. The cost of solving the generalised eigenvalue problem via Cholesky decomposition is $O(K^3)$ (see Algorithm 8.7.1 in \citet{golub2013matrix}), which is negligible relative to matrix construction since $l d_\Theta > K$. This grows quadratically in $K$, which can be problematic in high dimensions: kernel approximations are subject to the curse of dimensionality, requiring $K$ to grow with $\paramdim$ \citep{wendland2004scattered}. On the other hand, the computational complexity only grows linearly in $m$ and $l$,  and the next paragraph will show that the estimator converges at the same Monte Carlo rate in these variables (see \Cref{thm:finite}). This  suggests taking $m=O(l)$ in order to balance cost and accuracy. 

\paragraph{Concentration bound.}
We now control the error introduced by replacing $S^{\FD}(\mathcal{Q}_r^K)$ with its estimator $\widehat{S}_m^{\FD}(\widehat{\mathcal{Q}}_r^{K,l})$. This requires the following condition on the MCMC sampler (see \Cref{def:poly-ergodic} for more details).

\begin{assumption}\label{assumption:MCMC}
$\{\tilde\theta_i\}_{i \in \mathbb{N}}$ are realisations from a polynomially ergodic Markov chain with invariant distribution $\trueposterior$, rate $\beta>1$ and drift function  $W:\Theta \to [1,\infty)$. Furthermore, the chain is initialised at some distribution $\xi$ and $\sup_{m\geq1}\frac{1}{m}\sum_{i=1}^m\mathbb{E}_{\xi}\big[W(\tilde\theta_i)\big]<\infty$.
\end{assumption}
Here, $\mathbb{E}_\xi$ denotes an expectation with respect to the law of the chain.
The condition is satisfied by many commonly used samplers, including Hamiltonian Monte Carlo \citep{livingstone2019geometric, durmus2017convergence} and the No-U-Turn sampler \citep{durmus2023convergence}. This leads us to the following sample-complexity bound, whose proof is in \Cref{appsubsec:concentration-bound}. 

\begin{theorem}\label{thm:finite}
Suppose Assumptions \ref{assump:fd}, \ref{ass:kernel} and \ref{assumption:MCMC} hold. Fix $r>0$ and $K\in\mathbb N$, and suppose $A_c := \mathbb{E}_{\theta \sim \trueprior}[ J(\theta)^\top J(\theta) ]\succ0$. Then, there exist constants $0<C_K,c_K<\infty$, independent of $m$, $l$ and $\delta$, such that for every $\delta\in(0,1)$, $m\geq1$ and $l\geq c_K/\delta$, with probability at least $1-\delta$,
\begin{align*}
 \left|S^{\FD}(\mathcal{Q}_r^K)
        - \widehat{S}_m^{\FD}(\widehat{\mathcal{Q}}_{r}^{K,l})\right|
 \leq\frac{C_K}{\sqrt{\delta}}
        \left(m^{-\frac{1}{2}}+l^{-\frac{1}{2}}\right).
\end{align*}
\end{theorem}
The result shows that we get a Monte Carlo rate in both the number of MCMC samples $m$ and the number of prior samples $l$, independently of the dimension of the parameter space $d_\Theta$. Nevertheless, higher-dimensional problems typically require larger values of $K$, which typically increases both the cost and the  constant $C_K$.

\paragraph{Scalability in high dimensions.} Fortunately, we can mitigate the need to use large values of $K$ under independence assumptions.
When $\pi_{\mathrm{ref}}$ factorises over $\Theta=\Theta_1\times\cdots\times\Theta_J$,
a natural neighbourhood perturbs each term separately:
$\mathcal{Q}^{\otimes}_{r_{1:J}}:=\{\bigotimes_{j=1}^J\Pi_j:
\FD(\Pi_{\mathrm{ref},j}\|\Pi_j)\le r_j \text{ for all } j\}$.
In this case, the FD sensitivity over $\mathcal{Q}^{\otimes}_{r_{1:J}}$ is exactly the sum of
the component-wise sensitivities.

\begin{proposition}\label{prop:fd-independence}
Suppose \Cref{assump:fd} holds, $\Theta=\Theta_1\times\cdots\times\Theta_J$,
and $\pi_{\mathrm{ref}}(\theta)=\prod_{j=1}^J\pi_{\mathrm{ref},j}(\theta_j)$.
Then, for any $r_1,\ldots,r_J\ge0$ and $r:=\sum_{j=1}^J r_j$, we have that
\begin{enumerate}
    \item[(i)] $\mathcal{Q}^{\otimes}_{r_{1:J}}\subseteq\mathcal{Q}_r$,
    \item[(ii)] $S^{\FD}(\mathcal{Q}^{\otimes}_{r_{1:J}}) = \sum_{j=1}^J S^{\FD}(\mathcal{Q}^j_{r_j})
    \le S^{\FD}(\mathcal{Q}_r)$.
\end{enumerate}
\end{proposition}

See \Cref{appsubsec:fd-indep} for the proof. Thus, we can solve a separate low-dimensional problem
on each $\Theta_j$, which significantly reduces the computational cost and the
need for a large $K$.

\paragraph{Selecting the radius.} A key hyperparameter is the radius $r$, which controls the size of  $\mathcal{Q}_r$.  \Cref{thm:exact-fd-sensitivity} and \Cref{prop:quadratic-form} show that both the closed-form sensitivity and our estimator are linear in $r$, meaning $S^{\FD}(\mathcal{Q}_r)$ can be estimated simultaneously for all $r$, cleanly separating this choice from the estimation procedure. We refer to $S^{\FD}(\mathcal{Q}_r)/r$ as the normalised sensitivity.

In this paper, we propose to choose the radius $r$ to target a conservative measure of sensitivity. More precisely, given a prior neighbourhood $\mathcal{Q}$ of interest, we propose to choose $r$ to guarantee $\mathcal{Q} \subseteq \mathcal{Q}_r$ and therefore $S^{\FD}(\mathcal{Q}) \leq S^{\FD}(\mathcal{Q}_r)$. We now provide two settings where this is particularly tractable. The first concerns FD sensitivity with parametric exponential family neighbourhoods, as used for \texttt{FDsens}.

\begin{proposition}\label{prop:fd-ball-controls-parametric-exp-family}
Suppose \Cref{assump:fd} holds and consider
$\mathcal{Q}_{\mathrm{exp}}=\{\Pi_\eta \in \mathcal{P}_{\FD}(\Theta):
\pi_\eta(\theta)\propto h(\theta)\exp(\eta^\top T(\theta)),\ \eta\in\Gamma\}$
for some bounded $\Gamma$. Suppose further
that $\pi_{\mathrm{ref}}=\pi_{\eta_{\mathrm{ref}}}$ for some
$\eta_{\mathrm{ref}}$. Then, taking
$r\geq\sup_{\eta\in\Gamma}\mathbb{E}_{\theta\sim\trueprior}\!\left[
\|\nabla_\theta T(\theta)\,(\eta-\eta_{\mathrm{ref}})\|_2^2\right]$,
\begin{align*}
    S^{\FD}(\mathcal{Q}_{\mathrm{exp}})\leq S^{\FD}(\mathcal{Q}_r).
\end{align*}
\end{proposition}
When $\Gamma$ is a bounded convex polytope, the supremum is attained at one of its vertices since the objective is a convex quadratic in $\eta$, so it can be computed by vertex enumeration as in \texttt{FDsens} \citep{Odnoblyudova2026}. The proof is in \Cref{appsec:fd-ball-controls-parametric-exp-family}. The second setting uses Huber neighbourhoods, allowing for conservative sensitivity analysis with respect to another class of nonparametric neighbourhood. 
\begin{proposition}\label{prop:fd-ball-controls-huber}
    Suppose \Cref{assump:fd} holds and consider a Huber neighbourhood $\mathcal{Q}_\mathrm{Huber}$ with $\varepsilon \in (0,\frac{1}{2})$, $\mathcal{U} \subseteq \mathcal{P}_{\FD}(\Theta)$. Then, taking  
    $r \geq \sup_{U \in \mathcal{U}}\mathrm{FD}(\trueprior\|U)$, we have $\mathcal{Q}_\mathrm{Huber} \subseteq \mathcal{Q}_r$ and 
        \begin{align*}
        S^{\mathrm{FD}}(\mathcal{Q}_\mathrm{Huber}) \leq S^{\mathrm{FD}}(\mathcal{Q}_r).
    \end{align*}
\end{proposition}
See Appendix \ref{appsec:fd-ball-controls-huber} for the proof. Note that the bound may be loose since the radius $r$ does not depend on the value of $\varepsilon$, and so will likely be conservative for small $\varepsilon$. Since verifying whether $\mathcal{U}$ is such that $\sup_{U \in \mathcal{U}}\mathrm{FD}(\trueprior\|U) \leq r$ may be difficult, we provide a complementary result in the following lemma.

\begin{lemma}\label{lemm:huber-contamination-finiteness}
Suppose \Cref{assump:fd} holds and $\mathcal{U} \subseteq \mathcal{P}_{\FD}(\Theta)$. Additionally, suppose $\exists C_{\mathrm{ref}},C_{\mathcal U}>0$ and $f:\Theta \rightarrow [0,\infty)$ such that $\|s_{\pi_{\mathrm{ref}}}(\theta)\|_2
\leq
C_{\mathrm{ref}}f(\theta)
$
and $
\sup_{U\in\mathcal U}\|s_u(\theta)\|_2
\leq
C_{\mathcal U}f(\theta)$ 
for $\Pi_{\mathrm{ref}}$-almost every $\theta$, and $M_{\mathrm{ref}}
:=
\mathbb E_{\theta \sim \trueprior}
\left[f(\theta)^2\right]
<\infty$.
Then, 
\[
\sup_{U\in\mathcal U}
\FD(\Pi_{\mathrm{ref}}\|U)
\leq
\bigl(C_{\mathrm{ref}}+C_{\mathcal U}\bigr)^2
M_{\mathrm{ref}}.
\]
\end{lemma}
See \Cref{appsubsec:huber-contamination-finiteness} for the proof. For many distributions $\Pi$,  $\|s_{\pi}(\theta)\|_2\leq C f(\theta)$ holds for some $C>0$ with $f(\theta)$ constant (e.g. Student-$t$ and exponential), polynomial (e.g. for Gaussian or Gamma) or exponential (e.g. Gumbel or log-Gamma). Although the growth can be more rapid, this is only the case for distributions with sharp peaks. 

Before concluding, we emphasise that these results apply to the population quantity $S^{\FD}(\mathcal{Q}_r)$, rather than the sieve approximation $S^{\FD}(\mathcal{Q}_r^K)$ or its finite-sample estimator $\widehat{S}_m^{\FD}(\widehat{\mathcal{Q}}_{r}^{K,l})$, which may not be conservative. Nevertheless, we find these to be useful heuristics for selecting the radius in practice.

\begin{figure}[t!]
\centering
\begin{subfigure}[b]{0.25\textwidth}
    \centering
    \includegraphics[width=\linewidth]{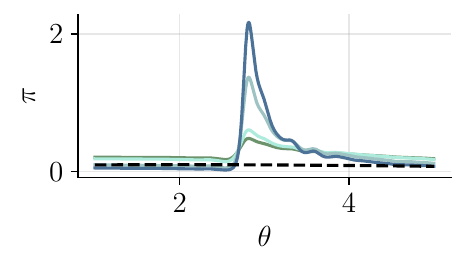}
    \caption{}
    \label{fig:gaussian_1d_location_model_diff_radii}
\end{subfigure}
\hspace{-0.3cm}
\begin{subfigure}[b]{0.25\textwidth}
    \centering
    \includegraphics[width=\linewidth]{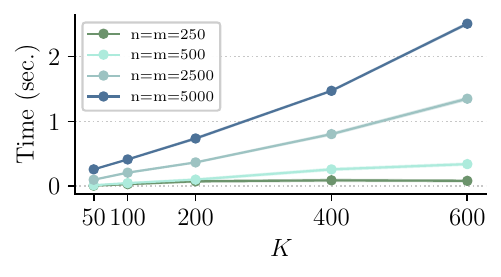}
    \caption{}
    \label{fig:gaussian_1d_runtime_diff_basis_diff_samples}
\end{subfigure}
\hspace{-0.3cm}
\begin{subfigure}[b]{0.25\linewidth}
    \centering
    \includegraphics[width=\textwidth]{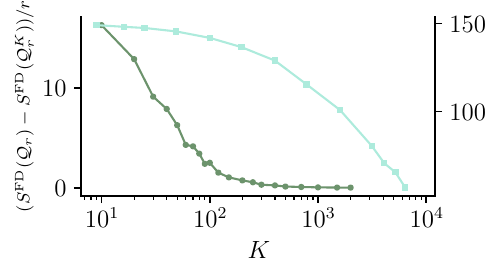}
    \caption{}
    \label{appfig:gaussian_sensitivity_vs_K_univariate_vs_multivariate}
\end{subfigure}
\hspace{-0.3cm}
\begin{subfigure}[b]{0.25\textwidth}
    \centering
    \includegraphics[width=\linewidth]{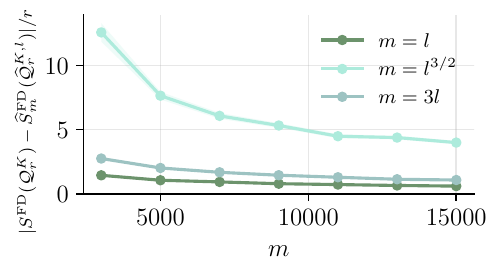}
    \caption{}
\label{fig:gaussian_1d_location_model_closed_form_convergence}
\end{subfigure}
\caption{\textit{Gaussian location model.} (a) Plot of the reference prior 
$\pi_\mathrm{ref}$ (\textcolor{black}{%
\rule[0.5ex]{0.25em}{1.0pt}\hspace{0.15em}%
\rule[0.5ex]{0.25em}{1.0pt}\hspace{0.15em}%
\rule[0.5ex]{0.25em}{1.0pt}%
}) and worst-case priors $\pi_K^{\lambda_{\text{sup}}}$ for $r = 10$ (\textcolor{darkgreyblue}{\rule[0.5ex]{1.2em}{1.0pt}}), $r = 5$ (\textcolor{lightgreyblue}{\rule[0.5ex]{1.2em}{1.0pt}}), $r = 1$ (\textcolor{bluemint}{\rule[0.5ex]{1.2em}{1.0pt}}), $r = 0.5$ (\textcolor{greengrey}{\rule[0.5ex]{1.2em}{1.0pt}}) in $\paramdim=1$. (b) Mean computational cost over $1000$ repetitions for $m=l$ and $\paramdim=1$. (c) Normalised approximation error for $\paramdim=1$ (\textcolor{greengrey}{\rule[0.5ex]{1.2em}{1.0pt}}) and $\paramdim=2$ (\textcolor{bluemint}{\rule[0.5ex]{1.2em}{1.0pt}}). (d) Normalised estimation error for $\paramdim=1$ and $m/l$ combinations, averaged over 1000 runs. 
}
\label{fig:gaussian_location_model}
\end{figure}

\section{NUMERICAL EXPERIMENTS}\label{sec:experiments}
Our code is available at \texttt{\url{https://github.com/jularina/fd-sens}}.
All experiments were run on macOS (Apple Silicon, M1 Pro) using a single CPU core. Unless stated otherwise, we use a Matérn-$7/2$ kernel whose lengthscale is set via the median heuristic on prior samples; we make this choice as it satisfies \Cref{ass:kernel}. For the centres, we first sample points from the prior and then take a subset using the centres of a $k$-means algorithm. The motivation for this is that these centres cover the space where the prior places significant mass, and are therefore likely to cover peaks of the likelihood where \Cref{thm:exact-fd-sensitivity} indicates the worst-case prior is concentrated.
We study the impact of these choices on our sensitivity measure in \Cref{appsubsec:gaussian_location_model} and find that the choice of kernel is less important than the choice of centres.

\paragraph{Conjugate Gaussian location model.}\label{subsec:gaussian_location_model}
We first consider a Gaussian likelihood with unknown mean  
$\theta \in \mathbb{R}^{d_\Theta}$ and known covariance $\Sigma_\ell \in \mathbb{R}^{d_\Theta \times d_\Theta}$. Although this is a toy setting, it allows us to verify the proposed method in a case where the sensitivity is tractable in closed form.   
The dataset $\{x_i\}_{i=1}^{100}$ is generated from a Gaussian with mean $\theta_{\text{true}}=[3,\ldots,3]^\top$ and $\Sigma_\ell=4 I_{d_\Theta}$ where $I_{d_\Theta}$ is a $d_\Theta$-dimensional identity matrix, and we place a Gaussian prior $\trueprior=\mathcal{N}(\mu_\text{ref},\Sigma_\text{ref})$ on the mean. We use $m=l=5000$ unless stated otherwise. 

Figure \ref{fig:gaussian_1d_location_model_diff_radii} shows the worst-case prior identified by \texttt{FDsens+} for increasing radii $r$. As $r$ grows, the worst-case priors become more concentrated with more pronounced bumps, and sensitivity increases accordingly.  \Cref{fig:gaussian_1d_runtime_diff_basis_diff_samples} shows the corresponding computational cost of \Cref{alg:fdsens-plus}, and corresponding results for $\paramdim=2$ are in the Appendix (see \Cref{appfig:gaussian_2d_location_model}). As expected from the computational complexity of $O((m+l)\paramdim K^2)$, the cost is driven by the construction of the matrices $\hat{A}$ and $\hat{A}_c$ and grows quadratically with $K$.

For the remaining sub-figures in \Cref{fig:gaussian_location_model}, we use a Gaussian RBF kernel, since the prior FD constraint, posterior FD objective, and the FD sensitivity in \Cref{thm:exact-fd-sensitivity} all admit closed forms in this case; see \Cref{appsubsec:gaussian_location_model}. We first verify the sieve estimator: $\|\ell(\cdot;x_{1:n})\|_{L^\infty(\Pi_{\mathrm{ref}})}/Z_{\mathrm{ref}}\approx20$ and $151$ for $\paramdim=1$ and $2$ respectively, reflecting multiplicative compounding across dimensions. The sieve approximation yields $S^{\FD}(\mathcal{Q}_r^{K})/r=18$ and $79$, underestimating the true sensitivity by factors of roughly $1.1$ and $1.9$ for $\paramdim=1$ and $\paramdim=2$ respectively (see \Cref{appfig:gaussian_sensitivity_vs_K_univariate_vs_multivariate}). The exact benchmark also allows assessment of estimation errors from replacing $A_c$, $A$, and $S^{\FD}(\mathcal{Q}^K_r)/r$ with their sample-based counterparts; see \Cref{fig:gaussian_1d_location_model_closed_form_convergence} (and \Cref{appfig:gaussian_1d_location_model_estimation_errors} in the appendix).

Finally, we illustrate how Huber neighbourhoods can be used to calibrate $r$. We consider a contamination class
$\mathcal U=\mathcal U_{\mathrm G}\cup\mathcal U_{\mathrm T}\cup\mathcal U_{\mathrm L}$,
where $\mathcal U_{\mathrm G}=\{\mathcal N(\mu,\sigma^2):|\mu|\leq3,\ \sigma\geq4\}$,
$\mathcal U_{\mathrm T}=\{t_\nu(a,\omega):a\in\mathbb R,\ \omega\geq4,\ 1\leq\nu\leq10\}$,
and $\mathcal U_{\mathrm L}=\{\operatorname{Logistic}(a,\omega):a\in\mathbb R,\ \omega\geq4\}$, which allows us to consider sensitivity to contaminations with a broad range of tail behaviours.
Applying \Cref{lemm:huber-contamination-finiteness} and \Cref{prop:fd-ball-controls-huber}
(see \Cref{appsubsec:gaussian_location_model}), $r \geq 6.94$ guarantees
$S^{\FD}(\mathcal{Q}_{\mathrm{Huber}})\le S^{\FD}(\mathcal{Q}_r)$, and we obtain
$\widehat{S}^{\FD}_m(\widehat{\mathcal{Q}}_r^{K,l})=110$. Although this choice of $r$ targets a conservative estimate, it is useful since computing the sensitivity directly
over the Huber neighbourhood is computationally intractable.

\paragraph{Autoregressive time-series model.}\label{subsec:autoregressive_model} 

\begin{figure}[t]
\centering
\includegraphics[width=0.7\linewidth]{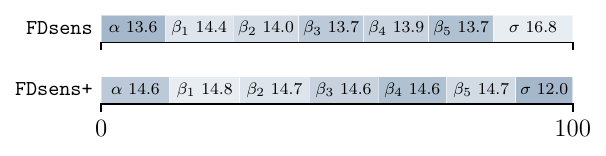}
\caption{\textit{AR(5) model.} Per-parameter  contributions to the overall sensitivity under \texttt{FDsens} and \texttt{FDsens+}. Averaged over 500 runs.}
\label{fig:kilpisjarvi_param_vs_nonparam_sensitivity_percentages_both_in_z_scale}
\end{figure}

We consider a dataset of June temperatures recorded in Kilpisjärvi, Finland, starting in $1952$. This experiment serves two purposes. First, it provides a comparison between parametric
(\texttt{FDsens}) and nonparametric (\texttt{FDsens+}) sensitivity analysis on a real-data model. Second, it illustrates how a
transformation to a common scale can be used to compare the relative sensitivity of parameters
whose reference priors belong to different families.

The dataset contains $n=62$ observations and is taken from \texttt{posteriordb} \citep{magnusson2025posteriordb}. The conditional likelihood for an autoregressive model of order $S$ is
$p_\theta(x_{S+1:n}\mid x_{1:S})
=
\prod_{i=S+1}^n
\mathcal N(x_i;\alpha+\sum_{s=1}^S\beta_sx_{i-s},\sigma^2)$,
where $\theta=[\alpha,\beta_1,\ldots,\beta_S,\sigma]\in\mathbb R^{S+1}\times(0,\infty)$. In this experiment, we extend the sensitivity analysis performed by \citet{Odnoblyudova2026} for this model, and therefore set $S=5$, giving $\paramdim=7$. The original independent reference prior is
$\pi_{\mathrm{ref}}(\alpha)=\mathcal N(\alpha;0,5^2)$,
$\pi_{\mathrm{ref}}(\beta_s)=\mathcal N(\beta_s;0,5^2)$ for $s\in\{1,\ldots,5\}$, and
$\pi_{\mathrm{ref}}(\sigma)=\mathrm{HalfCauchy}(\sigma;0,1)$.
We use $m=5000$ samples from $\trueposterior$, obtained using the No-U-Turn Sampler (NUTS) in Stan \citep{carpenter2017stan} with $1000$ burn-in samples and $5$ chains, together with $l=5000$ independent samples from $\trueprior$. Each parameter is transformed as
$z_j=\Phi^{-1}\left(F_{\mathrm{ref},j}(\theta_j)\right)$,
where $F_{\mathrm{ref},j}$ is the CDF of $\Pi_{\mathrm{ref},j}$ and $\Phi$ is the standard Gaussian CDF. This yields a multivariate standard Gaussian reference, placing all parameters on a common scale and aiding interpretability of the results.

For \texttt{FDsens}, we consider fully factorised Gaussians
$\pi(z)=\prod_{j=1}^{\paramdim}\mathcal N(z_j;\mu_{z,j},\sigma_{z,j}^2)$
with $\Gamma_z=\prod_{j=1}^{\paramdim}\Gamma_{z,j}$, where
$\Gamma_{z,j}=\{(\mu_{z,j},\sigma_{z,j}):\mu_{z,j}\in[-0.4,0.4],\ \sigma_{z,j}\in[0.8,1.25]\}$.
For \texttt{FDsens+}, we use the product neighbourhood
$\mathcal{Q}^{\otimes}_{r_{1:\paramdim}}$, with each component a kernel
exponential family model with $K=300$. We calibrate the radius using
\Cref{prop:fd-ball-controls-parametric-exp-family} and take
$r_j \geq 0.71$ for every $j$. \Cref{prop:fd-independence} then shows that
$\mathcal{Q}^{\otimes}_{r_{1:\paramdim}}$ contains the parametric neighbourhood, meaning \texttt{FDsens+} aims to be conservative relative to \texttt{FDsens}.

\Cref{fig:kilpisjarvi_param_vs_nonparam_sensitivity_percentages_both_in_z_scale} shows the relative parameter-wise contributions. Under \texttt{FDsens}, $\sigma$
appears to be the most influential parameter, whereas under \texttt{FDsens+} it becomes the least
influential, with the remaining sensitivity spread almost uniformly across $\alpha$ and
$\beta_{1:5}$. This suggests that departures from the parametric class in the prior can have a greater impact on the autoregressive coefficients than on the variance parameter. In terms of computational cost, \texttt{FDsens+} takes approximately $3.7$ seconds, compared with $0.012$ seconds for \texttt{FDsens}. We note that this is because the nonparametric neighbourhood considers a much richer range of priors, and that the cost is still much lower than that of running MCMC, which was $15$ seconds.

\paragraph{Bayesian neural networks.}\label{subsec:bayesian_neural_network}  

\begin{table}[t!]
\caption{\textit{BNN for UCI datasets.} Layer-wise mean normalised sensitivity \% under reference priors.}
\begin{center}
\resizebox{\textwidth}{!}{%
\begin{tabular}{l|c;{1pt/1pt}c|c;{1pt/1pt}c|c;{1pt/1pt}c|c;{1pt/1pt}c|c;{1pt/1pt}c}
\toprule
& \multicolumn{2}{c|}{\textbf{Concrete} ($\paramdim=4801$)}
& \multicolumn{2}{c|}{\textbf{Yacht} ($\paramdim=673$)}
& \multicolumn{2}{c|}{\textbf{Boston} ($\paramdim=5121$)}
& \multicolumn{2}{c|}{\textbf{Energy} ($\paramdim=4801$)}
& \multicolumn{2}{c}{\textbf{Naval} ($\paramdim=5313$)} \\
\textbf{Layer}
& Gaussian & Student-$t$
& Gaussian & Student-$t$
& Gaussian & Student-$t$
& Gaussian & Student-$t$
& Gaussian & Student-$t$ \\
\midrule
Layer 0
& 36.5\% & 30.8\%
& \textbf{70.0\%} & 14.3\%
& 17.6\% & 29.0\%
& 20.5\% & 35.2\%
& 35.6\% & 29.0\% \\

Layer 2
& 5.7\% & \textbf{43.8\%}
& 6.7\% & \textbf{76.0\%}
& 7.9\% & \textbf{46.5\%}
& 6.8\% & \textbf{42.7\%}
& 12.5\% & 23.1\% \\

Layer 4
& \textbf{57.8\%} & 25.4\%
& 23.3\% & 9.7\%
& \textbf{74.5\%} & 24.5\%
& \textbf{72.7\%} & 22.1\%
& \textbf{51.9\%} & \textbf{47.9\%}
\\
\bottomrule
\end{tabular}
}
\end{center}
\label{apptab:uci-sensitivity-per-layer}
\end{table}

Sensitivity analysis serves as an important tool
for understanding and validating neural
networks \citep{yeung2010sensitivity, miao2025application}.
Our last example focuses on Bayesian neural networks (BNNs) \citep{mackay1995probable, neal2012bayesian}, for which the choice of prior remains a central open problem. Analysing the impact of this choice is particularly challenging due to the dimensionality of the  posteriors, and no consensus for this choice exists in the literature. For instance, \citet{pmlr-v119-wenzel20a} argue that the commonly used isotropic Gaussian prior leads to poor performance, while \citet{wilson2020bayesian, pmlr-v139-izmailov21a} advocate for isotropic Gaussians with a large variance hyperparameter.

In this section, we follow the experimental setup of \citet{fortuin2022bayesian}, and use a 3-layer ($L0,L2,L4$) fully
connected BNN with all weights and biases as parameters. We consider two reference priors, both fully factorised over parameters with standard Gaussian priors on the biases. The first uses Gaussian priors with fixed variance $\sigma^2_{\text{ref},L}$ for the weights at the $L$th layer, whilst the second reference prior considers Student-$t$ priors with $3$ degrees of freedom, zero mean and variance $\sigma^2_{\text{ref},L}$. Details about the initialisation of the reference priors are in \Cref{appsubsec:bayesian_neural_network}.

\begin{figure}[t]
\centering
\includegraphics[width=0.75\linewidth]{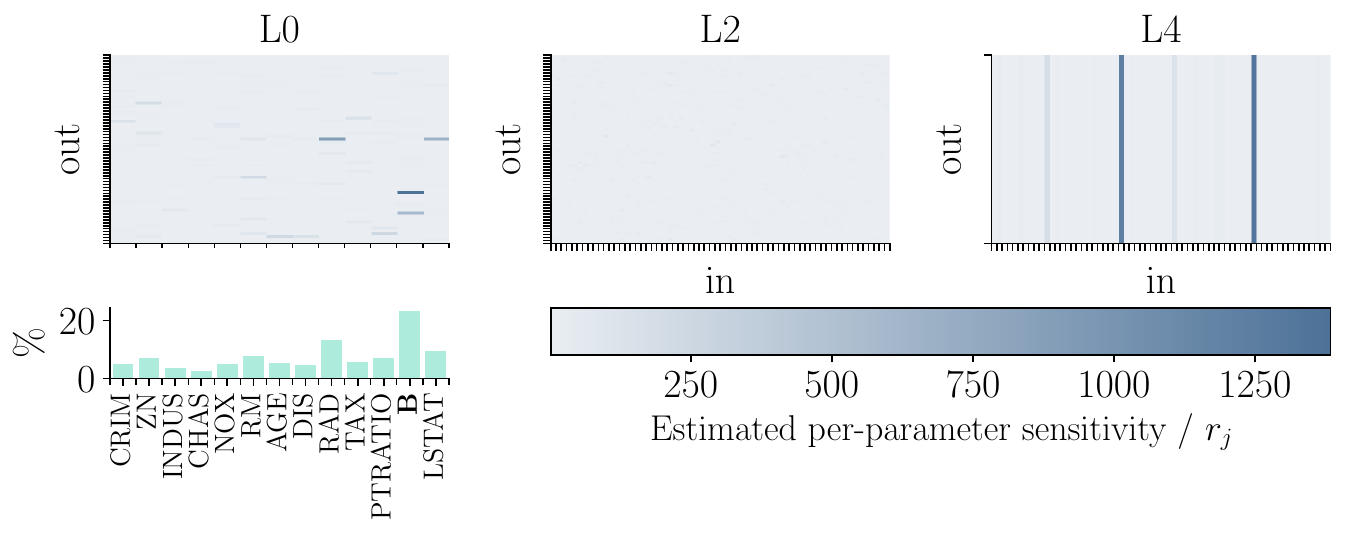}
\caption{\textit{BNN for the Boston UCI dataset under Gaussian reference.} Per-parameter and average input feature (\textcolor{mint}{\rule[0.5ex]{1.2em}{1.0pt}}) normalised sensitivity.}
\label{fig:bnn_weight_heatmaps_boston_gaussian}
\end{figure}

To perform \texttt{FDsens+}, we use candidate priors with the same
factorisation as the reference priors, i.e. the product neighbourhood
$\mathcal{Q}^{\otimes}_{r_{1:\paramdim}}$  from \Cref{prop:fd-independence} with the same radius for all $j$, $K=100$ and $l=10^4$.
The sensitivity over this neighbourhood is the sum of per-parameter sensitivities, so a separate sensitivity problem can
be solved for each parameter, making the approach tractable. \texttt{FDsens+} takes approximately $20$ minutes on average, compared with $30$ minutes for a single MCMC run. These timings are for sequential parameter optimisation, and parallelisation could further reduce the cost for our sensitivity measure.

Our first results, presented in \Cref{apptab:uci-sensitivity-per-layer}, use \texttt{FDsens+} to measure sensitivity to each network layer through their mean normalised per-parameter sensitivities. For the Gaussian reference prior, across all five datasets, the posterior is consistently least sensitive to Layer 2 (the middle layer): the average sensitivity of Layer 2 is approximately $78.5\%$ lower than that of Layer 0 (the input layer) and $85.9\%$ lower than that of Layer 4 (the final layer). Under the Student-$t$ reference prior, the opposite is observed: Layer 2 has the highest mean sensitivity for every dataset except Naval, highlighting how the choice of reference prior can have a significant impact on the importance of each layer.

We now focus on the Boston housing dataset, which has $13$ features used to predict the median home value in a given census tract in Boston \citep{HARRISON197881}.  Figure \ref{fig:bnn_weight_heatmaps_boston_gaussian} shows the per-parameter normalised estimated sensitivity, and provides a notion of feature importance through the lens of prior sensitivity. Aggregating these over the input-layer weights attached to each  feature allows us to define a
feature-level sensitivity as that feature's share of the total $L0$ prior sensitivity. See \Cref{appsubsec:bayesian_neural_network} for details.

This dataset was once a popular regression benchmark, but was removed from \texttt{scikit-learn} \citep{pedregosa2011scikit} in 2020 due to its inclusion of a covariate making use of the proportion of Black inhabitants (`B'). The dataset is now used in the \texttt{fairlearn} \citep{weerts2023fairlearn} package as a key example illustrating how bias can manifest in data, in this case through a covariate encoding a characteristic protected through anti-discrimination laws across many jurisdictions. Our sensitivity analysis lends further support to these concerns: not only is the BNN posterior using a problematic covariate, but we find that the posterior is also most sensitive to the prior on parameters linked to that covariate. 

\section{CONCLUSION}
This paper introduces a method for global prior sensitivity analysis using a nonparametric neighbourhood defined by a divergence ball centred at a reference prior. Our sieve estimator can be expressed as the solution to a generalised eigenvalue problem, and is therefore particularly computationally tractable.  Future work could explore alternative divergences for defining prior neighbourhoods; kernel Stein discrepancies \citep{chwialkowski2016kernel, liu2016kernelized} and weighted FDs \citep{barp2019minimum, altamirano2023robust} share the key advantages of the FD, namely avoiding normalising constants and yielding convex quadratic constraints, and could therefore warrant investigation. Connecting our nonparametric neighbourhoods to alternatives such as density-band models \citep{kassam1981robust, moreno1992bands} or other divergence-based neighbourhoods could also further improve interpretability.

\subsubsection*{Acknowledgements}
AO was supported by a UCL EPSRC DTP Mathematical Science scholarship [EP/W524335/1], CD and FXB were supported by the EPSRC grant [EP/Y022300/1], and FXB was additionally supported by [EP/Y011805/1].

\bibliography{paper_ref}

\newpage
\appendix
\crefalias{section}{appendix}
\crefalias{subsection}{appendix}

\begin{center}
    \LARGE\textbf{Supplementary Materials}
\end{center}

The supplementary materials are as follows. 
In \Cref{appsec:notation}, we summarise the notation used throughout the paper.
In  \Cref{appsec:proofs}, we provide the proofs of all our theoretical results. In \Cref{appsec:experiments}, we provide additional numerical experiments to complement the results in the main text.

\section{NOTATION} \label{appsec:notation}
See \Cref{tab:notation}.

\begin{table}[h!]
\centering
\caption{Summary of notation used throughout the paper.}
\label{tab:notation}
\small
\begin{tabular}{p{0.25\linewidth} p{0.68\linewidth}}
\toprule
\textbf{Notation} & \textbf{Description} \\
\midrule

$x_{1:n}=\{x_i\}_{i=1}^n$
    & Observed dataset, with $x_i \in \mathcal{X}\subseteq\mathbb{R}^{d_{\mathcal X}}$. \\
$\theta \in \Theta\subseteq\mathbb{R}^{d_\Theta}$
    & Model parameter and parameter space. \\
$\ell(\theta;x_{1:n})$
    & Likelihood evaluated at $\theta$. \\
$\mathcal{P}(\Theta)$
    & Set of probability measures on $\Theta$. \\
$\mathrm{FD}(P\Vert Q)$
    & Fisher divergence between probability distributions $P$ and $Q$. \\
$\mathcal{P}_{\mathrm{FD}}(\Theta)$
    & Class of priors for which the Fisher-divergence sensitivity is well defined. \\
$s_p(\theta)=\nabla_\theta\log p(\theta)$
    & Score function of a density $p$. \\
$\Pi,\pi$
    & Prior probability measure and its density. \\
$\Pi_{\mathrm{ref}},\pi_{\mathrm{ref}}$
    & Reference prior and its density. \\
$\tilde{\Pi}_{\mathrm{ref}},\tilde{\pi}_{\mathrm{ref}}$
    & Reference posterior and its density. \\
$Z,\;Z_{\mathrm{ref}}$
    & Normalising constant and the normalising constant under $\Pi_{\mathrm{ref}}$. \\
$\rho^{\mathrm{FD}}(\Pi)$
    & FD-based sensitivity between $\trueprior$ and $\candidateprior$. \\
$\mathcal{Q}_r$
    & FD-based neighbourhood of size $r$: $\{\Pi\in\mathcal{P}_{\mathrm{FD}}(\Theta):
       \mathrm{FD}(\Pi_{\mathrm{ref}}\Vert\Pi)\le r\}$. \\
$S^{\mathrm{FD}}(\mathcal{Q}_r)$
    & Global sensitivity over $\mathcal{Q}_r$. \\
$\mathcal{H}$
    & Reproducing kernel Hilbert space (RKHS). \\
$\kappa(\theta,\theta')$
    & Kernel associated with $\mathcal{H}$. \\
$\varrho_\kappa$
    & Spectral density of the kernel $\kappa$. \\
$\bar{\theta}_{1:K}$
    & Kernel centres used in the sieve approximation. \\
$\lambda=(\lambda_1,\ldots,\lambda_K)^\top$
    & Coefficients of the kernel exponential-family tilt. \\
$\Pi_K,\pi_K$
    & Kernel exponential-family candidate prior and its density. \\
$\mathcal{Q}_r^K$
    & $K$-dimensional sieve approximation to $\mathcal{Q}_r$. \\
$\mathrm{FD}(\Pi_{\mathrm{ref}}\Vert\Pi_K)$
    & Prior Fisher-divergence constraint. \\
$\tilde{\theta}_{1:m}\sim \trueposterior$
    & Samples from the reference posterior $\trueposterior$. \\
$\theta_{1:l}\sim \trueprior$
    & i.i.d. samples from the reference prior $\trueprior$. \\
$\widehat{\mathcal{Q}}_r^{K,l}$
    & Estimated $\mathcal{Q}_r^K$, using $\widehat{\mathrm{FD}}_{l}(\Pi_{\mathrm{ref}}\Vert\Pi_K)$ constraint. \\
$\widehat{\mathrm{FD}}_{l}(\Pi_{\mathrm{ref}}\Vert\Pi_K)$
    & Estimated $\mathrm{FD}(\Pi_{\mathrm{ref}}\Vert\Pi_K)$, using $\theta_{1:l} \sim \trueprior$. \\
$\widehat{\rho}^{\mathrm{FD}}_m(\Pi)$
    & Monte Carlo estimator of $\rho_{\mathrm{FD}}(\Pi)$ using $\tilde{\theta}_{1:m} \sim \trueposterior$ samples. \\
$\widehat S^{\mathrm{FD}}_m(\widehat{\mathcal{Q}}_r^{K,l})$
    & Estimated and approximated global sensitivity. \\
$\widehat S^{\mathrm{FD}}_m(\widehat{\mathcal{Q}}_r^{K,l}) / r$
    & Normalised $\widehat S^{\mathrm{FD}}_m(\widehat{\mathcal{Q}}_r^{K,l})$. \\
$J(\theta)$
    & Kernel-gradient matrix
      $(\nabla_\theta\kappa(\bar{\theta}_1,\theta),\ldots,
        \nabla_\theta\kappa(\bar{\theta}_K,\theta))
        \in\mathbb{R}^{d_\Theta\times K}$. \\
$A$, $\widehat A$
    & Population objective matrix and its sample counterpart
      $\frac{1}{m}\sum_{i=1}^m J(\widetilde{\theta}_i)^\top
      J(\widetilde{\theta}_i)$. \\
$A_c$, $\widehat A_c$
    & Population constraint matrix and its sample counterpart
      $\frac{1}{l}\sum_{j=1}^l J(\theta_j)^\top J(\theta_j)$. \\
$\mathcal{Q}_{\mathrm{Huber}}$
    & Huber contamination neighbourhood around $\Pi_{\mathrm{ref}}$ with contamination $\varepsilon$. \\
$\mathcal{U}, U, u$
    & Class of contamination distributions, contamination distribution and its density. \\

\bottomrule
\end{tabular}
\end{table}

\section{THEORY}\label{appsec:proofs}

In this section, we provide proofs of all theoretical results presented in the paper, as well as a small number of additional complementary results.

\subsection{Proof of \Cref{prop:fd-div}} \label{appsubsec:fd-divergence}
Our strategy for this proof will be to show that under the assumptions, the FD is a statistical divergence for prior distributions in $\mathcal{P}_{\FD}(\Theta)$. We will then show that if it is a divergence for prior distributions, then it must also be a divergence for the corresponding posterior distributions, which concludes the proof. 

\begin{proof}
Fix $\Pi \in\mathcal{P}_{\FD}(\Theta)$. Under part (A1.1) of
\Cref{assump:fd} and the definition of $\mathcal{P}_{\FD}(\Theta)$,
$\pi_{\mathrm{ref}},\pi\in C^1(\Theta)$ have the same open connected
support, and
$s_{\pi_{\mathrm{ref}}},s_\pi\in L^2(\trueprior)$.
Therefore, the conditions of Theorem 1 in
\citet{zhang2022towards}, applied here to the pair of prior
distributions $\trueprior$ and $\candidateprior$, are satisfied. Hence,
\begin{align}\label{eq:proof_prop1_1}
\FD(\trueprior\|\candidateprior)=0
\Leftrightarrow
\trueprior\equiv\candidateprior.
\end{align}
It remains to relate $\FD(\trueprior\|\candidateprior)$ to $\rho^{\FD}(\candidateprior)$.
Under part (A1.2) of \Cref{assump:fd}, the likelihood is strictly positive
$\trueprior$-almost everywhere. Therefore, using
$\tilde{\pi}_{\mathrm{ref}}(\theta)
=Z_{\mathrm{ref}}^{-1}\ell(\theta;x_{1:n})
\pi_{\mathrm{ref}}(\theta)$, we get
\begin{align}\label{eq:proof_prop1_2}
\rho^{\FD}(\candidateprior)=0
\quad\Leftrightarrow\quad
\mathbb{E}_{\theta\sim\trueprior}
\left[
\ell(\theta;x_{1:n})
\left\|
s_{\pi_{\mathrm{ref}}}(\theta)-s_\pi(\theta)
\right\|_2^2
\right]=0 \quad\Leftrightarrow\quad
\FD(\trueprior\|\candidateprior)=0.
\end{align}
Combining \eqref{eq:proof_prop1_1} with \eqref{eq:proof_prop1_2} gives
$\rho^{\FD}(\candidateprior)=0$ $\Leftrightarrow$
$\trueprior\equiv\candidateprior$, which concludes our proof.
\end{proof}

\subsection{Proof of \Cref{thm:exact-fd-sensitivity}}\label{appsec:exact-fd-sensitivity}

Our strategy for this proof will be to show the first equality in \Cref{eq:exact_sensitivity} by showing the right-hand side is an upper bound for the left-hand side, then constructing a sequence of priors in the neighbourhood whose sensitivity can match this upper bound in the limit. Finally, we show that the constant can be rewritten as the supremum of the ratio between the reference posterior and prior densities, which gives the second equality.

\begin{proof}
Let $M := Z_{\mathrm{ref}}^{-1}\|\ell(\cdot;x_{1:n})\|_{L^\infty(\Pi_{\mathrm{ref}})}$ so that we want to show that $S^{\FD}(\mathcal{Q}_r) = r M$. Part  (A1.2) of \Cref{assump:fd} ensures $0 < \|\ell(\cdot;x_{1:n})\|_{L^\infty(\Pi_{\mathrm{ref}})} < \infty$, and therefore we have that $Z_\mathrm{ref} \in (0,\infty)$ and $0<M<\infty$.

\paragraph{Step 1: Upper bound.}
For every candidate prior $\Pi\in\mathcal{Q}_r$, we have
\begin{align}
    \rho^{\FD}(\Pi)
    &= Z_{\mathrm{ref}}^{-1}\,\mathbb{E}_{\theta\sim\Pi_{\mathrm{ref}}}
        \Big[\ell(\theta;x_{1:n})\,\big\|s_{\pi_{\mathrm{ref}}}(\theta)-s_\pi(\theta)\big\|_2^2\Big] \nonumber \\
        &
    \le M \, \mathbb{E}_{\theta\sim\Pi_{\mathrm{ref}}}
        \Big[\big\|s_{\pi_{\mathrm{ref}}}(\theta)-s_\pi(\theta)\big\|_2^2\Big]\nonumber\\
        &
    = M\,\FD(\Pi_{\mathrm{ref}}\|\Pi) \nonumber\\
    &\le r M,
\end{align}
where the equalities follow from the definition of our QoI and \Cref{eq:FD_definition}, the 
first inequality uses the definition of the essential supremum, and the second inequality follows from $\Pi\in\mathcal{Q}_r$. Using the definition of FD sensitivity in \Cref{eq:global_sensitivity_nonparametric}, we therefore have
\begin{align}
\label{eq:proof_thm1_upperbound}
    S^{\FD}(\mathcal{Q}_r) = \sup_{\Pi \in \mathcal{Q}_r} \rho^{\FD}(\Pi) - \inf_{\Pi \in \mathcal{Q}_r} \rho^{\FD}(\Pi)= \sup_{\Pi \in \mathcal{Q}_r} \rho^{\FD}(\Pi) \leq r M,
\end{align}
where the last equality follows from the fact that $\Pi_{\mathrm{ref}}\in\mathcal{Q}_r$ and $\rho^{\FD}(\Pi_{\mathrm{ref}})=0$, and therefore
we have 
\begin{align}\label{eq:inf_is_zero}
\inf_{\Pi\in\mathcal{Q}_r}\rho^{\FD}(\Pi)=0.
\end{align}

\paragraph{Step 2: Lower bound.}
To establish a lower bound, we will construct a sequence of priors $\Pi_\varepsilon$ which are in our neighbourhood $\mathcal{Q}_r$ and for which the FD sensitivity satisfies $\rho^{\mathrm{FD}}(\Pi_\varepsilon)\ge r(M-\varepsilon)$. We will show that this can be achieved through an exponential tilt of the reference prior whose score differs from that of the reference in a region near the maximum of the likelihood. Scaling that perturbation will then conclude the proof since  $\rho^{\mathrm{FD}}(\Pi_\varepsilon)\ge r(M-\varepsilon) \uparrow  r M$ as $\varepsilon \rightarrow 0$.

First, we construct the region where the likelihood is nearly maximal. Fix some $\varepsilon\in(0,M)$, which will control the size of this region. By continuity of
$\theta\mapsto Z_{\mathrm{ref}}^{-1}\ell(\theta;x_{1:n})$ and $\theta \mapsto \pi_\mathrm{ref}(\theta)$, there is an open ball $B_\varepsilon \subset
\mathrm{supp}(\pi_{\mathrm{ref}})$ centred at a near-maximiser $\theta_0 \in \Theta$ of the likelihood on which both $\pi_{\mathrm{ref}}(\theta)>0$ and
$Z_{\mathrm{ref}}^{-1} \ell(\theta;x_{1:n}) > M-\varepsilon$ for all $\theta\in B_\varepsilon$.

We will now build a sequence of smooth bump functions with support on such balls. Let $C_c^\infty(B_\varepsilon)
=\{\varphi\in C^\infty(\mathbb R^{\paramdim}):
\operatorname{supp}(\varphi)\text{ is a compact subset of } B_\varepsilon\}$.
We can choose a tilt based on such a nonconstant $\varphi_\varepsilon\in C_c^\infty(B_\varepsilon)$,
extended by zero outside $B_\varepsilon$.
Such a function exists because $B_\varepsilon$ is a nonempty
open ball. Its gradient is continuous and compactly supported,
hence bounded, so
$
a_\varepsilon
:=
\mathbb{E}_{\theta\sim\Pi_{\mathrm{ref}}}
\left[\|\nabla_\theta\varphi_\varepsilon(\theta)\|_2^2\right]
<\infty$.
Moreover, $\varphi_\varepsilon$ cannot be constant on
$B_\varepsilon$, since it is nonzero and compactly supported
there. Thus its gradient is nonzero at some point and, by
continuity, on an open neighbourhood of that point.
Since $\pi_{\mathrm{ref}}>0$ throughout $B_\varepsilon$,
this neighbourhood has positive $\Pi_{\mathrm{ref}}$-probability,
and therefore $a_\varepsilon>0$.
Consequently,
$\nabla_\theta\varphi_\varepsilon\in L^2(\Pi_{\mathrm{ref}})$. Given this choice of tilt, we define our candidate prior $\Pi_\varepsilon$ through its density:
\begin{align*}
\pi_\varepsilon(\theta) \propto \exp(t_\varepsilon\varphi_\varepsilon(\theta))\pi_{\mathrm{ref}}(\theta),
\end{align*}
where $t_\varepsilon := \sqrt{r/a_\varepsilon}$ is the strength of the tilt. Before continuing, we now check that $\Pi_\varepsilon$ is sufficiently regular to be in $\mathcal{P}_{\FD}(\Theta)$.
Since $\varphi_\varepsilon$ is bounded, the normalising constant of $\pi_\varepsilon$ is finite and positive, so
$\Pi_\varepsilon$ is a well-defined probability measure with $\mathrm{supp}(\pi_\varepsilon)
= \mathrm{supp}(\pi_{\mathrm{ref}})$. Additionally, since $\varphi_\varepsilon \in C^\infty(\Theta)$ (by construction) and $\pi_{\text{ref}} \in C^{1}(\Theta)$ (from (A1.1) of \Cref{assump:fd}),  we have that $\pi_\varepsilon\in C^1(\Theta)$ using the product rule of differentiation. Finally, we can write the score of $\pi_{\varepsilon}$ as 
$s_{\pi_\varepsilon} = s_{\pi_{\mathrm{ref}}} + t_\varepsilon \nabla_\theta \varphi_\varepsilon$. Since we know that $s_{\pi_\text{ref}} \in L^2(\trueprior)$ (from (A1.1) in \Cref{assump:fd}), and $\nabla_\theta \varphi_\varepsilon \in L^2(\Pi_{\mathrm{ref}})$ (since $a_\varepsilon < \infty$), we have that 
$s_{\pi_\varepsilon} \in L^2(\Pi_{\mathrm{ref}})$. Combining these conditions on the support, differentiability and integrability of the score guarantees that $\Pi_\varepsilon\in\mathcal{P}_{\FD}(\Theta)$. 

We can therefore compute how far $\Pi_\varepsilon$ is from $\trueprior$ in FD:
\begin{align*}
    \FD(\Pi_{\mathrm{ref}}\|\Pi_\varepsilon)
    =  \mathbb{E}_{\theta\sim\Pi_{\mathrm{ref}}}
   \left[
\|s_{\pi_{\mathrm{ref}}}(\theta)
     -s_{\pi_\varepsilon}(\theta)\|_2^2
   \right] 
    = t_\varepsilon^2\,\mathbb{E}_{\theta\sim\Pi_{\mathrm{ref}}}[\|\nabla_\theta\varphi_\varepsilon(\theta)\|_2^2]
    = t_\varepsilon^2 a_\varepsilon = r.
\end{align*}
This shows this prior is in our neighbourhood (i.e. $\Pi_\varepsilon\in\mathcal{Q}_r$), and in fact sits exactly on the boundary of $\mathcal{Q}_r$. Now that we have a valid candidate prior, we can compute the corresponding value of our QoI:
\begin{align} \label{eq:proof_thm1_lowerbound_posteriorFD}
    \rho^{\FD}(\Pi_\varepsilon)
     = \mathbb{E}_{\theta\sim\trueposterior}
   \left[
   \|s_{\pi_{\mathrm{ref}}}(\theta)
     -s_{\pi_\varepsilon}(\theta)\|_2^2
   \right] 
   &= t_\varepsilon^2
   \,\mathbb{E}_{\theta\sim\trueposterior}
   \left[
   \|\nabla_\theta\varphi_\varepsilon(\theta)\|_2^2
   \right] \nonumber \\
   & = t_\varepsilon^2 Z_{\mathrm{ref}}^{-1}\,\mathbb{E}_{\theta\sim\Pi_{\mathrm{ref}}}
        \big[\ell(\theta;x_{1:n})\|\nabla_\theta\varphi_\varepsilon(\theta)\|_2^2\big]  \nonumber \\
&\ge t_\varepsilon^2(M-\varepsilon)
   \mathbb{E}_{\theta\sim\Pi_{\mathrm{ref}}}
   \left[
   \|\nabla_\theta\varphi_\varepsilon(\theta)\|_2^2
   \right]  \nonumber \\
    & = t_\varepsilon^2  (M-\varepsilon) a_\varepsilon \nonumber \\ & = r(M-\varepsilon).
\end{align}
Here the first equality follows from 
\Cref{eq:FD_definition}, the second equality follows from the fact that $s_{\pi_\varepsilon} - s_{\pi_{\mathrm{ref}}} = t_\varepsilon \nabla_\theta \varphi_\varepsilon$ by construction, and the third equality follows from Bayes' theorem and a change of measure. The inequality follows from the fact that $\nabla_\theta\varphi_\varepsilon$ vanishes outside
$B_\varepsilon$, and that inside $B_\varepsilon$,   $Z_{\text{ref}}^{-1} \ell(\theta;x_{1:n})\geq (M-\varepsilon)$ by construction. Finally, the last two equalities are obtained through the definition of $a_\varepsilon$ and $t_\varepsilon$.

Building on \Cref{eq:proof_thm1_lowerbound_posteriorFD}, we can lower bound the FD sensitivity in $\mathcal{Q}_r$: 
\begin{align*}
    S^{\FD}(\mathcal{Q}_r)  = \sup_{\Pi \in \mathcal{Q}_r} \rho^{\FD}(\Pi) - \inf_{\Pi \in \mathcal{Q}_r} \rho^{\FD}(\Pi)
    = \sup_{\Pi \in \mathcal{Q}_r} \rho^{\FD}(\Pi)
    \ge \rho^{\FD}(\Pi_\varepsilon)
     \geq r(M-\varepsilon)
\end{align*} 
for every $\varepsilon\in(0,M)$, where the second equality follows from \Cref{eq:inf_is_zero}.   Letting
$\varepsilon\downarrow0$ gives 
\begin{align}\label{eq:proof_thm1_lowerbound}
    S^{\FD}(\mathcal{Q}_r)\ge r(M-\varepsilon) \uparrow r M,
\end{align}
which concludes the derivation of our lower bound.

\paragraph{Step 3: Final equation.}
Combining the upper bound (\Cref{eq:proof_thm1_upperbound}) and lower bound (\Cref{eq:proof_thm1_lowerbound}) gives $S^{\FD}(\mathcal{Q}_r) = r M$,
as claimed.

\paragraph{Step 4: Density-ratio representation.}
It remains to derive the second equality in \Cref{eq:exact_sensitivity}. Write $U:=\mathrm{supp}(\pi_{\mathrm{ref}})$, which is open and on which $\pi_{\mathrm{ref}}>0$ by (A1.1) of \Cref{assump:fd}; the ratio $\tilde\pi_{\mathrm{ref}}/\pi_{\mathrm{ref}}$ is only defined on $U$. By Bayes' theorem (\Cref{eq:bayesianinference}), for every $\theta\in U$,
\begin{align*}
    \frac{\tilde\pi_{\mathrm{ref}}(\theta)}{\pi_{\mathrm{ref}}(\theta)}
    = \frac{Z_{\mathrm{ref}}^{-1}\ell(\theta;x_{1:n})\pi_{\mathrm{ref}}(\theta)}{\pi_{\mathrm{ref}}(\theta)}
    = Z_{\mathrm{ref}}^{-1}\ell(\theta;x_{1:n}).
\end{align*}
It therefore suffices to show that $\|\ell(\cdot;x_{1:n})\|_{L^\infty(\Pi_{\mathrm{ref}})}=\sup_{\theta\in U}\ell(\theta;x_{1:n})$, i.e.\ that the essential supremum coincides with the pointwise supremum on $U$.

\emph{Upper bound.} Since $\Pi_{\mathrm{ref}}(\Theta\setminus U)=0$ and $\ell(\theta;x_{1:n})\le\sup_{\theta'\in U}\ell(\theta';x_{1:n})$ for every $\theta\in U$, this inequality holds $\Pi_{\mathrm{ref}}$-almost everywhere, and hence $\|\ell(\cdot;x_{1:n})\|_{L^\infty(\Pi_{\mathrm{ref}})}\le\sup_{\theta\in U}\ell(\theta;x_{1:n})$.

\emph{Lower bound.} Fix $\theta_0\in U$ and $\eta>0$. Since $\ell(\cdot;x_{1:n})$ is continuous by (A1.2) of \Cref{assump:fd} and $U$ is open, there exists an open ball $B\subseteq U$ centred at $\theta_0$ such that $\ell(\theta;x_{1:n})>\ell(\theta_0;x_{1:n})-\eta$ for all $\theta\in B$. Since $\pi_{\mathrm{ref}}>0$ on $B$, we have $\Pi_{\mathrm{ref}}(B)=\int_B\pi_{\mathrm{ref}}(\theta)\,d\theta>0$. Hence the set on which $\ell(\cdot;x_{1:n})$ exceeds $\ell(\theta_0;x_{1:n})-\eta$ has positive $\Pi_{\mathrm{ref}}$-probability, so by definition of the essential supremum, $\|\ell(\cdot;x_{1:n})\|_{L^\infty(\Pi_{\mathrm{ref}})}\ge\ell(\theta_0;x_{1:n})-\eta$. Since $\theta_0\in U$ and $\eta>0$ were arbitrary, $\|\ell(\cdot;x_{1:n})\|_{L^\infty(\Pi_{\mathrm{ref}})}\ge\sup_{\theta\in U}\ell(\theta;x_{1:n})$.

Combining both bounds and multiplying by $Z_{\mathrm{ref}}^{-1}$ gives
\begin{align*}
    M = Z_{\mathrm{ref}}^{-1}\|\ell(\cdot;x_{1:n})\|_{L^\infty(\Pi_{\mathrm{ref}})}
    = \sup_{\theta\in\mathrm{supp}(\pi_{\mathrm{ref}})}\frac{\tilde\pi_{\mathrm{ref}}(\theta)}{\pi_{\mathrm{ref}}(\theta)},
\end{align*}
which is finite by (A1.2). Together with Step 3, this proves both equalities in \Cref{eq:exact_sensitivity}.

\end{proof}

\subsection{Consequences of \Cref{ass:kernel}}\label{appsubsec:kernel-consequences}

\begin{lemma}\label{applem:kernel}
Suppose \Cref{ass:kernel} holds. Then there exists a continuous, even function $\varrho_\kappa:\mathbb{R}^{\paramdim}\to(0,\infty)$ such that $\kappa(\theta,\theta')=\int_{\mathbb{R}^{\paramdim}}e^{i\zeta^\top(\theta-\theta')}\varrho_\kappa(\zeta)\,d\zeta$ for all $\theta,\theta'\in\mathbb{R}^{\paramdim}$, and
\begin{align*}
B_\kappa:=\int_{\mathbb{R}^{\paramdim}}\varrho_\kappa(\zeta)\,d\zeta<\infty,
\qquad
C_\kappa:=\left(\int_{\mathbb{R}^{\paramdim}}\|\zeta\|_2^2\,\varrho_\kappa(\zeta)\,d\zeta\right)^{1/2}<\infty.
\end{align*}
Moreover, for all $\theta,\theta'\in\mathbb{R}^{\paramdim}$, $|\kappa(\theta,\theta')|\le B_\kappa$ and $\|\nabla_\theta\kappa(\theta',\theta)\|_2\le L_\kappa:=\int_{\mathbb{R}^{\paramdim}}\|\zeta\|_2\,\varrho_\kappa(\zeta)\,d\zeta\le B_\kappa^{1/2}C_\kappa<\infty$.
\end{lemma}

\begin{proof}
By translation invariance, $\kappa(\theta,\theta')=\psi(\theta-\theta')$ for a positive definite function $\psi\in C^2(\mathbb{R}^{\paramdim})$. By Bochner's theorem and \Cref{ass:kernel}, $\psi(x)=\int e^{i\zeta^\top x}\varrho_\kappa(\zeta)\,d\zeta$ with $\varrho_\kappa$ continuous and strictly positive, and $B_\kappa=\psi(0)<\infty$. Since $\kappa$ is real-valued and symmetric, $\psi(x)=\psi(-x)$, so $\varrho_\kappa$ is even.

For the second moment, fix a coordinate $j$ and let $e_j$ denote the $j$th standard basis vector. Since $\varrho_\kappa$ is even, for $h>0$,
\begin{align*}
\frac{2\psi(0)-\psi(he_j)-\psi(-he_j)}{h^2}
=\int\frac{2\big(1-\cos(h\zeta_j)\big)}{h^2}\,\varrho_\kappa(\zeta)\,d\zeta.
\end{align*}
As $h\to0$, the left-hand side converges to $-\partial_j^2\psi(0)$ since $\psi\in C^2$, and the integrand converges pointwise to $\zeta_j^2\varrho_\kappa(\zeta)$. By Fatou's lemma, $\int\zeta_j^2\varrho_\kappa(\zeta)\,d\zeta\le-\partial_j^2\psi(0)<\infty$. Summing over $j$ gives $C_\kappa<\infty$.

Finally, $|\kappa(\theta,\theta')|\le\int|e^{i\zeta^\top(\theta-\theta')}|\varrho_\kappa(\zeta)\,d\zeta=B_\kappa$. By the Cauchy--Schwarz inequality in $L^2(\varrho_\kappa)$, $L_\kappa\le B_\kappa^{1/2}C_\kappa<\infty$, so $\zeta\mapsto\|\zeta\|_2\varrho_\kappa(\zeta)$ is integrable. Differentiating under the integral sign, justified by dominated convergence, gives $\nabla_\theta\kappa(\theta',\theta)=\int(-i\zeta)\,e^{i\zeta^\top(\theta'-\theta)}\varrho_\kappa(\zeta)\,d\zeta$, and hence $\|\nabla_\theta\kappa(\theta',\theta)\|_2\le L_\kappa$.
\end{proof}

\subsection{Proof of \Cref{prop:kef-validity-richness}}
\label{appsubsec:approx_with_kef}

Before starting, we recall from \Cref{applem:kernel} that $|\kappa(\theta,\theta')| \le B_\kappa$ and $\|\nabla_\theta \kappa(\theta',\theta)\|_2 \le L_\kappa$ for all $\theta,\theta'$, with $B_\kappa, L_\kappa < \infty$. We are now ready to prove each part of the theorem, one at a time.

\begin{proof}
\textbf{Part (i).} To prove this first part, we use \Cref{applem:kernel} to show that the corresponding exponential family model $\Pi_K$ has a valid density $\pi_K$.

Fix $K\in\mathbb{N}$ and $\lambda\in\mathbb{R}^K$, and write
$f_\lambda := \sum_{i=1}^K \lambda_i \kappa(\bar\theta_i,\cdot)$. Since $|\kappa(\theta,\theta')|\le B_\kappa$,
we have $|f_\lambda(\theta)| \leq  \sum_{i=1}^K |\lambda_i \kappa(\bar\theta_i,\cdot)| \le B_\kappa\|\lambda\|_1 =: M_\lambda$ for all $\theta\in\Theta$.
Since $\pi_{\mathrm{ref}}$ is a density and therefore integrates to one, the normalising constant 
$Z_K(\lambda) := \int_\Theta \exp(f_\lambda(\theta))\pi_{\mathrm{ref}}(\theta)\,d\theta$
satisfies 
\begin{align*}
    Z_K(\lambda)
\leq \sup_{\theta' \in \Theta}\exp(f_\lambda(\theta')) \int_\Theta \pi_{\mathrm{ref}}(\theta)\,d\theta \leq \exp(M_{\lambda}) <\infty.
\end{align*} Similarly, we have
\begin{align*}
    Z_K(\lambda)
\geq \inf_{\theta' \in \Theta}\exp(f_\lambda(\theta')) \int_\Theta \pi_{\mathrm{ref}}(\theta)\,d\theta \geq \exp(-M_{\lambda})>0.
\end{align*}
Hence
$\pi_K$ is a non-negative function, and has a finite normalisation constant and hence integrates to one;
i.e.\ it is a well-defined probability density function.

\textbf{Part (ii).}  We now verify that $\mathcal{Q}_r^K \subseteq \mathcal{Q}_r \subseteq \mathcal{P}_{\FD}(\Theta)$. Since $\mathcal{Q}_r \subseteq \mathcal{P}_{\FD}(\Theta)$ holds by construction, we only need to verify that $\mathcal{Q}_r^K \subseteq \mathcal{Q}_r$.

Fix some $\Pi_K \in \mathcal{Q}_r$. We now verify $\Pi_K\in\mathcal{P}_{\FD}(\Theta)$, which requires verifying the corresponding support, smoothness, and integrability conditions. \vspace{-2mm}
\begin{itemize}
    \item \emph{Support:} Following the bounds derived in (i), we have that $\exp(f_\lambda)/Z_K(\lambda)\in[\exp(-2M_\lambda),\exp(2M_\lambda)]$. Therefore, we have that  $\pi_K(\theta)>0$
if and only if  $\pi_{\mathrm{ref}}(\theta)>0$, and hence $\mathrm{supp}(\pi_K)=\mathrm{supp}(\pi_{\mathrm{ref}})$.

\item \emph{Smoothness:} Recall that $\kappa(\bar\theta_i,\cdot) \in C^1(\Theta)$ for all $\bar{\theta}_i$ by \Cref{ass:kernel}, and hence
$\exp(f_\lambda(\cdot))\in C^1(\Theta)$.  Since we also have that $\pi_{\mathrm{ref}}\in C^1(\Theta)$ from \Cref{assump:fd}, the
product rule gives $\pi_K\in C^1(\Theta)$.

\item \emph{Integrability:} The score of the candidate prior is
$s_{\pi_K} = \nabla f_\lambda + s_{\pi_{\mathrm{ref}}}$ $\trueprior$-almost everywhere. Therefore
\begin{align*}
    \|s_{\pi_K}\|_{L^2(\trueprior)} \leq \| \nabla f_\lambda\|_{L^2(\trueprior)}+\|s_{\truepriordensity}\|_{L^2(\trueprior)} \leq L_\kappa\|\lambda\|_1 + \|s_{\truepriordensity}\|_{L^2(\trueprior)},
\end{align*}
where we used that $\|\nabla f_\lambda\|_2 \le L_\kappa\|\lambda\|_1$ uniformly and the second term is finite by \Cref{assump:fd}. Hence
$s_{\pi_K}\in L^2(\Pi_{\mathrm{ref}})$.
\end{itemize}   
\vspace{-2mm}
This shows that $\Pi_K\in\mathcal{P}_{\FD}(\Theta)$. Additionally, we have that $\FD(\Pi_{\mathrm{ref}}\|\Pi_K)\le r$ by definition/construction, so $\Pi_K \in \mathcal{Q}_r$. Since our choice of $\Pi_K \in \mathcal{Q}_r$ was arbitrary, we have $Q_{r}^K \subseteq \mathcal{Q}_r$.

\textbf{Part (iii).} The last part of this proof consists of showing that $
 S^{\FD}(\mathcal Q_r^K)\uparrow S^{\FD}(\mathcal Q_r)$ as $K\to\infty$. Taking $\lambda=0$ gives
$\Pi_{\mathrm{ref}}\in\mathcal{Q}_r^K\subseteq\mathcal{Q}_r$ with $\rho^{\FD}(\Pi_{\mathrm{ref}})=0$. Thus, the infima over $\mathcal{Q}_r^K$ and $\mathcal{Q}_r$ both equal zero and 
\begin{align*}
    S^{\FD}(\mathcal{Q}_r^K) = \sup_{\Pi\in\mathcal{Q}_r^K}\rho^{\FD}(\Pi) \leq \sup_{\Pi\in\mathcal{Q}_r}\rho^{\FD}(\Pi) = S^{\FD}(\mathcal{Q}_r),
\end{align*}
where we used  $\mathcal{Q}_r^K \subseteq \mathcal{Q}_r$.
Since the centres of $\mathcal{Q}_r^K$ are the first $K$ elements of the sequence $(\bar\theta_k)_{k\ge1}$, setting $\lambda_{K+1}=0$ shows that $\mathcal{Q}_r^K\subseteq\mathcal{Q}_r^{K+1}$ and $S^{\FD}(\mathcal{Q}_r^K)$ is nondecreasing in $K$. 
By \Cref{thm:exact-fd-sensitivity}, $S^{\FD}(\mathcal{Q}_r) = rM$ with $M=  Z_{\mathrm{ref}}^{-1}\|\ell(\cdot;x_{1:n})\|_{L^\infty(\Pi_{\mathrm{ref}})}$. Thus, it suffices to show that
$\liminf_{K\to\infty} S^{\FD}(\mathcal{Q}_r^K) \ge r(M-\varepsilon)$ for every $\varepsilon\in(0,M)$ to show the required lower bound is reached in the limit.

Our strategy to achieve this will be to approximate the near-optimal exponential tilts $\pi_\varepsilon(\theta)\propto\exp\big(t_\varepsilon\varphi_\varepsilon(\theta)\big)\pi_{\mathrm{ref}}(\theta)$ used in the proof of \Cref{thm:exact-fd-sensitivity}, where $\varphi_\varepsilon$ is a smooth bump supported on a ball $B_\varepsilon$ on which the likelihood is nearly maximal, and $t_\varepsilon=\sqrt{r/a_\varepsilon}$ places $\Pi_\varepsilon$ on the boundary of $\mathcal{Q}_r$ with $\rho^{\FD}(\Pi_\varepsilon)\geq r(M-\varepsilon)$. Since $\varphi_\varepsilon$ is generally not a finite kernel expansion, $\Pi_\varepsilon$ need not belong to $\mathcal{Q}_r^K$, and we instead approximate it by tilts belonging to the sieve. We break this into five steps. Since the FD depends only on score differences, and hence only on the gradient of the tilting function, it suffices to approximate $\nabla_\theta\varphi_\varepsilon$ uniformly. We first show that the RKHS norm controls gradients uniformly (Step 1), and that finite kernel expansions approximate the gradients of RKHS functions on the support of the reference prior (Step 2). We then use Fourier truncation to approximate smooth, compactly supported functions such as $\varphi_\varepsilon$ by RKHS functions (Step 3). Combining these steps, we approximate $\nabla_\theta\varphi_\varepsilon$ by gradients of finite kernel expansions and rescale the latter, analogously to $t_\varepsilon$, so that the prior FD equals $r$ (Step 4). Finally, we show that the posterior FDs of the resulting sieve priors converge to $\rho^{\FD}(\Pi_\varepsilon)$, providing the required lower bound (Step 5).

\paragraph{Step 1: RKHS norm controls gradients uniformly.}
Let $\mathcal{H}$ denote the RKHS on $\mathbb{R}^{\paramdim}$ of $\kappa$ with spectral density $\varrho_\kappa$ from \Cref{applem:kernel}. Every $h\in\mathcal{H}$ is
$h(\theta) = \int_{\mathbb{R}^{d_\Theta}} a(\zeta)\, e^{i\zeta^\top\theta}\,\varrho_\kappa(\zeta)\,d\zeta$
with $a\in L^2(\varrho_\kappa)$, $a(-\zeta)=\overline{a(\zeta)}$, and $\|h\|_{\mathcal{H}} = \|a\|_{L^2(\varrho_\kappa)}$ (see Chapter 10 of \citet{wendland2004scattered}). By the Cauchy--Schwarz inequality in
$L^2(\varrho_\kappa)$,
\begin{align}\label{eq:cs-domination}
  \int_{\mathbb{R}^{d_\Theta}} \|\zeta\|_2\,|a(\zeta)|\,\varrho_\kappa(\zeta)\,d\zeta
  \le C_\kappa\,\|a\|_{L^2(\varrho_\kappa)},
\end{align}
where $C_\kappa <\infty$ by \Cref{applem:kernel}. Since $|e^{ix}-1|\le|x|$ for $x\in\mathbb{R}$, the difference
quotients of $h$ have integrands dominated by $\zeta\mapsto\|\zeta\|_2\,|a(\zeta)|\,\varrho_\kappa(\zeta)$,
which is integrable by \eqref{eq:cs-domination}. By the dominated convergence theorem,
$\nabla h(\theta) = \int_{\mathbb{R}^{d_\Theta}} i\zeta\, a(\zeta)\, e^{i\zeta^\top\theta}\,\varrho_\kappa(\zeta)\,d\zeta$,
and $\nabla h$ is continuous. Finally, by the triangle inequality for integrals,
$|i|=|e^{i\zeta^\top\theta}|=1$, and \eqref{eq:cs-domination},
\begin{align*}
  \|\nabla h(\theta)\|_2
  \le \int_{\mathbb{R}^{d_\Theta}} \|\zeta\|_2\,|a(\zeta)|\,\varrho_\kappa(\zeta)\,d\zeta
  \le C_\kappa\,\|a\|_{L^2(\varrho_\kappa)} = C_\kappa\,\|h\|_{\mathcal{H}}.
\end{align*}
Since the right-hand side does not depend on $\theta$,
\begin{align}\label{appeq:embedding}
\sup_{\theta\in\mathbb{R}^{d_\Theta}} \|\nabla h(\theta)\|_2 \le C_\kappa \|h\|_{\mathcal{H}}
\end{align}
for all $h\in\mathcal{H}$.

\paragraph{Step 2: The sieve approximates gradients of RKHS functions.}
For $K\in\mathbb{N}$, let
$\mathcal{H}_K := \mathrm{span}\{\kappa(\bar\theta_i,\cdot): 1\le i\le K\}\subseteq\mathcal{H}$. Since the centres of $\mathcal{H}_K$ are the first $K$ elements of $(\bar\theta_k)_{k\ge1}$, the spaces are nested, $\mathcal{H}_K\subseteq\mathcal{H}_{K+1}$. Let $P_K$
denote the orthogonal projection onto $\mathcal{H}_K$, which is well defined since $\mathcal{H}_K$ is
finite-dimensional. Let the closure be $\mathcal{H}_\infty := \overline{\bigcup_{K\ge1}\mathcal{H}_K}$, and let $P$ be the
orthogonal projection onto $\mathcal{H}_\infty$. 

Fix $h\in\mathcal{H}$. First, we show that $P_K h\to Ph$ in $\mathcal{H}$. Since
$\mathcal{H}_K\subseteq\mathcal{H}_\infty$, we have $P_K h = P_K(Ph - Ph + h) = P_K(Ph) + P_K(h-Ph) = P_K(Ph)$, so $P_K h$ is the best approximation
of $Ph$ in $\mathcal{H}_K$. As the spaces are nested, $\|P_Kh-Ph\|_{\mathcal{H}}$ is nonincreasing in $K$. Fix $\epsilon>0$. Since $Ph \in \mathcal{H}_\infty$, there exists a point $g \in \bigcup_K\mathcal{H}_K$ within $\epsilon$ of $Ph$, such that $\|g-Ph\|_{\mathcal{H}}<\epsilon$. There exists $K_0$, such that for $K \geq K_0$ nesting gives $g\in\mathcal{H}_{K_0} \subseteq \mathcal{H}_K$ and hence
$\|P_Kh-Ph\|_{\mathcal{H}}\le\|g-Ph\|_{\mathcal{H}}<\epsilon$ for all $K\ge K_0$. Since the sequence is non-negative, non-increasing and eventually smaller than any $\epsilon > 0$,
$\|P_Kh-Ph\|_{\mathcal{H}}\downarrow0$.

Second, we show that $h$ and $Ph$ have the same gradient on $\mathrm{supp}(\pi_{\mathrm{ref}})$. Since $h-Ph$ is orthogonal to
$\mathcal{H}_\infty$, which contains every $\kappa(\bar\theta_i,\cdot)$, the reproducing property gives
$(h-Ph)(\bar\theta_i) = \langle h-Ph,\kappa(\bar\theta_i,\cdot)\rangle_{\mathcal{H}} = 0$ for all $i\ge1$.
By Step 1, $h-Ph$ is continuous. Since the centres are dense in $\Theta$, it follows that $h-Ph=0$ on
$\Theta$. As $\mathrm{supp}(\pi_{\mathrm{ref}})\subseteq\Theta$ is open by \Cref{assump:fd}, also $\nabla(h-Ph)=0$ on $\mathrm{supp}(\pi_{\mathrm{ref}})$.

Combining these two facts with \eqref{appeq:embedding} applied to $P_Kh-Ph\in\mathcal{H}$,
\begin{align}\label{eq:sieve-gradient}
\sup_{\theta\in\mathrm{supp}(\pi_{\mathrm{ref}})}\big\|\nabla(P_Kh)(\theta)-\nabla h(\theta)\big\|_2
  = \sup_{\theta\in\mathrm{supp}(\pi_{\mathrm{ref}})}\big\|\nabla(P_Kh-Ph)(\theta)\big\|_2
  \le C_\kappa\,\|P_Kh-Ph\|_{\mathcal{H}}
  \;\downarrow\; 0
\end{align}
as $K\to\infty$.
Note that $P_Kh\in\mathcal{H}_K$.

\paragraph{Step 3: Approximating a smooth bump.}
Fix a non-zero function $\psi\in C_c^\infty(\mathbb{R}^{d_\Theta})$ and write it through its Fourier representation
\begin{align*}
  \psi(\theta) = \int_{\mathbb{R}^{d_\Theta}}\hat\psi(\zeta)\,e^{i\zeta^\top\theta}\,d\zeta,
  \qquad
  \hat\psi(\zeta) := (2\pi)^{-d_\Theta}\int_{\mathbb{R}^{d_\Theta}}\psi(\theta)\,e^{-i\zeta^\top\theta}\,d\theta .
\end{align*}
Since $\psi$ is smooth and compactly supported, $\hat\psi$ is a Schwartz function, so $\int_{\mathbb{R}^{d_\Theta}}\|\zeta\|_2\,|\hat\psi(\zeta)|\,d\zeta<\infty$ and, as in Step~1,
$\nabla\psi(\theta)=\int_{\mathbb{R}^{d_\Theta}} i\zeta\,\hat\psi(\zeta)\,e^{i\zeta^\top\theta}\,d\zeta$. Moreover,
$\hat\psi(-\zeta)=\overline{\hat\psi(\zeta)}$ since $\psi$ is real-valued.

The function $\psi$ itself need not belong to $\mathcal{H}$; we therefore remove its high-frequency content. For a frequency cutoff $R>0$, define the band-limited function
\begin{align*}
  \psi_R(\theta) := \int_{\|\zeta\|_2\le R}\hat\psi(\zeta)\,e^{i\zeta^\top\theta}\,d\zeta,
\end{align*}
which retains only the Fourier components of $\psi$ with $\|\zeta\|_2\le R$, and is real-valued since $\hat\psi(-\zeta)=\overline{\hat\psi(\zeta)}$ and the ball is symmetric. Since $\varrho_\kappa$ is continuous and strictly positive, $m_R:=\min_{\|\zeta\|_2\le R}\varrho_\kappa(\zeta)>0$. Hence the coefficient function
$c_R := \mathbf{1}_{\{\|\zeta\|_2\le R\}}\,\hat\psi/\varrho_\kappa$ satisfies $c_R(-\zeta)=\overline{c_R(\zeta)}$ and
\begin{align*}
  \int_{\mathbb{R}^{d_\Theta}}|c_R(\zeta)|^2\,\varrho_\kappa(\zeta)\,d\zeta
  = \int_{\|\zeta\|_2\le R}\frac{|\hat\psi(\zeta)|^2}{\varrho_\kappa(\zeta)}\,d\zeta
  \le m_R^{-1}\int_{\mathbb{R}^{d_\Theta}}|\hat\psi(\zeta)|^2\,d\zeta < \infty,
\end{align*}
so $c_R$ is an admissible coefficient function in the sense of Step~1. Thus, $\psi_R\in\mathcal{H}$ with $\|\psi_R\|_{\mathcal{H}}=\|c_R\|_{L^2(\varrho_\kappa)}$. Finally, since differentiation multiplies the Fourier transform by $i\zeta$, the gradient error is controlled by the discarded high frequencies:
\begin{align}\label{eq:truncation}
\sup_{\theta\in\mathbb{R}^{d_\Theta}}\|\nabla\psi_R(\theta)-\nabla\psi(\theta)\|_2
  \le \int_{\|\zeta\|_2>R}\|\zeta\|_2\,|\hat\psi(\zeta)|\,d\zeta
  \longrightarrow 0
\end{align}
as $R\to\infty$, by dominated convergence.

\paragraph{Step 4: A near-optimal tilt in the sieve.}
We now approximate the near-optimal exponential tilt $\Pi_\varepsilon$ from the proof of \Cref{thm:exact-fd-sensitivity} by an element of the sieve. To make the construction self-contained, we first recall the choice of $B_\varepsilon$ and $\varphi_\varepsilon$. Fix $\varepsilon\in(0,M)$.

\emph{Choice of the ball.}
Let $E_\varepsilon:=\{\theta\in\Theta:\ell(\theta;x_{1:n})/Z_{\mathrm{ref}}>M-\varepsilon\}$. By definition of the essential
supremum, $\Pi_{\mathrm{ref}}(E_\varepsilon)>0$; since $\Pi_{\mathrm{ref}}(\Theta\setminus\mathrm{supp}(\pi_{\mathrm{ref}}))=0$, there exists
$\theta_0\in E_\varepsilon\cap\mathrm{supp}(\pi_{\mathrm{ref}})$. As $\ell(\cdot\,;x_{1:n})$ is continuous by \Cref{assump:fd} and $\mathrm{supp}(\pi_{\mathrm{ref}})$ is
open, there is an open ball $B_\varepsilon\subseteq\mathrm{supp}(\pi_{\mathrm{ref}})$ centred at $\theta_0$ such that
\begin{align}\label{eq:ball-lik}
  \ell(\theta;x_{1:n})/Z_{\mathrm{ref}} > M-\varepsilon
\end{align}
for all $\theta\in B_\varepsilon$. This is the ball used in the proof of \Cref{thm:exact-fd-sensitivity}.

\emph{Choice of the bump.}
As in the proof of \Cref{thm:exact-fd-sensitivity}, let $\varphi_\varepsilon\in C_c^\infty(B_\varepsilon)$ be nonconstant. Then $\nabla_\theta\varphi_\varepsilon$ is
not identically zero and, by continuity, $\nabla_\theta\varphi_\varepsilon\neq0$ on a non-empty open set $U\subseteq B_\varepsilon$, on which $\pi_{\mathrm{ref}}>0$. Recall
\begin{align*}
  a_\varepsilon := \mathbb{E}_{\theta\sim \trueprior}\big[\|\nabla_\theta\varphi_\varepsilon(\theta)\|_2^2\big],
  \qquad\text{and define}\qquad
  b_\varepsilon := \mathbb{E}_{\theta\sim\trueposterior}\big[\|\nabla_\theta\varphi_\varepsilon(\theta)\|_2^2\big].
\end{align*}
Both are finite since $\nabla_\theta\varphi_\varepsilon$ is bounded, and $a_\varepsilon>0$. These are, respectively, the prior and posterior FDs of the unit-strength tilt $\varphi_\varepsilon$, so that $\FD(\trueprior\|\Pi_\varepsilon)=t_\varepsilon^2a_\varepsilon=r$ and $\rho^{\FD}(\Pi_\varepsilon)=t_\varepsilon^2b_\varepsilon=r\,b_\varepsilon/a_\varepsilon$. Since $\nabla_\theta\varphi_\varepsilon=0$ outside $B_\varepsilon$,
\Cref{eq:ball-lik} gives
\begin{align}\label{eq:bump-ratio}
  b_\varepsilon
  = \int_{B_\varepsilon} \|\nabla_\theta\varphi_\varepsilon(\theta)\|_2^2\,\frac{\ell(\theta;x_{1:n})}{Z_{\mathrm{ref}}}\,\pi_{\mathrm{ref}}(\theta)\,d\theta
  \ge (M-\varepsilon)\int_{B_\varepsilon} \|\nabla_\theta\varphi_\varepsilon(\theta)\|_2^2\,\pi_{\mathrm{ref}}(\theta)\,d\theta
  = (M-\varepsilon)\,a_\varepsilon ,
\end{align}
which recovers the bound $\rho^{\FD}(\Pi_\varepsilon)\geq r(M-\varepsilon)$ from the proof of \Cref{thm:exact-fd-sensitivity}.

\emph{Approximation by the sieve.}
We now combine Steps 2 and 3 to construct finite kernel expansions whose gradients approximate $\nabla_\theta\varphi_\varepsilon$ uniformly. Note that the two approximations involve different limits ($R\to\infty$ in Step 3 and $K\to\infty$ in Step 2), so we take them in turn. For $K\in\mathbb{N}$, define the best achievable uniform gradient error within the sieve,
\begin{align*}
  e_K := \inf_{f\in\mathcal{H}_K}\;\sup_{\theta\in\mathrm{supp}(\pi_{\mathrm{ref}})}\big\|\nabla_\theta f(\theta)-\nabla_\theta\varphi_\varepsilon(\theta)\big\|_2 .
\end{align*}
Taking $f=0\in\mathcal{H}_K$ shows that $e_K\le L_\varepsilon:=\sup_\theta\|\nabla_\theta\varphi_\varepsilon(\theta)\|_2<\infty$, and since the spaces are nested, $\mathcal{H}_K\subseteq\mathcal{H}_{K+1}$, the sequence $(e_K)_{K\geq1}$ is nonincreasing. We show that $e_K\to0$. Fix $\eta>0$. Applying Step 3 with $\psi=\varphi_\varepsilon$, and writing $\varphi_{\varepsilon,R}:=\psi_R$, there exists $R_0>0$ such that
\begin{align*}
  \sup_{\theta\in\mathrm{supp}(\pi_{\mathrm{ref}})}\big\|\nabla_\theta\varphi_{\varepsilon,R_0}(\theta)-\nabla_\theta\varphi_\varepsilon(\theta)\big\|_2
  \le \sup_{\theta\in\mathbb{R}^{\paramdim}}\big\|\nabla_\theta\varphi_{\varepsilon,R_0}(\theta)-\nabla_\theta\varphi_\varepsilon(\theta)\big\|_2
  < \frac{\eta}{2},
\end{align*}
where $\varphi_{\varepsilon,R_0}\in\mathcal{H}$ denotes the band-limited version of $\varphi_\varepsilon$ with cutoff $R_0$. With $R_0$ now fixed, applying Step 2 with $h=\varphi_{\varepsilon,R_0}$, \Cref{eq:sieve-gradient} gives $K_0\in\mathbb{N}$ such that, for every $K\geq K_0$,
\begin{align*}
  \sup_{\theta\in\mathrm{supp}(\pi_{\mathrm{ref}})}\big\|\nabla_\theta(P_K\varphi_{\varepsilon,R_0})(\theta)-\nabla_\theta\varphi_{\varepsilon,R_0}(\theta)\big\|_2 < \frac{\eta}{2}.
\end{align*}
Since $P_K\varphi_{\varepsilon,R_0}\in\mathcal{H}_K$, for every $K\geq K_0$, the triangle inequality provides
\begin{align*}
  e_K \le \sup_{\theta\in\mathrm{supp}(\pi_{\mathrm{ref}})}\big\|\nabla_\theta(P_K\varphi_{\varepsilon,R_0})(\theta)-\nabla_\theta\varphi_\varepsilon(\theta)\big\|_2 < \eta .
\end{align*}
As $\eta>0$ was arbitrary, $e_K\to0$. The infimum defining $e_K$ need not be attained, so for each $K$ we choose $f_K\in\mathcal{H}_K$ such that
\begin{align*}
  \delta_K:=\sup_{\theta\in\mathrm{supp}(\pi_{\mathrm{ref}})}\big\|\nabla_\theta f_K(\theta)-\nabla_\theta\varphi_\varepsilon(\theta)\big\|_2 < e_K+\frac{1}{K}.
\end{align*}
Then $\delta_K\to0$ as $K\to\infty$, and each $f_K$ is a finite kernel expansion $f_K=\sum_{i=1}^K c_i\kappa(\bar\theta_i,\cdot)$ for some $c\in\mathbb{R}^K$.

Define the sieve analogues of $a_\varepsilon$ and $b_\varepsilon$:
\begin{align*}
  a_K := \mathbb{E}_{\theta\sim\trueprior}\big[\|\nabla_\theta f_K(\theta)\|_2^2\big],
  \qquad
  b_K := \mathbb{E}_{\theta\sim\trueposterior}\big[\|\nabla_\theta f_K(\theta)\|_2^2\big].
\end{align*}
Using $\big|\|x\|_2^2-\|y\|_2^2\big|\le\|x-y\|_2\,(\|x\|_2+\|y\|_2)$ pointwise on $\mathrm{supp}(\pi_{\mathrm{ref}})$, and the fact
that $\trueprior$ and $\trueposterior$ are probability measures concentrated on $\mathrm{supp}(\pi_{\mathrm{ref}})$,
\begin{align*}
  |a_K-a_\varepsilon| \le \delta_K\,(\delta_K+2L_\varepsilon),
  \qquad
  |b_K-b_\varepsilon| \le \delta_K\,(\delta_K+2L_\varepsilon).
\end{align*}
Hence $a_K\to a_\varepsilon>0$ and $b_K\to b_\varepsilon$ as $K\to\infty$.

\emph{Rescaling to the radius.}
Let $K$ be large enough that $a_K>0$, set $t_K:=\sqrt{r/a_K}$, and define
\begin{align*}
  \pi_K^\star(\theta) :=
  \frac{\exp\{t_K f_K(\theta)\}\,\pi_{\mathrm{ref}}(\theta)}
       {\int_\Theta\exp\{t_K f_K(\vartheta)\}\,\pi_{\mathrm{ref}}(\vartheta)\,d\vartheta}.
\end{align*}
This is the sieve analogue of $\pi_\varepsilon(\theta)\propto\exp\big(t_\varepsilon\varphi_\varepsilon(\theta)\big)\pi_{\mathrm{ref}}(\theta)$: the bump $\varphi_\varepsilon$ is replaced by its sieve approximation $f_K$, and the tilt strength $t_\varepsilon=\sqrt{r/a_\varepsilon}$ by $t_K=\sqrt{r/a_K}$.
Since $t_Kf_K\in\mathcal{H}_K$, we can write $t_Kf_K=\sum_{i=1}^K\lambda_i\kappa(\bar\theta_i,\cdot)$ with $\lambda=t_Kc\in\mathbb{R}^K$, so by (i), $\pi_K^\star$ is a well-defined density and, by the argument in (ii), $\Pi_K^\star\in\mathcal{P}_{\FD}(\Theta)$. Moreover, $s_{\pi_K^\star}-s_{\pi_{\mathrm{ref}}}=t_K\nabla_\theta f_K$ on
$\mathrm{supp}(\pi_{\mathrm{ref}})$, giving
\begin{align*}
  \FD(\Pi_{\mathrm{ref}}\|\Pi_K^\star) = t_K^2\,a_K = r,
  \qquad
  \rho^{\FD}(\Pi_K^\star) = t_K^2\,b_K = r\,\frac{b_K}{a_K}.
\end{align*}
In particular, $\Pi_K^\star\in\mathcal{Q}_r^K$ and, like $\Pi_\varepsilon$ in $\mathcal{Q}_r$, it lies on the boundary of the neighbourhood.

\paragraph{Step 5: Conclusion.}
By Step 4, $\Pi_K^\star\in\mathcal{Q}_r^K$ for all sufficiently large $K$, and therefore
$S^{\FD}(\mathcal{Q}_r^K)=\sup_{\Pi\in\mathcal{Q}_r^K}\rho^{\FD}(\Pi)\ge\rho^{\FD}(\Pi_K^\star)=r\,b_K/a_K$. Using the convergence $a_K\to a_\varepsilon>0$ and $b_K\to b_\varepsilon$, together with \Cref{eq:bump-ratio},
\begin{align*}
  \liminf_{K\to\infty} S^{\FD}(\mathcal{Q}_r^K)
  \ge \lim_{K\to\infty} r\,\frac{b_K}{a_K}
  = r\,\frac{b_\varepsilon}{a_\varepsilon}
  \ge r\,(M-\varepsilon).
\end{align*}
Since $\varepsilon\in(0,M)$ was arbitrary, $\liminf_{K\to\infty}S^{\FD}(\mathcal{Q}_r^K)\ge rM$. Since $S^{\FD}(\mathcal{Q}_r^K)$ is nondecreasing in $K$ and bounded above by
$rM=S^{\FD}(\mathcal{Q}_r)$, we conclude that $S^{\FD}(\mathcal{Q}_r^K)\uparrow S^{\FD}(\mathcal{Q}_r)$ as
$K\to\infty$.

This completes the proof.
\end{proof}

\subsection{Proof of \Cref{prop:quadratic-form}}
\label{appsubsec:quadratic-form-estimation}

\begin{proof}
We will show each part of the theorem one at a time, starting with the quadratic forms. 
\paragraph{Quadratic forms.} We start by showing that both the objective and the constraint of our optimisation problem are quadratics.
Recall from the definition of $\widehat{\mathcal{Q}}_r^{K,l}$ that our candidates are of the form 
$\pi_K(\theta)\propto\exp(\sum_{i=1}^K \lambda_i \kappa(\bar\theta_i,\theta))\pi_{\mathrm{ref}}(\theta)$, and therefore the corresponding score is affine in $\lambda$:
\begin{align*}
    s_{\pi_K}(\theta)
= \sum_{i=1}^K \lambda_i \nabla_\theta\kappa(\bar\theta_i,\theta) + s_{\pi_{\mathrm{ref}}}(\theta)
= J(\theta)\lambda + s_{\pi_{\mathrm{ref}}}(\theta),
\end{align*}
where here we rely on the differentiability of $\pi_{\text{ref}}$ (which holds thanks to (A1.1) in \Cref{assump:fd}) and of the kernel $\kappa$ (which holds due to \Cref{ass:kernel}).
As a result, we get that the  difference between the candidate score and reference score is linear in $\lambda$: \begin{align*}
    s_{\pi_{\mathrm{ref}}}(\theta)-s_{\pi_K}(\theta) = -J(\theta)\lambda.
\end{align*}
Since both the objective and constraint are based on the Fisher divergence, and hence on the square of score differences, we get that these are both quadratic in $\lambda$. More precisely, from \Cref{eq:MCMC_estimator_FD}, this gives
\begin{align*}
  \hat{\rho}_m^{\FD}(\approxprior)
   = \frac{1}{m} \sum_{i=1}^m \left\| s_{\pi_\text{ref}}(\tilde{\theta}_i) - s_{\pi_K}(\tilde{\theta}_i) \right\|_2^2= 
   \frac{1}{m}\sum_{i=1}^m \|J(\tilde\theta_i)\lambda\|_2^2
   = \lambda^\top \hat{A}\lambda,
\end{align*}
where $\hat{A} = \frac{1}{m} \sum_{i=1}^m J(\tilde{\theta}_i)^\top J(\tilde{\theta}_i)$, and similarly for the constraint:
\begin{align}\label{eq:proof_quadratic_constraint}
\widehat{\FD}_{l}(\trueprior\|\approxprior) = \frac{1}{l} \sum_{j=1}^l \| s_{\pi_\text{ref}}(\theta_j) - s_{\pi_K}(\theta_j) \|_2^2
  &= \frac{1}{l}\sum_{j=1}^l \|J(\theta_j)\lambda\|_2^2
   = \lambda^\top \hat{A}_c\lambda,
\end{align}
where $\hat{A}_c := \frac{1}{l} \sum_{j=1}^l J(\theta_j)^\top J(\theta_j)$. This concludes the proof of the first result in the theorem.

\paragraph{Positive semi-definiteness and convexity.} 
A direct implication of the fact that $\hat{A}$ and $\hat{A}_c$ are constructed 
through sums of Gram matrices is that they are both symmetric and positive semi-definite (the sum of symmetric matrices is symmetric, and the sum of positive semi-definite matrices is positive semi-definite). 
As a result, the Hessians of the objective and constraint (i.e. $2\hat{A}$ and $2\hat{A}_c$) are both positive semi-definite, and the corresponding quadratic forms are both convex.

\paragraph{Reduction to quadratic optimisation.}
By definition of $\widehat{\mathcal{Q}}_r^{K,l}$ and \Cref{eq:proof_quadratic_constraint}, $\Pi_K\in\widehat{\mathcal{Q}}_r^{K,l}$
only for values of $\lambda \in \mathbb{R}^K$ such that $\lambda^\top\hat A_c\lambda\le r$. Taking $\lambda=(0,\ldots,0)^\top$ gives
$\Pi_{\mathrm{ref}}\in\widehat{\mathcal{Q}}_r^{K,l}$, in which case $\hat\rho^{\FD}_m(\Pi_{\mathrm{ref}})=(0,\ldots,0)^\top \hat{A}(0,\ldots,0) = 0$. Since the QoI is based on a statistical divergence and is therefore non-negative, the infimum in the definition of $\widehat{S}^{\FD}_m(\widehat{\mathcal{Q}}_{r}^{K,l})$ is zero.

Putting everything together, we get 
\begin{align*}
    \widehat{S}_m^{\FD}(\widehat{\mathcal{Q}}_{r}^{K,l})
  = \sup_{\Pi \in \widehat{\mathcal{Q}}_{r}^{K,l}} \hat{\rho}_m^{\FD}(\Pi) - \inf_{\Pi \in \widehat{\mathcal{Q}}_{r}^{K,l}} \hat{\rho}_m^{\FD}(\Pi)
  = \sup_{\Pi \in \widehat{\mathcal{Q}}_{r}^{K,l}} \hat{\rho}_m^{\FD}(\Pi)
  = \sup_{\lambda\in\mathbb{R}^K:\,\lambda^\top\hat A_c\lambda\le r}\lambda^\top\hat A\lambda,
\end{align*}
which concludes the next part of the theorem.

\paragraph{Closed-form solution.}
Suppose now that $\hat A_c\succ0$. Then $\lambda\mapsto\lambda^\top\hat A_c\lambda$ has Hessian
$2\hat A_c\succ0$ and is therefore strongly convex, and the feasible set
$\{\lambda:\lambda^\top\hat A_c\lambda\le r\}$ is a compact ellipsoid, so the supremum of the continuous
function $\lambda\mapsto\lambda^\top\hat A\lambda$ is attained. Let $\hat A_c^{1/2}$ denote the symmetric
positive-definite square root of $\hat A_c$, and change variables to
$u := r^{-1/2}\hat A_c^{1/2}\lambda$, which maps the ellipsoid bijectively onto the closed unit ball. Then,
\begin{align*}
  \sup_{\lambda^\top\hat A_c\lambda\le r}\lambda^\top\hat A\lambda
  = r\sup_{\|u\|_2\le1} u^\top B u
\end{align*}
with symmetric positive semi-definite $B := \hat A_c^{-1/2}\hat A\,\hat A_c^{-1/2}$.

Since $B$ is symmetric positive semi-definite, its largest
eigenvalue $\mu_{\sup}$ is nonnegative, and
\[
u^\top Bu\le\mu_{\sup}\|u\|_2^2\le\mu_{\sup}
\qquad\text{whenever }\|u\|_2\le1.
\]
Equality is attained at any unit eigenvector $w_{\sup}$
corresponding to $\mu_{\sup}$. Thus the maximum equals
$r\mu_{\sup}$.

Finally, $Bw=\mu w$ if and only if $\hat Av=\mu\hat A_cv$ with
$v=\hat A_c^{-1/2}w$, so $\mu_{\sup}$ is the largest generalised eigenvalue of $(\hat A,\hat A_c)$. Mapping
back, the maximiser is 
\begin{align*}
\lambda_{\sup}=\sqrt{r}\,\hat A_c^{-1/2}w_{\sup}
=\sqrt{r}\,(v_{\sup}^\top\hat A_cv_{\sup})^{-1/2}v_{\sup},
\end{align*}
and
\begin{align*}
\widehat{S}_m^{\FD}(\widehat{\mathcal{Q}}_{r}^{K,l})
  = \lambda_{\sup}^\top\hat A\lambda_{\sup}
  = r\,\mu_{\sup}.
\end{align*}
This completes the proof of the last part of the theorem.
\end{proof}

\subsection{Sufficient conditions for a positive definite constraint matrix}
\label{app:lemma_linearly_indep}

In this section, we provide some additional results which give sufficient conditions for obtaining a positive definite constraint matrix. These can be helpful to obtain the closed form in \Cref{prop:quadratic-form}.

\begin{lemma}\label{applem:rank}
Let $\mathbf J_l := (J(\theta_1)^\top,\ldots,J(\theta_l)^\top)^\top\in\mathbb{R}^{l\paramdim\times K}$. Then
$\hat A_c = \frac{1}{l}\mathbf J_l^\top\mathbf J_l$, and $\hat A_c\succ0$ if and only if the columns of
$\mathbf J_l$ are linearly independent.
\end{lemma}

\begin{proof} 
Stacking the blocks gives $\mathbf J_l^\top\mathbf J_l=\sum_{j=1}^lJ(\theta_j)^\top J(\theta_j)=l\,\hat A_c$, and
hence $\lambda^\top\hat A_c\lambda=\frac1l\|\mathbf J_l\lambda\|_2^2$ for every $\lambda\in\mathbb{R}^K$. This
is zero if and only if $\mathbf J_l\lambda=0$. Therefore $\lambda^\top\hat A_c\lambda>0$ for all
$\lambda\neq0$, i.e.\ $\hat A_c\succ0$, if and only if $\mathbf J_l\lambda=0$ implies $\lambda=0$, which is
linear independence of the columns of $\mathbf J_l$. This completes the proof.
\end{proof}
This lemma allows us to verify the condition required by \Cref{prop:quadratic-form} numerically, by checking whether the columns of $\mathbf J_l$ are linearly independent. The following lemma shows that, under mild conditions, $\hat A_c \succ 0$ holds almost surely for all sufficiently large $l$. However, this result does not provide an explicit threshold on $l$; we therefore recommend performing the numerical check in all cases.
\begin{lemma}\label{applem:pop-pd}
Suppose \Cref{ass:kernel} holds, $\Theta=\mathrm{supp}(\pi_{\mathrm{ref}})=\mathbb{R}^{\paramdim}$, and let
$\bar\theta_1,\ldots,\bar\theta_K$ be distinct. Then, for
$\theta_1,\theta_2,\ldots \overset{\mathrm{i.i.d.}}{\sim} \Pi_{\mathrm{ref}}$, the columns of $\mathbf J_l$
are almost surely linearly independent for all sufficiently large $l$. Consequently, by
\Cref{applem:rank}, $\hat A_c\succ0$ almost surely for all sufficiently large $l$.
\end{lemma}

\begin{proof}
For $\lambda=(\lambda_1,\ldots,\lambda_K)^\top\in\mathbb{R}^K$, define
$h_\lambda(\theta):=\sum_{i=1}^K\lambda_i\kappa(\bar\theta_i,\theta)$
and the population quantity
\begin{align}
g(\lambda) := \mathbb{E}_{\theta\sim\Pi_{\mathrm{ref}}}
\left[\left\|J(\theta)\lambda\right\|_2^2\right]
=
\mathbb{E}_{\theta\sim\Pi_{\mathrm{ref}}}
\left[\left\|\nabla_\theta h_\lambda(\theta)\right\|_2^2\right].
\end{align}
The proof proceeds in two steps. In Step 1, we show that the population quantity $g(\lambda)$ is strictly positive for every non-zero $\lambda$, and, by compactness, is uniformly bounded away from zero over the unit sphere. In Step 2, we transfer this population-level positivity to the finite-sample quantity $\frac{1}{l}\|\mathbf J_l\lambda\|_2^2$, which inherits a strictly positive uniform lower bound; this is exactly what is needed to conclude that the columns of $\mathbf J_l$ are linearly independent.

\textbf{Step 1: $g(\lambda)>0$ for every $\lambda \neq 0$.} Suppose $g(\lambda)=0$. Since the integrand is non-negative, this implies $\nabla_\theta h_\lambda(\theta)=0$ for $\Pi_{\mathrm{ref}}$-almost every $\theta$. The function $\nabla_\theta h_\lambda$ is continuous (as $\kappa$ is continuously differentiable by \Cref{ass:kernel}), so its zero set is closed. Since $\mathrm{supp}(\Pi_\mathrm{ref})=\mathbb{R}^{d_\Theta}=\Theta$, this zero set must be all of $\Theta$; otherwise, its complement would be a non-empty open set of positive $\Pi_\mathrm{ref}$-probability on which $\nabla_\theta h_\lambda \neq 0$, contradicting that $\nabla_\theta h_\lambda=0$ $\Pi_\mathrm{ref}$-almost everywhere. Hence, $\nabla_\theta h_\lambda(\theta)=0$ for every $\theta\in\Theta$. Since $\Theta$ is connected, $h_\lambda$ must be constant. Moreover, by \Cref{applem:kernel}, for each $i$, $\kappa(\bar\theta_i,\theta)=\int e^{i\zeta^\top(\bar\theta_i-\theta)}\varrho_\kappa(\zeta)\,d\zeta$
is the Fourier transform of the integrable function $\varrho_\kappa$ evaluated at $\bar\theta_i-\theta$, so
$\kappa(\bar\theta_i,\theta)\to0$ as $\|\theta\|_2\to\infty$ by the Riemann--Lebesgue lemma. Therefore,
\begin{align}
h_\lambda(\theta)
=
\sum_{i=1}^K\lambda_i\kappa(\bar\theta_i,\theta)
\longrightarrow 0
\qquad\text{as }\|\theta\|_2\longrightarrow\infty.
\end{align}
Hence, $h_\lambda\equiv 0$. Evaluating $h_\lambda$ at the centres $\bar\theta_1,\ldots,\bar\theta_K$ then gives
$K_{\bar\theta}\lambda = 0$,
where $K_{\bar\theta}\in\mathbb{R}^{K\times K}$ denotes the kernel Gram matrix with entries $(K_{\bar\theta})_{ij}=\kappa(\bar\theta_i,\bar\theta_j)$. By \Cref{applem:kernel}, for every $c\in\mathbb{R}^K\setminus\{0\}$,
\begin{align*}
  c^\top K_{\bar\theta}\,c
  = \int_{\mathbb{R}^{\paramdim}}\Big|\sum_{i=1}^K c_i e^{i\zeta^\top\bar\theta_i}\Big|^2\varrho_\kappa(\zeta)\,d\zeta
  > 0,
\end{align*}
since $\varrho_\kappa>0$ and, the centres being distinct, $\zeta\mapsto\sum_i c_ie^{i\zeta^\top\bar\theta_i}$ is a
non-zero real-analytic function and hence vanishes only on a Lebesgue-null set. Therefore
$K_{\bar\theta}\succ0$, and $K_{\bar\theta}\lambda=0$ implies $\lambda=0$. This proves $g(\lambda)>0$ for every non-zero $\lambda\in\mathbb{R}^K$, and hence, by compactness of the unit sphere $\mathbb{S}^{K-1}\subset\mathbb{R}^K$ and continuity of $g$, we get the uniform bound for the population quantity, i.e.
$c := \min_{\|\lambda\|_2=1} g(\lambda) > 0$.

\textbf{Step 2: Transfer from population to the estimated $\mathbf J_l$.} By \Cref{applem:kernel}, every entry of $J(\theta)^\top J(\theta)$ is integrable under $\Pi_{\mathrm{ref}}$, so for each fixed $\lambda$, the strong law of large numbers gives
\begin{align}
\frac{1}{l}\|\mathbf J_l\lambda\|_2^2 = \frac{1}{l}\sum_{i=1}^l \|J(\theta_i)\lambda\|_2^2 \longrightarrow g(\lambda) \qquad \text{almost surely.}
\end{align}
To move to uniform convergence over $\lambda \in \mathbb{S}^{K-1}$, define matrices $\hat G_l := \frac{1}{l}\sum_{i=1}^l J(\theta_i)^\top J(\theta_i)$ and $G := \mathbb{E}_{\theta \sim \Pi_{\mathrm{ref}}}\!\left[J(\theta)^\top J(\theta)\right]$,
so that $\frac{1}{l}\|\mathbf J_l \lambda\|_2^2 = \lambda^\top \hat G_l \lambda$ and $g(\lambda) = \lambda^\top G \lambda$. By \Cref{applem:kernel}, $\kappa$ has a bounded derivative, so each entry of $J(\theta)^\top J(\theta)$ is a bounded function of $\theta$, and $G$ is finite. Since $\hat G_l$ has only $K^2$ entries, and each entry
$(\hat G_l)_{jk} = \frac{1}{l}\sum_{i=1}^l (J(\theta_i)^\top J(\theta_i))_{jk}$
is a sample average of i.i.d.\ bounded random variables, the strong law of large numbers gives $(\hat G_l)_{jk} \to G_{jk}$ almost surely for each of the finitely many pairs $(j,k)$. Entrywise convergence is exactly convergence in max-entry norm $\|\hat G_l - G\|_{\mathrm{max}}
\rightarrow 0$. Due to norm equivalence, entrywise convergence implies convergence in operator norm $\|\hat G_l - G\|_{\mathrm{op}}
\rightarrow 0$.

Now, we bound the difference of minima: 
\begin{equation}
\begin{aligned}
&\left|\min_{\|\lambda\|_2=1} \frac{1}{l}\|\mathbf J_l\lambda\|_2^2 - \min_{\|\lambda\|_2=1} g(\lambda)\right| = 
\left|\min_{\|\lambda\|_2=1} \lambda^\top \hat G_l \lambda - \min_{\|\lambda\|_2=1} \lambda^\top G \lambda\right|
\\& \leq \sup_{\|\lambda\|_2=1} \big|\lambda^\top \hat G_l \lambda - \lambda^\top G \lambda\big| = \sup_{\|\lambda\|_2=1} \big|\lambda^\top (\hat G_l - G) \lambda\big| \\
&\leq \sup_{\|\lambda\|_2=1} \|\lambda\|_2 \, \|(\hat G_l - G)\lambda\|_2 \qquad \text{(Cauchy--Schwarz)}\\
&\leq \sup_{\|\lambda\|_2=1} \|\lambda\|_2^2 \, \|\hat G_l - G\|_{\mathrm{op}} \qquad \text{(def.\ of operator norm)}\\
&= \|\hat G_l - G\|_{\mathrm{op}} \longrightarrow 0 \qquad \text{almost surely}.
\end{aligned}
\end{equation}
Hence, the finite-sample minimum converges almost surely to the population minimum $\min_{\|\lambda\|_2=1} \frac{1}{l}\|\mathbf J_l\lambda\|_2^2 \rightarrow \min_{\|\lambda\|_2=1} g(\lambda)
= c > 0$. Thus, almost surely, there exists $l_0$ such that for all $l \geq l_0$,
$\min_{\|\lambda\|_2=1} \|\mathbf J_l\lambda\|_2^2 > 0$.
By homogeneity, positivity on $\mathbb{S}^{K-1}$ extends to positivity for every $\lambda\neq0$, i.e. $\mathbf J_l \lambda \neq 0$ for every $\lambda \neq 0$. Equivalently, the columns of $\mathbf J_l$ are linearly independent almost surely for all $l \geq l_0$.

This completes the proof.
\end{proof}

\subsection{Additive FD decomposition under independence assumptions}
\label{appsubsec:fd-indep}

Suppose the parameter space is such that $\Theta=\Theta_1\times\cdots\times\Theta_J$ and the reference prior factorises as
$\pi_{\mathrm{ref}}(\theta)=\prod_{j=1}^J\pi_{\mathrm{ref},j}(\theta_j)$.
For $\Pi_j\in\mathcal{P}_{\FD}(\Theta_j)$, define the component-wise QoI as
\begin{align*}
    \rho^{\FD}_j(\Pi_j)
:=
\mathbb{E}_{\theta\sim\trueposterior}
\!\left[\|s_{\pi_{\mathrm{ref},j}}(\theta_j)-s_{\pi_j}(\theta_j)\|_2^2\right],
\end{align*}
which depends only on $\Pi_j$ and on the $\theta_j$-marginal of
$\trueposterior$. For some radius $r_j\ge0$, let
\begin{align*}
\mathcal{Q}^j_{r_j}:=\{\Pi_j\in\mathcal{P}_{\FD}(\Theta_j):
\FD(\Pi_{\mathrm{ref},j}\|\Pi_j)\le r_j\},
\end{align*}
be an FD-based nonparametric neighbourhood for the marginal prior on $\Theta_j$, and define the corresponding sensitivity as
\begin{align*}
    S^{\FD}(\mathcal{Q}^j_{r_j}):=\sup_{\Pi_j\in\mathcal{Q}^j_{r_j}}\rho^{\FD}_j(\Pi_j)
-\inf_{\Pi_j\in\mathcal{Q}^j_{r_j}}\rho^{\FD}_j(\Pi_j).
\end{align*}
Finally, we denote the nonparametric neighbourhood obtained through the tensor product of elements of such marginal neighbourhoods as

\begin{align*}
\mathcal{Q}^{\otimes}_{r_{1:J}}
:=
\{\Pi=\textstyle\bigotimes_{j=1}^J\Pi_j:\ \Pi_j\in\mathcal{Q}^j_{r_j}
\text{ for all } j \}.
\end{align*}

Next, we provide the proof of \Cref{prop:fd-independence}.

\begin{proof} We first derive the FD under the independence assumption, then prove (i) and (ii).
Under independence, the scores decompose blockwise, i.e.  $\nabla_{\theta_j}\log\pi(\theta)=\nabla_{\theta_j}\log\pi_j(\theta_j)=s_{\pi_j}(\theta_j)$,
and $\nabla_{\theta_j}\log\pi_{\text{ref}}(\theta)=\nabla_{\theta_j}\log\pi_{\text{ref},j}(\theta_j)=s_{\pi_{\text{ref},j}}(\theta_j)$. Therefore, the squared norm of the score difference satisfies 
\begin{align*}
    \|s_{\pi_{\mathrm{ref}}}(\theta)-s_\pi(\theta)\|_2^2
=
\sum_{j=1}^J
\|\nabla_{\theta_j}\log\pi_{\text{ref}}(\theta)-\nabla_{\theta_j}\log\pi(\theta)\|_2^2
=
\sum_{j=1}^J
\|s_{\pi_{\mathrm{ref},j}}(\theta_j)-s_{\pi_j}(\theta_j)\|_2^2.
\end{align*}
Taking expectations under $\Pi_{\mathrm{ref}}$, whose $\theta_j$-marginal is
$\Pi_{\mathrm{ref},j}$, and using linearity of expectation then gives
\begin{align}\label{eq:FD_decomposition_indep_proof}
    \FD(\Pi_{\mathrm{ref}}\|\Pi)=\sum_{j=1}^J\FD(\Pi_{\mathrm{ref},j}\|\Pi_j).
\end{align}
Taking expectations under $\trueposterior$ instead gives
$\rho^{\FD}(\Pi)=\sum_{j=1}^J\rho^{\FD}_j(\Pi_j)$.

\paragraph{Proof of (i).}
{\sloppy For any $\Pi=\bigotimes_{j=1}^J\Pi_j\in\mathcal{Q}^{\otimes}_{r_{1:J}}$, since
each $\pi_j$ is $C^1(\Theta_j)$ with $\mathrm{supp}(\pi_j)=\mathrm{supp}(\pi_{\mathrm{ref},j})$,
the product $\pi$ is $C^1(\Theta)$ with $\mathrm{supp}(\pi)=\mathrm{supp}(\pi_{\mathrm{ref}})$.
Moreover, $\|s_\pi\|_{L^2(\Pi_{\mathrm{ref}})}^2
=\sum_{j=1}^J\|s_{\pi_j}\|_{L^2(\Pi_{\mathrm{ref},j})}^2<\infty$, so
$\Pi\in\mathcal{P}_{\FD}(\Theta)$. By \Cref{eq:FD_decomposition_indep_proof},
$\FD(\Pi_{\mathrm{ref}}\|\Pi)=\allowbreak\sum_{j=1}^J\FD(\Pi_{\mathrm{ref},j}\|\Pi_j)
\le\allowbreak\sum_{j=1}^J r_j=r$, hence $\Pi\in\mathcal{Q}_r$. Since this holds for
every $\Pi\in\mathcal{Q}^{\otimes}_{r_{1:J}}$, we conclude
$\mathcal{Q}^{\otimes}_{r_{1:J}}\subseteq\mathcal{Q}_r$.\par}

\paragraph{Proof of (ii).}
\emph{Zero infima.} Since $\rho^{\FD}_j\ge0$ and
$\Pi_{\mathrm{ref},j}\in\mathcal{Q}^j_{r_j}$ with
$\rho^{\FD}_j(\Pi_{\mathrm{ref},j})=0$, we have
$\inf_{\Pi_j\in\mathcal{Q}^j_{r_j}}\rho^{\FD}_j(\Pi_j)=0$ for every $j$. Thus, $S^{\FD}(\mathcal{Q}^j_{r_j}) =\sup_{\Pi_j\in\mathcal{Q}^j_{r_j}}\rho_j^{\FD}(\Pi_j)$.

Similarly,
$\Pi_{\mathrm{ref}}$ belongs to both $\mathcal{Q}^{\otimes}_{r_{1:J}}$ and
$\mathcal{Q}_r$ with $\rho^{\FD}(\Pi_{\mathrm{ref}})=0$, so $\inf_{\Pi\in\mathcal{Q}^{\otimes}_{r_{1:J}}}\rho^{\FD}(\Pi)
=\inf_{\Pi\in\mathcal{Q}_r}\rho^{\FD}(\Pi)=0$. Thus, $S^{\FD}(\mathcal{Q}^{\otimes}_{r_{1:J}}) =\sup_{\Pi\in\mathcal{Q}^{\otimes}_{r_{1:J}}}\rho^{\FD}(\Pi)$.

\emph{Equality.} By the decomposition of $\rho^{\FD}$ above, for every
$\Pi\in\mathcal{Q}^{\otimes}_{r_{1:J}}$,
\begin{align*}
\rho^{\FD}(\Pi)=\sum_{j=1}^J\rho^{\FD}_j(\Pi_j)
\le\sum_{j=1}^J\sup_{\Pi_j'\in\mathcal{Q}^j_{r_j}}\rho^{\FD}_j(\Pi_j') = \sum_{j=1}^J S^{\FD}(\mathcal{Q}^j_{r_j}),
\end{align*}
so $S^{\FD}(\mathcal{Q}^{\otimes}_{r_{1:J}}) =\sup_{\Pi\in\mathcal{Q}^{\otimes}_{r_{1:J}}}\rho^{\FD}(\Pi)
\le\sum_{j=1}^J S^{\FD}(\mathcal{Q}^j_{r_j})$. 

By \Cref{assump:fd} each $S^{\FD}(\mathcal{Q}^j_{r_j})$ is finite. Fix $\epsilon>0$. For
each $j$, choose $\Pi_j^\epsilon\in\mathcal{Q}^j_{r_j}$ with
$\rho^{\FD}_j(\Pi_j^\epsilon)\ge S^{\FD}(\mathcal{Q}^j_{r_j})-\epsilon/J$.
By definition of $\mathcal{Q}^{\otimes}_{r_{1:J}}$,
$\Pi^\epsilon:=\bigotimes_{j=1}^J\Pi_j^\epsilon\in\mathcal{Q}^{\otimes}_{r_{1:J}}$,
and
\begin{align*}
\sup_{\Pi\in\mathcal{Q}^{\otimes}_{r_{1:J}}}\rho^{\FD}(\Pi)
\ge\rho^{\FD}(\Pi^\epsilon)
=\sum_{j=1}^J\rho^{\FD}_j(\Pi_j^\epsilon)
\ge\sum_{j=1}^J S^{\FD}(\mathcal{Q}^j_{r_j})-\epsilon.
\end{align*}
Letting $\epsilon\downarrow0$ gives
$S^{\FD}(\mathcal{Q}^{\otimes}_{r_{1:J}})=
\sup_{\Pi\in\mathcal{Q}^{\otimes}_{r_{1:J}}}\rho^{\FD}(\Pi) \ge
\sum_{j=1}^J S^{\FD}(\mathcal{Q}^j_{r_j})$.

Combining the above, $S^{\FD}(\mathcal{Q}^{\otimes}_{r_{1:J}})=
\sum_{j=1}^J S^{\FD}(\mathcal{Q}^j_{r_j})$.

\emph{Inequality.} By (i), $\mathcal{Q}^{\otimes}_{r_{1:J}}\subseteq\mathcal{Q}_r$,
so the supremum of $\rho^{\FD}$ over $\mathcal{Q}^{\otimes}_{r_{1:J}}$ is at
most its supremum over $\mathcal{Q}_r$. Since both infima are zero,
$S^{\FD}(\mathcal{Q}^{\otimes}_{r_{1:J}})\le S^{\FD}(\mathcal{Q}_r)$.

This completes the proof.
\end{proof}

\subsection{Proof of \Cref{prop:fd-ball-controls-parametric-exp-family}}
\label{appsec:fd-ball-controls-parametric-exp-family}

\begin{proof}

\textbf{Step 1: The FD is quadratic in the natural parameter.}
For every $\eta\in\Gamma$, the score of the candidate prior is
$s_{\pi_\eta}(\theta)=\nabla_\theta\log h(\theta)+\nabla T(\theta)\,\eta$.
Since $\Pi_{\mathrm{ref}}=\Pi_{\eta_{\mathrm{ref}}}$, the score difference is
linear in the difference of natural parameters,
$s_{\pi_{\mathrm{ref}}}(\theta)-s_{\pi_\eta}(\theta)
=\nabla T(\theta)\,(\eta_{\mathrm{ref}}-\eta)$,
and therefore
\begin{align*}
\FD(\Pi_{\mathrm{ref}}\|\Pi_\eta)
=\mathbb{E}_{\theta\sim\trueprior}\!\left[
\|\nabla T(\theta)\,(\eta-\eta_{\mathrm{ref}})\|_2^2\right].
\end{align*}
This quantity is finite,
since $s_{\pi_{\mathrm{ref}}}\in L^2(\Pi_{\mathrm{ref}})$ by (A1.1) and
$s_{\pi_\eta}\in L^2(\Pi_{\mathrm{ref}})$ as
$\Pi_\eta\in\mathcal{P}_{\FD}(\Theta)$.

\textbf{Step 2: Inclusion of neighbourhoods.}
Let $\Pi_\eta\in\mathcal{Q}_{\mathrm{exp}}$. By definition of
$\mathcal{Q}_{\mathrm{exp}}$, $\Pi_\eta\in\mathcal{P}_{\FD}(\Theta)$, and by
Step~1 and the choice of $r$,
\begin{align*}
\FD(\Pi_{\mathrm{ref}}\|\Pi_\eta)
=\mathbb{E}_{\theta\sim\trueprior}\!\left[
\|\nabla T(\theta)\,(\eta-\eta_{\mathrm{ref}})\|_2^2\right]
\leq\sup_{\eta'\in\Gamma}\mathbb{E}_{\theta\sim\trueprior}\!\left[
\|\nabla T(\theta)\,(\eta'-\eta_{\mathrm{ref}})\|_2^2\right]
\leq r.
\end{align*}
Hence $\Pi_\eta\in\mathcal{Q}_r$. Since $\Pi_\eta\in\mathcal{Q}_{\mathrm{exp}}$
was arbitrary, $\mathcal{Q}_{\mathrm{exp}}\subseteq\mathcal{Q}_r$.

\textbf{Step 3: Comparison of sensitivities.}
For any sets $\mathcal{Q}\subseteq\mathcal{Q}'\subseteq\mathcal{Q}_r$, the
supremum of $\rho^{\FD}$ over $\mathcal{Q}$ is at most its supremum over
$\mathcal{Q}'$, and the infimum over $\mathcal{Q}$ is at least its infimum
over $\mathcal{Q}'$. By (A1.2), $\rho^{\FD}(\Pi)\le Mr<\infty$ for every
$\Pi\in\mathcal{Q}_r$ and $M$ as in the proof of \Cref{thm:exact-fd-sensitivity}, so all these quantities are finite, and subtracting
gives $S^{\FD}(\mathcal{Q})\leq S^{\FD}(\mathcal{Q}')$. Applying this with
$\mathcal{Q}=\mathcal{Q}_{\mathrm{exp}}$ and $\mathcal{Q}'=\mathcal{Q}_r$
results in $S^{\FD}(\mathcal{Q}_{\mathrm{exp}})\leq S^{\FD}(\mathcal{Q}_r)$.

This completes the proof.
\end{proof}

Additionally, if $\Gamma$ is a bounded convex polytope with vertices $v_1,\ldots,v_V$ (as was considered in \citet{Odnoblyudova2026}), we can refine the result as follows. The map
$\eta\mapsto\mathbb{E}_{\theta\sim\trueprior}\!\left[
\|\nabla T(\theta)\,(\eta-\eta_{\mathrm{ref}})\|_2^2\right]$
is convex, as the expectation of the squared norm of a function that is affine
in $\eta$. Every $\eta$ in a bounded convex polytope can be written as
$\eta=\sum_{k=1}^V\alpha_k v_k$, where the coefficients  $\alpha_k\geq0$ satisfy
$\sum_{k=1}^V\alpha_k=1$. Therefore, by convexity,
\begin{align*}
\mathbb{E}_{\theta\sim\trueprior}\!\left[
\|\nabla T(\theta)\,(\eta-\eta_{\mathrm{ref}})\|_2^2\right]
&\leq\sum_{k=1}^V\alpha_k\,
\mathbb{E}_{\theta\sim\trueprior}\!\left[
\|\nabla T(\theta)\,(v_k-\eta_{\mathrm{ref}})\|_2^2\right]\\
&\leq\max_{k=1,\ldots,V}
\mathbb{E}_{\theta\sim\trueprior}\!\left[
\|\nabla T(\theta)\,(v_k-\eta_{\mathrm{ref}})\|_2^2\right].
\end{align*}
Taking the supremum over $\eta\in\Gamma$, and noting that the reverse
inequality holds because each vertex $v_k$ belongs to $\Gamma$, gives
\begin{align*}
\sup_{\eta\in\Gamma}
\mathbb{E}_{\theta\sim\trueprior}\!\left[
\|\nabla T(\theta)\,(\eta-\eta_{\mathrm{ref}})\|_2^2\right]
=\max_{k=1,\ldots,V}
\mathbb{E}_{\theta\sim\trueprior}\!\left[
\|\nabla T(\theta)\,(v_k-\eta_{\mathrm{ref}})\|_2^2\right].
\end{align*}
Hence it suffices to take
$r\geq\max_{k=1,\ldots,V}
\mathbb{E}_{\theta\sim\trueprior}\!\left[
\|\nabla T(\theta)\,(v_k-\eta_{\mathrm{ref}})\|_2^2\right]$.

\subsection{Proof of \Cref{prop:fd-ball-controls-huber}}\label{appsec:fd-ball-controls-huber}

\begin{proof}
We use (A1.1) of \Cref{assump:fd} to show that every element of
$\mathcal{Q}_{\mathrm{Huber}}$ lies in $\mathcal{P}_{\FD}(\Theta)$, which is
the first of the two conditions in the definition of $\mathcal{Q}_r$, and
(A1.2) to ensure that $\rho^{\FD}$ is finite on $\mathcal{Q}_r$, so that the
sensitivities being compared are well-defined.
Fix a contamination distribution $U\in\mathcal{U}$, and let $u$ denote its density. Further, define the corrupted distribution $\Pi_{\varepsilon,U}
:=
(1-\varepsilon)\Pi_{\mathrm{ref}}+\varepsilon U$ with density $\pi_{\varepsilon,U} = (1-\varepsilon)\pi_{\mathrm{ref}}+\varepsilon u$.
Since $\pi_{\mathrm{ref}}$ and $u$ have the same support and are continuously
differentiable on $\Theta$, the same is true of
$\pi_{\varepsilon,U}$. Moreover,
\begin{align*}
s_{\pi_{\varepsilon,U}}(\theta)
=
\frac{(1-\varepsilon)\pi_{\mathrm{ref}}(\theta)}
     {\pi_{\varepsilon,U}(\theta)}
s_{\pi_{\mathrm{ref}}}
+
\frac{\varepsilon u(\theta)}
     {\pi_{\varepsilon,U}(\theta)}
s_u.
\end{align*}
The two coefficients are nonnegative, less than or equal to one, and sum to one:
\begin{align}\label{eq:coeff_bounds}
   0\leq
\frac{(1-\varepsilon) \truepriordensity(\theta)}
     {\pi_{\varepsilon,U}(\theta)}
\leq1, \qquad 0\leq
\frac{\varepsilon u(\theta)}
     {\pi_{\varepsilon,U}(\theta)}
\leq1. 
\end{align}
Therefore, using $\|a+b\|_2^2\le2\|a\|_2^2+2\|b\|_2^2$ together with the
upper bounds in \Cref{eq:coeff_bounds}, and taking expectations, we obtain
\begin{align*}
   \|s_{\pi_{\varepsilon,U}}\|_{L^2(\trueprior)}^2
   &= \mathbb{E}_{\theta \sim \trueprior}[\|s_{\pi_{\varepsilon,U}}(\theta)\|_2^2]\\
   &\leq 2\,\mathbb{E}_{\theta \sim \trueprior}[\|s_{\pi_{\mathrm{ref}}}(\theta)\|_2^2]
   + 2\,\mathbb{E}_{\theta \sim \trueprior}[\|s_u(\theta)\|_2^2]\\
   &= 2\|s_{\pi_{\mathrm{ref}}}\|_{L^2(\trueprior)}^2
   + 2\|s_u\|_{L^2(\trueprior)}^2.
\end{align*}
Both terms on the right are finite since
$s_{\truepriordensity}, s_u \in L^2(\trueprior)$, so it follows that
$s_{\pi_{\varepsilon,U}}\in L^2(\Pi_{\mathrm{ref}})$. Hence $\Pi_{\varepsilon,U}\in\mathcal{P}_{\mathrm{FD}}(\Theta)$, which completes our first step.

To complete the proof, we verify $\mathcal{Q}_{\mathrm{Huber}}\subseteq\mathcal{Q}_r$. To do so, we express the score difference between candidate and reference prior in terms of the difference in score between contamination and reference prior
\begin{align*}
s_{\pi_{\varepsilon,U}}(\theta)-s_{\pi_{\mathrm{ref}}}(\theta)
=
\frac{\varepsilon u(\theta)}{\pi_{\varepsilon,U}(\theta)}
\left(s_u(\theta)-s_{\pi_{\mathrm{ref}}}(\theta)\right).
\end{align*}
We recall from \Cref{eq:coeff_bounds} that the term at the front is upper bounded by $1$. Therefore,
\begin{align*}
\FD(\Pi_{\mathrm{ref}}\Vert\Pi_{\varepsilon,U})
&=
\mathbb{E}_{\Pi_{\mathrm{ref}}}
\left[
\left(
\frac{\varepsilon u(\theta)}
     {\pi_{\varepsilon,U}(\theta)}
\right)^2
\left\|
s_{\pi_{\mathrm{ref}}}(\theta)-s_u(\theta)
\right\|_2^2
\right]  \leq
\FD(\Pi_{\mathrm{ref}}\Vert U)
\end{align*}
and hence 
\begin{align*}
   \sup_{\Pi \in \mathcal{Q}_{\text{Huber}}}
\FD(\Pi_{\mathrm{ref}}\Vert \Pi) \leq  \sup_{U\in\mathcal{U}}
\FD(\Pi_{\mathrm{ref}}\Vert U).
\end{align*}
Therefore, if $r\geq
\sup_{U\in\mathcal{U}}
\FD(\Pi_{\mathrm{ref}}\Vert U)$, then every $\Pi_{\varepsilon,U}\in\mathcal{Q}_r$, and therefore $\mathcal{Q}_{\mathrm{Huber}}\subseteq\mathcal{Q}_r$. 

Finally, the range of a real-valued functional is monotone under set
inclusion and we have proved that $\mathcal{Q}_{\mathrm{Huber}} \subseteq \mathcal{Q}_r$, therefore $S^{\mathrm{FD}}(\mathcal{Q}_{\mathrm{Huber}})
\leq
S^{\mathrm{FD}}(\mathcal{Q}_r)$, which completes the proof.
\end{proof}

\subsection{Proof of \Cref{lemm:huber-contamination-finiteness}}
\label{appsubsec:huber-contamination-finiteness}
\begin{proof}
The $\FD(\trueprior\|U)$ is well defined for every $U\in\mathcal U$. By (A1.1) of \Cref{assump:fd}, $\pi_{\mathrm{ref}}\in C^1(\Theta)$ is positive on its open support, so $s_{\pi_{\mathrm{ref}}}$ is well defined on $\mathrm{supp}(\pi_{\mathrm{ref}})$. Since $\mathcal U\subseteq\mathcal P_{\FD}(\Theta)$, each $u$ is in $C^1(\Theta)$ with $\mathrm{supp}(u)=\mathrm{supp}(\pi_{\mathrm{ref}})$, so $s_u$ is well defined on the same set.

Fix $U\in\mathcal U$. 
Then,
\begin{align*}
\FD(\trueprior\|U)
&=
\mathbb{E}_{\theta\sim \trueprior}
\Big[\|s_{\pi_{\mathrm{ref}}}(\theta)-s_u(\theta)\|_2^2\Big]\\
& 
\overset{\mathrm{(1)}}{\leq}
\mathbb{E}_{\theta\sim \trueprior}
\Big[(\|s_{\pi_{\mathrm{ref}}}(\theta)\|_2+\|s_u(\theta)\|_2)^2\Big] \\ &
\overset{\mathrm{(2)}}{\leq} (C_{\mathrm{ref}}+C_{\mathcal U})^2\,
\mathbb{E}_{\theta\sim\Pi_{\mathrm{ref}}}\big[f(\theta)^2\big]\\
&
=
(C_{\mathrm{ref}}+C_{\mathcal U})^2\,M_{\mathrm{ref}},
\end{align*}
where $(1)$ follows from the triangle inequality, and $(2)$ follows from the bounds $\|s_{\pi_{\mathrm{ref}}}(\theta)\|_2\leq C_{\mathrm{ref}}f(\theta)$ and $\|s_u(\theta)\|_2\leq\sup_{U'\in\mathcal U}\|s_{u'}(\theta)\|_2\leq C_{\mathcal U}f(\theta)$, which hold for $\trueprior$-almost every $\theta$. The right-hand side is finite since $M_{\mathrm{ref}}<\infty$, and it does not depend on $U$. Taking the supremum over $U\in\mathcal U$ therefore gives
\begin{align*}
 \sup_{U\in\mathcal U}\FD(\Pi_{\mathrm{ref}}\|U)
\;\leq\;
(C_{\mathrm{ref}}+C_{\mathcal U})^2 M_{\mathrm{ref}}
\;<\;\infty.   
\end{align*}

This completes the proof.
\end{proof}

\subsection{Proof of \Cref{thm:finite}}\label{appsubsec:concentration-bound}

First, we define the notion of polynomial ergodicity from \Cref{assumption:MCMC} that quantifies how fast the distribution of the chain approaches $\trueposterior$.

\begin{definition}\label{def:poly-ergodic}
A Markov chain with transition kernel $T$ and invariant distribution $\trueposterior$ is \emph{polynomially ergodic with rate $\beta>0$ and drift function $W:\Theta\to[1,\infty)$} if there exists a constant $C_{\rm mc}'<\infty$ such that, for all $\theta\in\Theta$ and $k\geq1$,
\begin{align*}
\big\|T^k(\theta,\cdot)-\trueposterior\big\|_{\mathrm{TV}}\leq C_{\rm mc}'\,W(\theta)\,k^{-\beta},
\end{align*}
where $T^k(\theta,\cdot)$ denotes the distribution of the chain after $k$ steps started at $\theta$, and, for a signed measure $\mu$ on $\Theta$, $\|\mu\|_{\mathrm{TV}}:=\sup_{w:\Theta\to\mathbb{R},\,|w|\leq1}\big|\int w\,d\mu\big|$ is the total variation norm \citep{jarner2002polynomial}.
\end{definition}

\Cref{assumption:MCMC} is weaker than the geometric ergodicity assumed in \citet{Odnoblyudova2026}. It includes many commonly used geometrically ergodic MCMC methods under the averaged moment condition; see Theorem 2.1 in \citet{livingstone2019geometric} and Theorem 9 in \citet{durmus2017convergence} for Hamiltonian Monte Carlo, and Theorem 16 in \citet{durmus2023convergence} for the No-U-Turn sampler. Beyond these, \Cref{assumption:MCMC} also covers chains that are polynomially but not geometrically ergodic; see \citet{jarner2002polynomial} for details. We now state the main concentration bound.

The main consequence of \Cref{assumption:MCMC} that we use is that MCMC averages of bounded functions have mean squared error of order $1/m$. This is the only property of the Markov chain needed for our concentration bound.

\begin{lemma}\label{applem:mcmc-mse}
Suppose \Cref{assumption:MCMC} holds, and let $h:\Theta\to\mathbb{R}$ be measurable with $\sup_{\theta\in\Theta}|h(\theta)|\le B<\infty$. Then, for every $m\geq1$,
\begin{align*}
\mathbb{E}_\xi\Big[\Big(\frac1m\sum_{i=1}^m h(\tilde\theta_i)-\mathbb{E}_{\vartheta\sim\trueposterior}[h(\vartheta)]\Big)^2\Big]\le\frac{C_{\rm mc}B^2}{m},
\end{align*}
where $C_{\rm mc}:=4+4\beta C'_{\rm mc}R_0/(\beta-1)$, $C'_{\rm mc}$ is the constant in \Cref{def:poly-ergodic}, and $R_0:=\sup_{m'\geq1}\frac{1}{m'}\sum_{i=1}^{m'}\mathbb{E}_\xi[W(\tilde\theta_i)]<\infty$.
\end{lemma}

\begin{proof}
Let $\bar h:=h-\mathbb{E}_{\vartheta\sim\trueposterior}[h(\vartheta)]$, so that $\sup_{\theta\in\Theta}|\bar h(\theta)|\le2B$, and let $(T^k\bar h)(\theta):=\int\bar h\,dT^k(\theta,\cdot)$ denote the expected value of $\bar h$ after $k$ steps of the chain started at $\theta$. Since $T^k(\theta,\cdot)$ is a probability measure, the definition of the total variation norm in \Cref{def:poly-ergodic} together with \Cref{assumption:MCMC} gives
\begin{align*}
|(T^k\bar h)(\theta)|
=\Big|\int h\,d\big(T^k(\theta,\cdot)-\trueposterior\big)\Big|
\le B\,\big\|T^k(\theta,\cdot)-\trueposterior\big\|_{\mathrm{TV}}
\le C'_{\rm mc}B\,W(\theta)\,k^{-\beta}.
\end{align*}
Expanding the square,
\begin{align*}
\mathbb{E}_\xi\Big[\Big(\frac1m\sum_{i=1}^m\bar h(\tilde\theta_i)\Big)^2\Big]
=\frac{1}{m^2}\sum_{i=1}^m\mathbb{E}_\xi\big[\bar h(\tilde\theta_i)^2\big]
+\frac{2}{m^2}\sum_{1\le i<j\le m}\mathbb{E}_\xi\big[\bar h(\tilde\theta_i)\bar h(\tilde\theta_j)\big].
\end{align*}
The diagonal terms are each at most $4B^2$, so the first term is at most $4B^2/m$. For $i<j$, the tower and Markov properties give $\mathbb{E}_\xi[\bar h(\tilde\theta_j)\mid\tilde\theta_{1:i}]=(T^{j-i}\bar h)(\tilde\theta_i)$, hence
\begin{align*}
\big|\mathbb{E}_\xi\big[\bar h(\tilde\theta_i)\bar h(\tilde\theta_j)\big]\big|
=\big|\mathbb{E}_\xi\big[\bar h(\tilde\theta_i)\,(T^{j-i}\bar h)(\tilde\theta_i)\big]\big|
\le2C'_{\rm mc}B^2\,(j-i)^{-\beta}\,\mathbb{E}_\xi\big[W(\tilde\theta_i)\big].
\end{align*}
Summing over $i<j$, substituting $k=j-i$ and using $\sum_{k=1}^\infty k^{-\beta}\le1+\int_1^\infty x^{-\beta}\,dx=\beta/(\beta-1)$ since $\beta>1$, the cross terms contribute at most
\begin{align*}
\frac{2}{m^2}\cdot2C'_{\rm mc}B^2\,\frac{\beta}{\beta-1}\sum_{i=1}^m\mathbb{E}_\xi\big[W(\tilde\theta_i)\big]
\le\frac{4\beta C'_{\rm mc}B^2R_0}{(\beta-1)\,m}.
\end{align*}
Adding the bounds on the diagonal and cross terms gives
\begin{align*}
\mathbb{E}_\xi\Big[\Big(\frac1m\sum_{i=1}^m\bar h(\tilde\theta_i)\Big)^2\Big]
\le\frac{4B^2}{m}+\frac{4\beta C'_{\rm mc}B^2R_0}{(\beta-1)\,m}
=\frac{C_{\rm mc}B^2}{m},
\end{align*}
which completes the proof.
\end{proof}

We now prove \Cref{thm:finite}, using \Cref{applem:mcmc-mse}.

\begin{proof}
The key observation is that both $S^{\FD}(\mathcal{Q}_r^K)$ and its estimator $\widehat{S}_m^{\FD}(\widehat{\mathcal{Q}}_r^{K,l})$ depend on the samples only through the $K\times K$ matrices $(A,A_c)$ and $(\hat A,\hat A_c)$, respectively. Hence, it suffices to show that the sample matrices are close to the population matrices, and that the sensitivity is stable under small perturbations of these matrices. In Step 1, we show that each matrix is estimated at the usual Monte Carlo rate, since its entries are averages of bounded functions. In Step 2, we turn this into a single high-probability event on which both matrices are accurate, and on which $\hat A_c$ inherits the invertibility of $A_c$. In Step 3, we write both sensitivities as ratios of quadratic forms, and show that $A\preceq MA_c$, where $M=Z_{\mathrm{ref}}^{-1}\norm{\ell(\cdot;x_{1:n})}_{L^\infty(\Pi_{\mathrm{ref}})}$ is the largest ratio between the posterior and prior densities. In Step 4, since the denominators are bounded away from zero and the ratios are bounded by $M$, small errors in the matrices lead to small errors in the sensitivity.

\paragraph{Step 1: Second moments of the empirical matrices.}
Let $A:=\mathbb{E}_{\theta\sim\trueposterior}[J(\theta)^\top J(\theta)]$, and let $\norm{\cdot}_F$ denote the Frobenius norm. For $1\le a,b\le K$, define
$f_{ab}(\theta):=\langle\nabla_\theta\kappa(\bar\theta_a,\theta),\nabla_\theta\kappa(\bar\theta_b,\theta)\rangle$,
so that
$(\hat A_c)_{ab}=\frac1l\sum_{j=1}^l f_{ab}(\theta_j)$,
$(A_c)_{ab}=\mathbb{E}_{\theta\sim\trueprior}[f_{ab}(\theta)]$,
$(\hat A)_{ab}=\frac1m\sum_{i=1}^m f_{ab}(\tilde\theta_i)$ and
$(A)_{ab}=\mathbb{E}_{\theta\sim\trueposterior}[f_{ab}(\theta)]$.
By \Cref{ass:kernel} and \Cref{applem:kernel}, $\norm{\nabla_\theta\kappa(\theta',\theta)}_2\le L_\kappa<\infty$ for all $\theta,\theta'$. Hence, by the Cauchy--Schwarz inequality in $\mathbb{R}^{\paramdim}$, for all $\theta\in\Theta$,
\begin{align*}
|f_{ab}(\theta)|
=\big|\langle\nabla_\theta\kappa(\bar\theta_a,\theta),\nabla_\theta\kappa(\bar\theta_b,\theta)\rangle\big|
\le\norm{\nabla_\theta\kappa(\bar\theta_a,\theta)}_2\,\norm{\nabla_\theta\kappa(\bar\theta_b,\theta)}_2
\le L_\kappa^2,
\end{align*}
so that $\sup_{\theta\in\Theta}|f_{ab}(\theta)|\le L_\kappa^2$.

\emph{Prior matrix.} Since $\theta_1,\ldots,\theta_l$ are i.i.d.\ from $\trueprior$, each entry of
$\hat A_c$ is an unbiased average of $l$ i.i.d.\ bounded random variables. Therefore,
\begin{equation}\label{appeq:priorsecond}
\begin{aligned}
\mathbb{E}_{\theta_{1:l}\overset{\mathrm{iid}}{\sim}\trueprior}\left[\norm{\hat A_c-A_c}_F^2\right]
&=\sum_{a,b=1}^K\mathbb{E}_{\theta_{1:l}\overset{\mathrm{iid}}{\sim}\trueprior}\left[\left(\frac1l\sum_{j=1}^l f_{ab}(\theta_j)-\mathbb{E}_{\theta\sim\trueprior}[f_{ab}(\theta)]\right)^2\right]\\
&=\sum_{a,b=1}^K\operatorname{Var}\left(\frac1l\sum_{j=1}^l f_{ab}(\theta_j)\right)\\
&=\sum_{a,b=1}^K\frac{\operatorname{Var}_{\theta\sim\trueprior}\big(f_{ab}(\theta)\big)}{l}
\le\sum_{a,b=1}^K\frac{\mathbb{E}_{\theta\sim\trueprior}\big[f_{ab}(\theta)^2\big]}{l}
\le\frac{K^2L_\kappa^4}{l}.
\end{aligned}
\end{equation}

\emph{Posterior matrix.} 
Each entry $(\hat A-A)_{ab}=\frac1m\sum_{i=1}^mf_{ab}(\tilde\theta_i)-\mathbb{E}_{\vartheta\sim\trueposterior}[f_{ab}(\vartheta)]$ is the error of an MCMC average of the scalar function $f_{ab}$, which is bounded by $L_\kappa^2$. Hence, by \Cref{applem:mcmc-mse} with $h=f_{ab}$ and $B=L_\kappa^2$, $\mathbb{E}_\xi[(\hat A-A)_{ab}^2]\le C_{\rm mc}L_\kappa^4/m$ for every $1\le a,b\le K$. Summing over the $K^2$ entries gives
\begin{equation}\label{eq:posteriorsecond}
\mathbb{E}_{\xi}\left[\norm{\hat A-A}_F^2\right]
=\sum_{a,b=1}^K\mathbb{E}_{\xi}\left[(\hat A-A)_{ab}^2\right]
\le\frac{C_{\rm mc}K^2L_\kappa^4}{m}.
\end{equation}

\paragraph{Step 2: A simultaneous high-probability event.}
Let $\mathbb{P}$ denote the joint law of $\theta_{1:l}$ and $\tilde\theta_{1:m}$. Let $\norm{\cdot}_{\op}$ denote the operator norm. Fix $\delta\in(0,1)$ and define the error tolerances $t_l=KL_\kappa^2\sqrt{2/(\delta l)}$ and $t_m=KL_\kappa^2\sqrt{(2C_{\rm mc})/(\delta m)}$. These bound the operator-norm errors of $\hat A_c$ and $\hat A$, respectively, each with probability at least $1-\delta/2$.
Since $\norm{\cdot}_{\op}\le\norm{\cdot}_F$, Markov's inequality together with \Cref{appeq:priorsecond} and \Cref{eq:posteriorsecond} gives
\begin{align*}
\mathbb{P}\left(\norm{\hat A_c-A_c}_{\op}>t_l\right)
&\le\frac{\mathbb{E}_{\theta_{1:l}\overset{\mathrm{iid}}{\sim}\trueprior}\left[\norm{\hat A_c-A_c}_F^2\right]}{t_l^2}
\le\frac{\delta}{2},\\
\mathbb{P}\left(\norm{\hat A-A}_{\op}>t_m\right)
&\le\frac{\mathbb{E}_\xi\left[\norm{\hat A-A}_F^2\right]}{t_m^2}
\le\frac{\delta}{2}.
\end{align*}

By the union bound, the event
$\mathcal{E}_\delta:=\{\norm{\hat A_c-A_c}_{\op}\le t_l\ \text{and}\ \norm{\hat A-A}_{\op}\le t_m\}$
satisfies $\mathbb{P}(\mathcal{E}_\delta)\ge1-\delta$.
Let $\gamma_K:=\lambda_{\min}(A_c)>0$ and $c_K:=8K^2L_\kappa^4/\gamma_K^2$. If $l\ge c_K/\delta$, then $t_l^2=2K^2L_\kappa^4/(\delta l)\le\gamma_K^2/4$, i.e.\ $t_l\le\gamma_K/2$. To control $\lambda_{\min}(\hat A_c)$, we use Weyl's inequality \citep[Theorem 4.3.1]{horn2012matrix}: for symmetric matrices $B,E\in\mathbb{R}^{K\times K}$, the eigenvalues satisfy $|\lambda_i(B+E)-\lambda_i(B)|\le\norm{E}_{\op}$ for every $i$, and in particular $\lambda_{\min}(B+E)\ge\lambda_{\min}(B)-\norm{E}_{\op}$. Since $A_c$ and $\hat A_c$ are symmetric, applying this with $B=A_c$ and $E=\hat A_c-A_c$ gives, on $\mathcal{E}_\delta$,
\begin{align*}
\lambda_{\min}(\hat A_c)
\ge\lambda_{\min}(A_c)-\norm{\hat A_c-A_c}_{\op}
\ge\gamma_K-t_l
\ge\frac{\gamma_K}{2}>0.
\end{align*}
In particular, $\hat A_c\succ0$ on $\mathcal{E}_\delta$.

\paragraph{Step 3: Quadratic representations.}
By Assumptions \ref{assump:fd} and \ref{ass:kernel} and \Cref{prop:kef-validity-richness}, every $\Pi_K$ is a well-defined element of $\mathcal{P}_{\FD}(\Theta)$. Moreover, since $\pi_{\mathrm{ref}}\in C^1(\Theta)$ by (A1.1) of \Cref{assump:fd} and $\kappa$ is differentiable by \Cref{ass:kernel}, as in the proof of \Cref{prop:quadratic-form}, $s_{\pi_{\mathrm{ref}}}-s_{\pi_K}=-J\lambda$. Hence $\FD(\Pi_{\mathrm{ref}}\Vert\Pi_K)=\lambda^\top A_c\lambda$ and $\rho^{\FD}(\Pi_K)=\lambda^\top A\lambda$. Since $A_c\succ0$, the argument in the proof of \Cref{prop:quadratic-form}, applied with $(A,A_c)$ in place of $(\hat A,\hat A_c)$, together with homogeneity of the quadratic forms, expresses the sensitivity as a Rayleigh quotient \citep{croot2005rayleigh}:
\begin{equation}\label{appeq:rayleighpop}
S^{\FD}(\mathcal Q_r^K)
=r\sup_{\norm{\lambda}_2=1}\frac{\lambda^\top A\lambda}{\lambda^\top A_c\lambda}.
\end{equation}

Let $M:=Z_{\mathrm{ref}}^{-1}\norm{\ell(\cdot;x_{1:n})}_{L^\infty(\Pi_{\mathrm{ref}})}$, which satisfies $0<M<\infty$ by (A1.2) of \Cref{assump:fd}, as shown in the proof of \Cref{thm:exact-fd-sensitivity}. Since $\tilde\pi_{\mathrm{ref}}=Z_{\mathrm{ref}}^{-1}\ell(\cdot;x_{1:n})\pi_{\mathrm{ref}}$ with $0<Z_{\mathrm{ref}}<\infty$ by (A1.2) of \Cref{assump:fd}, and $Z_{\mathrm{ref}}^{-1}\ell(\theta;x_{1:n})\le M$ for $\trueprior$-almost every $\theta$ by the definition of $M$, we have, for every $\lambda\in\mathbb{R}^K$,
\begin{align*}
0\le\lambda^\top A\lambda
&=\mathbb{E}_{\theta\sim\trueposterior}\big[\norm{J(\theta)\lambda}_2^2\big]
=\mathbb{E}_{\theta\sim\trueprior}\Big[\frac{\ell(\theta;x_{1:n})}{Z_{\mathrm{ref}}}\norm{J(\theta)\lambda}_2^2\Big]\\
&\le M\,\mathbb{E}_{\theta\sim\trueprior}\big[\norm{J(\theta)\lambda}_2^2\big]
=M\,\lambda^\top A_c\lambda.
\end{align*}
By the definition of the Loewner order, this is
\begin{equation}\label{appeq:domination}
0\preceq A\preceq MA_c.
\end{equation}

Similarly to \Cref{appeq:rayleighpop}, since $\hat A_c\succ0$ on $\mathcal{E}_\delta$ by Step 2, \Cref{prop:quadratic-form}, which holds under Assumptions \ref{assump:fd} and \ref{ass:kernel}, together with homogeneity of the quadratic forms, gives on $\mathcal{E}_\delta$
\begin{equation}\label{appeq:rayleighemp}
\widehat{S}_m^{\FD}(\widehat{\mathcal{Q}}_r^{K,l})
=r\sup_{\norm{\lambda}_2=1}\frac{\lambda^\top\hat A\lambda}{\lambda^\top\hat A_c\lambda}.
\end{equation}

\paragraph{Step 4: Perturbation of the Rayleigh quotient.}
Suppose $l\ge c_K/\delta$ and work on $\mathcal{E}_\delta$. Fix $\lambda\in\mathbb{R}^K$ with $\norm{\lambda}_2=1$ and define $p:=\lambda^\top A\lambda$, $q:=\lambda^\top A_c\lambda$, $\Delta p:=\lambda^\top(\hat A-A)\lambda$, $\Delta q:=\lambda^\top(\hat A_c-A_c)\lambda$.
Then $q\ge\gamma_K$ and, by \Cref{appeq:domination}, $0\le p/q\le M$. On $\mathcal{E}_\delta$, we have $|\Delta p|\le t_m$, $|\Delta q|\le t_l$, and, by Step 2, $q+\Delta q=\lambda^\top\hat A_c\lambda\ge\gamma_K/2$. Hence
\begin{align*}
\left|\frac{p+\Delta p}{q+\Delta q}-\frac pq\right|
=\frac{|\Delta p-(p/q)\,\Delta q|}{q+\Delta q}
\le\frac{2}{\gamma_K}\,(t_m+Mt_l).
\end{align*}
The right-hand side does not depend on $\lambda$. Since $|\sup_\lambda F(\lambda)-\sup_\lambda G(\lambda)|\le\sup_\lambda|F(\lambda)-G(\lambda)|$, \Cref{appeq:rayleighpop} and \Cref{appeq:rayleighemp} give, on $\mathcal{E}_\delta$,
\begin{align*}
\left|S^{\FD}(\mathcal Q_r^K)-\widehat{S}_m^{\FD}(\widehat{\mathcal{Q}}_r^{K,l})\right|
&\le\frac{2r}{\gamma_K}(t_m+Mt_l)
=\frac{2\sqrt2\,rKL_\kappa^2}{\gamma_K\sqrt\delta}
\left(\sqrt{C_{\rm mc}}\,m^{-1/2}+M\,l^{-1/2}\right)\\
&\le\frac{C_K}{\sqrt{\delta}}\left(m^{-1/2}+l^{-1/2}\right),
\end{align*}
where
$C_K:=(2\sqrt2\,rKL_\kappa^2)/(\gamma_K)\max\big\{\sqrt{C_{\rm mc}},\,M\big\}$
is independent of $m$, $l$ and $\delta$.

This completes the proof.
\end{proof}

Explicit expressions for $c_K$ and $C_K$ are given in the proof. Both grow polynomially in $K$ and inversely with $\gamma_K:=\lambda_{\min}(A_c)$, which typically decreases as centres are added since the kernel gradients become increasingly correlated. Hence, larger $K$ requires more prior samples $l\geq c_K/\delta$. In practice, $\gamma_K$ can be monitored through $\lambda_{\min}(\hat A_c)$.

\section{EXPERIMENTS}\label{appsec:experiments}
This appendix details the experiments of \Cref{sec:experiments}: the Gaussian location model (\Cref{appsubsec:gaussian_location_model}), the autoregressive model (\Cref{appsubsec:autoregressive_model}), and the Bayesian neural network (\Cref{appsubsec:bayesian_neural_network}).

\subsection{Gaussian Location Model}\label{appsubsec:gaussian_location_model} 

Additional results for the Conjugate Gaussian Location Model of \Cref{subsec:gaussian_location_model}. 

\begin{figure}[t!]
\centering
\begin{subfigure}[b]{0.35\textwidth}
    \includegraphics[width=\linewidth]{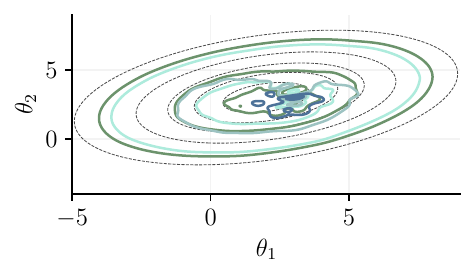}
    \caption{}    \label{appfig:gaussian2d_runtime_diff_basis_diff_radii}
\end{subfigure}
\begin{subfigure}[b]{0.35\textwidth}
    \centering
    \includegraphics[width=\linewidth]{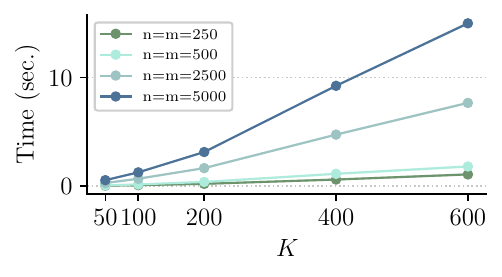}
    \caption{}
    \label{appfig:gaussian2d_runtime_diff_basis_diff_samples}
\end{subfigure}
\caption{\textit{Gaussian $\paramdim=2$ location model.} (a) Plot of the reference prior 
$\pi_\mathrm{ref}$ (\textcolor{black}{%
\rule[0.5ex]{0.25em}{1.0pt}\hspace{0.15em}%
\rule[0.5ex]{0.25em}{1.0pt}\hspace{0.15em}%
\rule[0.5ex]{0.25em}{1.0pt}%
}) and worst-case priors $\pi_K^{\lambda_{\text{sup}}}$ for $r = 10$ (\textcolor{darkgreyblue}{\rule[0.5ex]{1.2em}{1.0pt}}), $r = 5$ (\textcolor{lightgreyblue}{\rule[0.5ex]{1.2em}{1.0pt}}), $r = 1$ (\textcolor{bluemint}{\rule[0.5ex]{1.2em}{1.0pt}}), $r = 0.5$ (\textcolor{greengrey}{\rule[0.5ex]{1.2em}{1.0pt}}). (b) Mean computational cost over $1000$ repetitions for $m=l$.
}
\label{appfig:gaussian_2d_location_model}
\end{figure}

We consider two cases. Initially, for $\paramdim=1$ we set $\mu_{\text{ref}}= 2$, $\Sigma_{\text{ref}}=16$ and $K=100$, and for $\paramdim =2$ we set $\mu_{\text{ref}}=[2,3]^\top$, $\Sigma_{\text{ref}}=[[8,2],[2,4]]^\top$ and $K=1000$. \Cref{appfig:gaussian_2d_location_model} shows that the behaviour observed in the univariate case carries over to $\paramdim=2$: as $r$ increases, the worst-case prior departs further from $\pi_{\mathrm{ref}}$ and becomes more concentrated. The computational runtime also increases with the number of samples and $K$.

\paragraph{Closed-form for the RBF kernel.}
Let $\trueprior=\mathcal N_{\paramdim}(\mu_{\mathrm{ref}},\Sigma_{\mathrm{ref}})$ and consider the RBF kernel
$\kappa(\bar\theta_i,\theta)
=\exp\left(
-(\|\theta-\bar\theta_i\|_2^2)/(2\gamma^2)
\right)$,
where $\bar\theta_i$ is the $i$th kernel centre and $\gamma>0$ is the lengthscale. 

The constraint matrix $A_c$ can be written in closed form. Let the kernel centres be collected in
$
\bar\Theta
=
\begin{pmatrix}
\bar\theta_1 & \cdots & \bar\theta_K
\end{pmatrix}
\in\mathbb R^{\paramdim\times K},
$
and define
$
U_{\mathrm{ref}}
=
\mu_{\mathrm{ref}}\mathbf 1_K^\top-\bar\Theta.
$
For any symmetric matrix $P\in\mathbb R^{\paramdim\times\paramdim}$, define
$
G_{\mathrm{ref}}(P)
=
U_{\mathrm{ref}}^\top P U_{\mathrm{ref}}
$
and
$
Q_{\mathrm{ref}}(P)
=
\frac{1}{4}
\left[
\operatorname{diag}\{G_{\mathrm{ref}}(P)\}\mathbf 1_K^\top
+
\mathbf 1_K\operatorname{diag}\{G_{\mathrm{ref}}(P)\}^\top
+
2G_{\mathrm{ref}}(P)
\right]
$
with $(i,j)$th entry being
\begin{align}
\left[Q_{\mathrm{ref}}(P)\right]_{ij}
=
\left(
\mu_{\mathrm{ref}}
-
\frac{\bar\theta_i+\bar\theta_j}{2}
\right)^\top
P
\left(
\mu_{\mathrm{ref}}
-
\frac{\bar\theta_i+\bar\theta_j}{2}
\right).
\end{align}
Also define the matrix of squared pairwise distances between the centres
$
D=\operatorname{diag}(\bar\Theta^\top\bar\Theta)\mathbf 1_K^\top
+\mathbf 1_K\operatorname{diag}(\bar\Theta^\top\bar\Theta)^\top-
2\bar\Theta^\top\bar\Theta,
$
so that $D_{ij}=\|\bar\theta_i-\bar\theta_j\|_2^2$, and let
$
B_{\mathrm{ref}}
=
I_{\paramdim}
+
2/(\gamma^2)\Sigma_{\mathrm{ref}}.
$
Then the complete constraint matrix is
\begin{align}
A_c
=
\frac{|B_{\mathrm{ref}}|^{-1/2}}{\gamma^4}
\exp^{\circ}\left(
-\frac{D}{4\gamma^2}
-
\frac{Q_{\mathrm{ref}}(B_{\mathrm{ref}}^{-1})}{\gamma^2}
\right)
\odot
\left[
\operatorname{tr}\left(
\Sigma_{\mathrm{ref}}B_{\mathrm{ref}}^{-1}
\right)\mathbf 1_K\mathbf 1_K^\top
+
Q_{\mathrm{ref}}(B_{\mathrm{ref}}^{-2})
-
\frac{D}{4}
\right],
\end{align}
where $\odot$ denotes the Hadamard product and $\exp^\circ$ denotes elementwise exponentiation.

Similarly, $A$ can be written in closed form since, by conjugacy, the reference posterior is
$\trueposterior=\mathcal N_{\paramdim}(\mu_{\mathrm{post}},\Sigma_{\mathrm{post}})$, where $\Sigma_{\mathrm{post}}
=
\left(\Sigma_{\mathrm{ref}}^{-1}+n\Sigma_\ell^{-1}\right)^{-1}$, $\mu_{\mathrm{post}}
=
\Sigma_{\mathrm{post}}
\left(\Sigma_{\mathrm{ref}}^{-1}\mu_{\mathrm{ref}}+n\Sigma_\ell^{-1}\bar x\right)$, and $\bar x=\frac{1}{n}\sum_{i=1}^n x_i$ is the sample mean. Define
$
U_{\mathrm{post}}
=
\mu_{\mathrm{post}}\mathbf 1_K^\top-\bar\Theta,
$
and let
$
G_{\mathrm{post}}(P)
=
U_{\mathrm{post}}^\top P U_{\mathrm{post}}
$
and
$
Q_{\mathrm{post}}(P)
=
\frac{1}{4}
\left[
\operatorname{diag}\{G_{\mathrm{post}}(P)\}\mathbf 1_K^\top
+
\mathbf 1_K\operatorname{diag}\{G_{\mathrm{post}}(P)\}^\top
+
2G_{\mathrm{post}}(P)
\right].
$
Furthermore, define
$
B_{\mathrm{post}}
=
I_{\paramdim}
+
2/(\gamma^2)\Sigma_{\mathrm{post}}.
$
As a result,
\begin{align}
A
=
\frac{|B_{\mathrm{post}}|^{-1/2}}{\gamma^4}
\exp^{\circ}\left(
-\frac{D}{4\gamma^2}
-
\frac{Q_{\mathrm{post}}(B_{\mathrm{post}}^{-1})}{\gamma^2}
\right)
\odot
\left[
\operatorname{tr}\left(
\Sigma_{\mathrm{post}}B_{\mathrm{post}}^{-1}
\right)\mathbf 1_K\mathbf 1_K^\top
+
Q_{\mathrm{post}}(B_{\mathrm{post}}^{-2})
-
\frac{D}{4}
\right].
\end{align}

\begin{figure}[t!]
\centering
\begin{subfigure}[b]{0.35\linewidth}
    \centering
    \includegraphics[width=\textwidth]{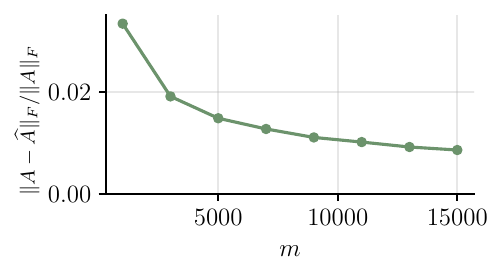}
    \caption{}
    \label{appfig:gaussian_1d_location_model_closed_form_A_error}
\end{subfigure}
\begin{subfigure}[b]{0.35\linewidth}
    \centering
    \includegraphics[width=\textwidth]{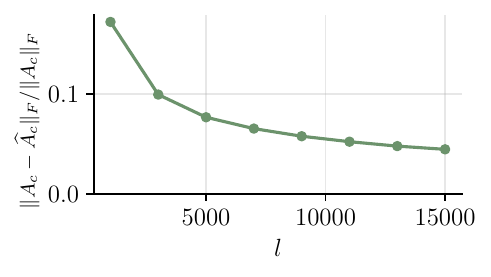}
    \caption{}
    \label{appfig:gaussian_1d_location_model_closed_form_Ac_error}
\end{subfigure}
\vspace{-2.5mm}
\caption{\textit{Gaussian location model estimation errors.} For $\paramdim=1$ (a) $A$, (b) $A_c$. Averaged over 1000 runs.}
\label{appfig:gaussian_1d_location_model_estimation_errors}
\end{figure}
Consequently, the approximated sensitivity can also be calculated in closed form as $S^{\FD}(\mathcal Q_r^K)=r\mu_{\sup}$, where $\mu_{\sup}$ is the largest generalised eigenvalue of the problem $Av=\mu A_c v$.
\Cref{appfig:gaussian_1d_location_model_estimation_errors} provides the relative estimation errors for the univariate model matrices, which decay with the growth of the sample size.

\paragraph{Closed-form true sensitivity.}
With $\ell(\theta;x_{1:n})\propto
\mathcal{N}_{\paramdim}(\theta;\bar{x},\Sigma_\ell/n)$ and $\pi_{\mathrm{ref}} =
\mathcal{N}_{\paramdim}(\mu_{\mathrm{ref}},\Sigma_{\mathrm{ref}})$, standard Gaussian
identities give
\begin{align*}
    \frac{\|\ell(\cdot;x_{1:n})\|_{L^\infty(\Pi_{\mathrm{ref}})}}{Z_{\mathrm{ref}}}
    \;=\;
    \sqrt{\frac{\left|\Sigma_\ell/n+\Sigma_{\mathrm{ref}}\right|}{\left|\Sigma_\ell/n\right|}}
    \,\exp\!\left(
    \tfrac{1}{2}(\bar{x}-\mu_{\mathrm{ref}})^\top
    \left(\Sigma_\ell/n+\Sigma_{\mathrm{ref}}\right)^{-1}
    (\bar{x}-\mu_{\mathrm{ref}})
    \right),
\end{align*}
so that $S^{\FD}(\mathcal{Q}_r) = r\|\ell(\cdot;x_{1:n})\|_{L^\infty(\Pi_{\mathrm{ref}})} / Z_{\mathrm{ref}}$ by \Cref{thm:exact-fd-sensitivity}.

\paragraph{Hyperparameter choice.}

\begin{figure}[t]
\centering
\begin{subfigure}[b]{0.35\columnwidth}
    \centering
    \includegraphics[width=\textwidth]{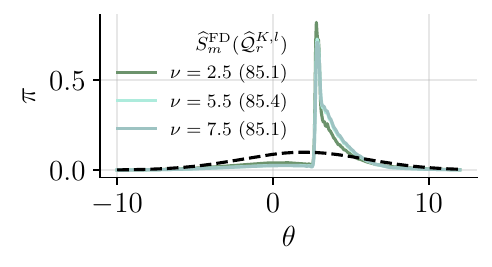}
    \caption{}
    \label{appfig:gaussian_1d_location_model_kernel_matern_diff_nu}
\end{subfigure}%
\hspace{0.02\columnwidth}%
\begin{subfigure}[b]{0.28\columnwidth}
    \centering
    \includegraphics[width=\textwidth]{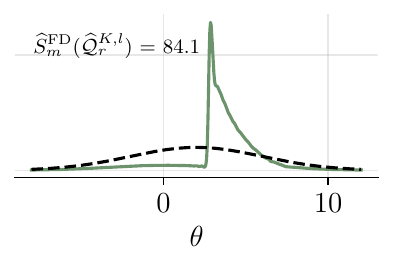}
    \caption{}
    \label{appfig:gaussian_1d_location_model_kernel_rbf}
\end{subfigure}
\caption{\textit{Gaussian univariate location model: kernel choice.}
$\pi_K^{\lambda_{\sup}}$ (\textcolor{greengrey}{\rule[0.5ex]{1.2em}{1.0pt}}, \textcolor{mint}{\rule[0.5ex]{1.2em}{1.0pt}}, \textcolor{lightgreyblue}{\rule[0.5ex]{1.2em}{1.0pt}}) and
$\pi_\mathrm{ref}$ (\textcolor{black}{%
\rule[0.5ex]{0.25em}{1.0pt}\hspace{0.15em}%
\rule[0.5ex]{0.25em}{1.0pt}\hspace{0.15em}%
}) for (a) $\mathrm{Mat\acute{e}rn}$ with $\nu=2.5,5.5,7.5$ and (b) RBF kernels.}
\label{fig:kef-kernel-choice}
\end{figure}

First, we compare $\mathrm{Mat\acute{e}rn}$ with $\nu=2.5,5.5,7.5$ (\Cref{appfig:gaussian_1d_location_model_kernel_matern_diff_nu}) and an RBF kernel (\Cref{appfig:gaussian_1d_location_model_kernel_rbf}). As $\nu$ increases, $\pi_K^{\lambda_{\sup}}$ does not change much, and neither do the sensitivity values. The RBF produces similar results. 

\begin{figure}[t]
\centering
\begin{subfigure}[b]{0.48\columnwidth}
    \centering
    \includegraphics[width=\textwidth]{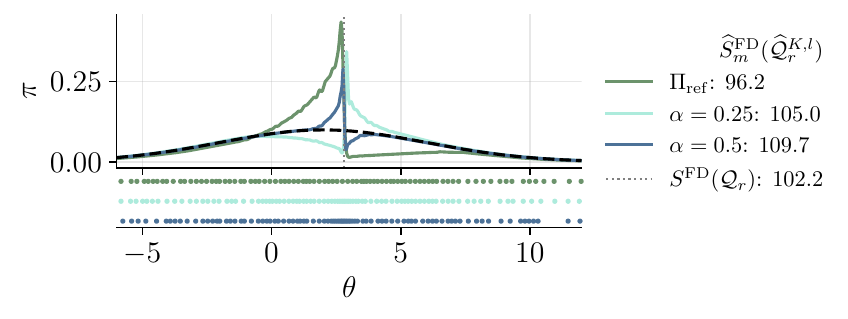}
    \caption{}
    \label{appfig:gaussian_1d_location_model_centers_recommended_K100}
\end{subfigure}%
\hspace{0.02\columnwidth}%
\begin{subfigure}[b]{0.48\columnwidth}
    \centering
    \includegraphics[width=\textwidth]{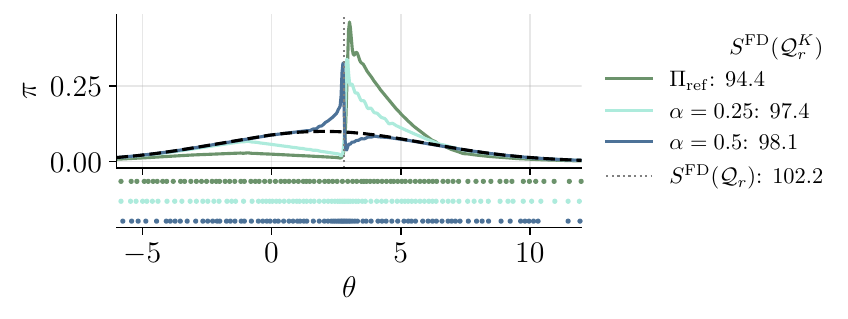}
    \caption{}
    \label{appfig:gaussian_1d_location_model_centers_rbf_recommended_K100}
\end{subfigure}
\caption{\textit{Gaussian univariate location model: choice of centres.}
$\pi_K^{\lambda_{\sup}}$ and $\pi_\mathrm{ref}$ (\textcolor{black}{%
\rule[0.5ex]{0.25em}{1.0pt}\hspace{0.15em}%
\rule[0.5ex]{0.25em}{1.0pt}\hspace{0.15em}%
}) for centres $\{\bar{\theta}_i\}_{i=1}^K$ (\textcolor{greengrey}{\textbullet}, \textcolor{bluemint}{\textbullet}, \textcolor{darkgreyblue}{\textbullet}) selected from $\trueprior$ (\textcolor{greengrey}{\rule[0.5ex]{1.2em}{1.0pt}}) and from $\alpha\trueposterior+(1-\alpha)\trueprior$ with $\alpha=0.25$ (\textcolor{mint}{\rule[0.5ex]{1.2em}{1.0pt}}) and $\alpha=0.5$ (\textcolor{darkgreyblue}{\rule[0.5ex]{1.2em}{1.0pt}}), using (a) $\mathrm{Mat\acute{e}rn}$ and (b) RBF kernels.}
\label{fig:kef-centres-choice}
\end{figure}

Before discussing the choice of centres $\{\bar{\theta}_i \}_{i=1}^K$, note that the worst-case priors in \Cref{thm:exact-fd-sensitivity} concentrate at the maximum of the likelihood, so the sieve is most accurate when centres lie in high-likelihood regions. Choosing centres solely from $\trueposterior$ can be problematic: first, they may miss high-likelihood regions under prior–data conflict; second, they may cluster where few prior samples contribute to $\hat A_c$, potentially making it singular. Thus, by default, we recommend drawing centres from $\trueprior$, though a concentrated likelihood may require a large $K$.
Alternatively, centres can be drawn from $\alpha\trueposterior+(1-\alpha)\trueprior$, $\alpha\in(0,1)$, using samples independent of $\{\tilde\theta_i \}_{i=1}^m$ and $\{\theta_i\}_{i=1}^l$. This places centres near the posterior while retaining prior support, providing the almost surely dense, distinct centres required by \Cref{prop:kef-validity-richness} and \Cref{applem:pop-pd}. Figures \ref{appfig:gaussian_1d_location_model_centers_recommended_K100} and \ref{appfig:gaussian_1d_location_model_centers_rbf_recommended_K100} show that the method is sensitive to the source of the centres. For the Matérn kernel, we report the estimate $\widehat{S}^{\FD}_m(\widehat{\mathcal{Q}}_r^{K,l})$; for the RBF kernel, we approximate $S^{\FD}(\mathcal{Q}^K_r)$ using the available closed form. Even though, in both cases, the sensitivity value becomes larger as the fraction of centres drawn from $\trueposterior$ increases, choosing centres from $\trueposterior$ can make $\widehat{A}_c$ ill-conditioned. Therefore, $\alpha$ should not be too large. We note that, for the Mat\'ern kernel, $\widehat{S}^{\FD}_m(\widehat{\mathcal{Q}}_r^{K,l})$ becomes larger than the oracle $S^{\FD}(\mathcal{Q}_r)$ due to the estimation error.

\paragraph{Connection to Huber contamination.}
First, we verify \Cref{assump:fd} for a $\paramdim$-dimensional Gaussian reference prior
$\trueprior=\mathcal N_{\paramdim}(\mu_{\mathrm{ref}},\Sigma_{\mathrm{ref}})$. We have $\mathrm{supp}(\pi_\mathrm{ref})=\mathbb R^{\paramdim}$ and $\pi_\mathrm{ref} \in C^{\infty}(\Theta)$ is strictly positive on $\mathbb R^{\paramdim}$. Moreover,
$\mathbb E_{\theta\sim\trueprior}
\left[\left\|
s_{\pi_{\mathrm{ref}}}(\theta)\right\|_2^2\right] =
\mathbb E_{\theta\sim\trueprior}\left[
(\theta-\mu_{\mathrm{ref}})^\top
\Sigma_{\mathrm{ref}}^{-2}
(\theta-\mu_{\mathrm{ref}})
\right]=\operatorname{tr}\left(\Sigma_{\mathrm{ref}}^{-2}\Sigma_{\mathrm{ref}}\right)=\operatorname{tr}
\left(\Sigma_{\mathrm{ref}}^{-1}\right)<\infty$.
Therefore,
$s_{\pi_{\mathrm{ref}}}\in L^2(\trueprior)$ and
(A1.1) holds. For observations $x_{1:n}$, the likelihood is
\begin{align*}
\ell(\theta;x_{1:n})
=
\prod_{i=1}^n
(2\pi)^{-\paramdim/2}
|\Sigma_\ell|^{-1/2}
\exp\left\{
-\frac{1}{2}
(x_i-\theta)^\top
\Sigma_\ell^{-1}
(x_i-\theta)
\right\}.
\end{align*}
As a function of $\theta$, the likelihood is continuous and strictly positive
on $\mathbb R^{\paramdim}$. Furthermore,
$\ell(\theta;x_{1:n})\leq(2\pi)^{-n\paramdim/2}|\Sigma_\ell|^{-n/2}<\infty$
for every $\theta\in\mathbb R^{\paramdim}$. Hence $\ell(\cdot;x_{1:n})$ is
continuous and in $L^\infty(\trueprior)$, and (A1.2) holds.

Now, we find constants from \Cref{lemm:huber-contamination-finiteness} for the reference prior. By the triangle and Cauchy--Schwarz inequalities,
\begin{align*}
\left\|
s_{\pi_{\mathrm{ref}}}(\theta)
\right\|_2
&=
\left\|
\Sigma_{\mathrm{ref}}^{-1}\theta
-
\Sigma_{\mathrm{ref}}^{-1}\mu_{\mathrm{ref}}
\right\|_2
\leq
\left\|
\Sigma_{\mathrm{ref}}^{-1}
\right\|_{\mathrm{op}}
\|\theta\|_2
+
\left\|
\Sigma_{\mathrm{ref}}^{-1}\mu_{\mathrm{ref}}
\right\|_2\\
&\leq
\sqrt{
\left\|
\Sigma_{\mathrm{ref}}^{-1}
\right\|_{\mathrm{op}}^2
+
\left\|
\Sigma_{\mathrm{ref}}^{-1}\mu_{\mathrm{ref}}
\right\|_2^2
}
\sqrt{1+\|\theta\|_2^2}.
\end{align*}
Thus, we may take
$C_{\mathrm{ref}}=\sqrt{\left\|\Sigma_{\mathrm{ref}}^{-1}\right\|_{\mathrm{op}}^2 +
\left\|\Sigma_{\mathrm{ref}}^{-1}\mu_{\mathrm{ref}}\right\|_2^2}$
and $f(\theta) = \sqrt{1+\|\theta\|_2^2}$, leading to
$M_{\mathrm{ref}} =
\mathbb E_{\theta\sim\trueprior}
\left[
f(\theta)^2
\right] =
\mathbb E_{\theta\sim\trueprior} \left[ 1+\|\theta\|_2^2 \right] =
1+ \|\mu_{\mathrm{ref}}\|_2^2 + \operatorname{tr}(\Sigma_{\mathrm{ref}}) < \infty$.

Now, we move to a contamination class containing several parametric families
$\mathcal U = \mathcal U_{\mathrm G} \cup \mathcal U_{\mathrm T} \cup \mathcal U_{\mathrm L}$,
where $\mathcal U_{\mathrm G}$, $\mathcal U_{\mathrm T}$ and
$\mathcal U_{\mathrm L}$ denote classes of multivariate Gaussian,
multivariate Student-$t$, and product logistic distributions,
respectively. 
First, consider the Gaussian contamination class
\begin{align*}
\mathcal U_{\mathrm G}
=
\Big\{
\mathcal N_{\paramdim}(\mu,\Sigma):
\|\mu\|_2\leq B_{\mathrm G},
\quad
\lambda_{\min}(\Sigma)
\geq
\underline{\lambda}_{\mathrm G}>0
\Big\}.
\end{align*}
Using the triangle inequality, the definition of the operator norm, and the Cauchy--Schwarz inequality, we obtain
$\|s_u(\theta)\|_2
\leq \sqrt{
\|\Sigma^{-1}\|_{\mathrm{op}}^2 + \|\Sigma^{-1}\mu\|_2^2} \sqrt{1+\|\theta\|_2^2}$.
Since
$\|\Sigma^{-1}\|_{\mathrm{op}} = 1 / \lambda_{\min}(\Sigma)
\leq 1 / \underline{\lambda}_{\mathrm G}$
and $
\|\Sigma^{-1}\mu\|_2
\leq
\|\Sigma^{-1}\|_{\mathrm{op}}\|\mu\|_2
\leq B_{\mathrm G} / \underline{\lambda}_{\mathrm G}$,
it follows that for $f(\theta)=\sqrt{1+\|\theta\|_2^2}$ and $C_{\mathrm G}=\sqrt{1+B_{\mathrm G}^2} / \underline{\lambda}_{\mathrm G}$,
$\sup_{U\in\mathcal U_{\mathrm G}} \|s_u(\theta)\|_2 \leq C_{\mathrm G}f(\theta)$. Second, consider the multivariate Student-$t$ class
\begin{align*}
\mathcal U_{\mathrm T}
=
\Big\{
t_{\nu,\paramdim}(a,\Sigma):
a\in\mathbb R^{\paramdim},
\quad
\lambda_{\min}(\Sigma)
\geq
\underline{\lambda}_{\mathrm T}>0,
\quad
\underline{\nu}\leq\nu\leq\overline{\nu}
\Big\}.
\end{align*}
Here, $a$ and $\Sigma$ are the location vector and scale matrix,
respectively. The score is
\begin{align*}
s_u(\theta)
=
-
\frac{\nu+\paramdim}
{\nu+(\theta-a)^\top\Sigma^{-1}(\theta-a)}
\Sigma^{-1}(\theta-a).
\end{align*}
Let $z = \Sigma^{-1/2}(\theta-a)$. Then,
$(\theta-a)^\top\Sigma^{-1}(\theta-a)=\|z\|_2^2$
and
$
\left\|
\Sigma^{-1}(\theta-a)
\right\|_2
=
\left\|
\Sigma^{-1/2}z
\right\|_2
\leq
\|\Sigma^{-1/2}\|_{\mathrm{op}}\|z\|_2
=
\|z\|_2 / 
{\sqrt{\lambda_{\min}(\Sigma)}}
$.
Therefore,
\begin{align*}
\|s_u(\theta)\|_2
\leq
\frac{\nu+\paramdim}
{\sqrt{\lambda_{\min}(\Sigma)}}
\frac{\|z\|_2}{\nu+\|z\|_2^2}.
\end{align*}
Since $\sup_{q\geq0} q / (\nu+q^2) = 1 / (2\sqrt{\nu})$,
we obtain
$\|s_u(\theta)\|_2 \leq C_{\mathrm T}$,
where $C_{\mathrm T} =
1 / (2\sqrt{\underline{\lambda}_{\mathrm T}})\allowbreak
\max_{\nu\in[\underline{\nu},\overline{\nu}]}
(\nu+\paramdim) / \sqrt{\nu}$.
Because $f(\theta)\geq1$, it follows that
$\sup_{U\in\mathcal U_{\mathrm T}}
\|s_u(\theta)\|_2 \leq C_{\mathrm T}f(\theta)$.

Finally, consider the product logistic class
\begin{align*}
\mathcal U_{\mathrm L}
=
\left\{
\bigotimes_{j=1}^{\paramdim}
\operatorname{Logistic}(a_j,\omega_j):
a\in\mathbb R^{\paramdim},
\quad
\omega_j\geq\underline{\omega}_{\mathrm L}>0
\text{ for every }j
\right\}.
\end{align*}
The $j$th component of its score is
$[s_u(\theta)]_j =
-1 / \omega_j
\tanh\left(
(\theta_j-a_j) / (2\omega_j)
\right)$.
Since $|\tanh(z)|\leq1$ for every $z\in\mathbb R$,
$|[s_u(\theta)]_j| \leq
1 / \omega_j \leq
1 / \underline{\omega}_{\mathrm L}$.
Consequently,
$\|s_u(\theta)\|_2^2 =
\sum_{j=1}^{\paramdim}
[s_u(\theta)]_j^2
\leq
\paramdim / \underline{\omega}_{\mathrm L}^2$
and hence $\sup_{U\in\mathcal U_{\mathrm L}} \|s_u(\theta)\|_2
\leq C_{\mathrm L}f(\theta)$ with $C_{\mathrm L}
= \sqrt{\paramdim} / 
{\underline{\omega}_{\mathrm L}}$. All distributions in these three classes have support
$\mathbb R^{\paramdim}$, continuously differentiable positive densities,
and scores belonging to $L^2(\trueprior)$. Therefore,
$\mathcal U\subseteq\mathcal P_{\FD}(\mathbb R^{\paramdim})$,
with uniform score constant
$C_{\mathcal U}
=
\max\left\{
C_{\mathrm G},
C_{\mathrm T},
C_{\mathrm L}
\right\}$.
Using the constants derived for the Gaussian reference prior,
\Cref{lemm:huber-contamination-finiteness} gives
\begin{align*}
\sup_{U\in\mathcal U}
\FD(\trueprior\|U)
\leq
\left(
C_{\mathrm{ref}}+C_{\mathcal U}
\right)^2
M_{\mathrm{ref}}.
\end{align*}
Thus, any radius satisfying $r \geq \left(
C_{\mathrm{ref}}+C_{\mathcal U}
\right)^2
M_{\mathrm{ref}}$ ensures that $\mathcal Q_r$ contains the Huber
neighbourhood generated by $\mathcal U$.

For our univariate experiment, where
$\paramdim=1$, $\mu_{\mathrm{ref}}=2$ and
$\Sigma_{\mathrm{ref}}=16$, the reference constants are
$C_{\mathrm{ref}}=\sqrt{5} / 16$, $M_{\mathrm{ref}}=21$.
Also, consider the contamination classes
\begin{align*}
\mathcal U_{\mathrm G}
&=
\left\{
\mathcal N(\mu,\sigma^2):
|\mu|\leq3,
\quad
\sigma\geq4
\right\},
\\
\mathcal U_{\mathrm T}
&=
\left\{
t_\nu(a,\omega):
a\in\mathbb R,
\quad
\omega\geq4,
\quad
1\leq\nu\leq10
\right\},
\\
\mathcal U_{\mathrm L}
&=
\left\{
\operatorname{Logistic}(a,\omega):
a\in\mathbb R,
\quad
\omega\geq4
\right\}.
\end{align*}
leading to
$C_{\mathcal U}=\max\left\{
C_{\mathrm G},
C_{\mathrm T},
C_{\mathrm L}\right\} =
11 / (8\sqrt{10})$.
Consequently, by \Cref{prop:fd-ball-controls-huber}, choosing
$r\geq6.94$ ensures that $
S^{\FD}(\mathcal Q_{\mathrm{Huber}})
\leq
S^{\FD}(\mathcal Q_{r})$.

\paragraph{Advantages of \texttt{FDsens+} over \texttt{FDsens}.}
The advantage of  \texttt{FDsens+} over \texttt{FDsens} is illustrated in \Cref{fig:gaussian_1d_location_model_param_nonparam_skewness_comparison} for $\paramdim=1$. There, we compare our nonparametric neighbourhood with one restricted to candidate priors $\candidateprior=\mathcal{N}(\mu,\sigma^2)$, where $\Gamma=\{(\mu,\sigma)^\top\in[-10,10]\times[2,5]\}$. Unlike the parametric neighbourhood, the nonparametric neighbourhood is able to capture sensitivity to skewness, excess kurtosis, and multimodality.

\subsection{Autoregressive Model}\label{appsubsec:autoregressive_model} 
Additional results for the  Autoregressive Model of \Cref{subsec:autoregressive_model}.

\paragraph{Transformation to $z$-parametrisation.}
For each component $\theta_j$, define
$z_j=\Phi^{-1}\left(F_{\mathrm{ref},j}(\theta_j)\right)$,
where $F_{\mathrm{ref},j}$ is the CDF of $\Pi_{\mathrm{ref},j}$ and $\Phi$ is the standard Gaussian CDF. By construction, $\pi_\mathrm{ref}(z)=\prod_{j=1}^{\paramdim}\mathcal N(z_j;0,1)$. For the Gaussian components, the transformations reduce to $z_\alpha=\frac{\alpha}{5}$, $z_{\beta_s}=\frac{\beta_s}{5}$ for $s\in\{1,\ldots,5\}$. For $\sigma\sim\mathrm{HalfCauchy}(0,1)$, we use $z_\sigma=\Phi^{-1}\left(\frac{2}{\pi}\arctan(\sigma)\right)$.

Thus, the nonparametric kernel exponential family candidate prior density is $\pi_K(z) = \prod_{j=1}^{\paramdim} \pi_{K,j}(z_j)$ with
$
\pi_{K,j}(z_j)
\propto
\exp\left(
\sum_{k=1}^K
\lambda_{j,k}\kappa(\bar z_{j,k},z_j)
\right)
\phi(z_j),
$
where $\phi$ is the standard Gaussian density. The parametric candidate prior is $\pi(z) = \prod_{j=1}^{\paramdim} \mathcal N(z_j;\mu_{z,j},\sigma_{z,j}^2)$.

\paragraph{Radius selection.}
We calibrate the radius using
\Cref{prop:fd-ball-controls-parametric-exp-family}: in our case,
$\eta=(\mu_z/\sigma_z^2,-1/(2\sigma_z^2))$, $T(z)=(z,z^2)$,
$\eta_{\mathrm{ref}}=(0,-1/2)$ and
$\mathbb{E}_{z\sim\mathcal N(0,1)}[\nabla_z T(z)^\top\nabla_z T(z)]=\mathrm{diag}(1,4)$, so we take $r_j \geq 0.71$ for every $j$.

\begin{figure}[t!]
    \centering
    \begin{subfigure}[b]{0.4\textwidth}
        \centering
        \includegraphics[width=\linewidth]{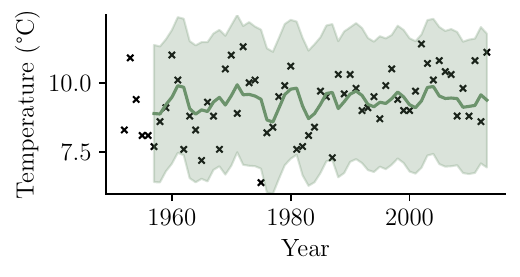}
        \caption{}
        \label{appfig:kilpisjarvi_posterior_predictive_ref}
    \end{subfigure}
    \begin{subfigure}[b]{0.4\textwidth}
        \centering
        \includegraphics[width=\linewidth]{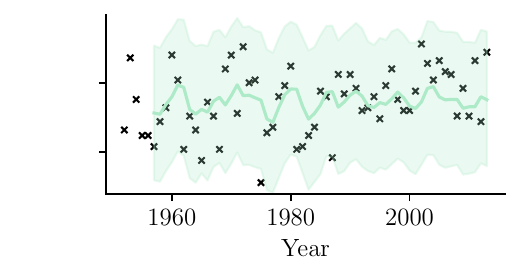}
        \caption{}
        \label{appfig:kilpisjarvi_posterior_predictive_worst_case}
    \end{subfigure}
    \caption{\textit{AR(5) model.} Posterior predictive mean and $95\%$ credible regions under (a) the reference prior and (b) the \texttt{FDsens+} worst-case prior. $\times$ denotes the observed temperatures.}
    \label{appfig:kilpisjarvi_posterior_predictive}
\end{figure}

\paragraph{Posterior predictive.}
To assess whether the worst-case perturbation identified by \texttt{FDsens+} propagates to downstream predictions, we compare the posterior predictive distributions under $\trueprior$ and under the worst-case prior $\Pi_K^{\lambda_{\sup}}$. Samples from the corresponding posterior are obtained with NUTS in Stan by supplying the unnormalised log density of $\pi_K^{\lambda_{\sup}}$. The results are shown in \Cref{appfig:kilpisjarvi_posterior_predictive}. As in the parametric analysis of \citet{Odnoblyudova2026}, the worst-case prior has little visible impact on the posterior predictive. Under both priors, the predictive means follow almost identical trajectories and the $95\%$ credible regions have comparable widths. We note, however, that this conclusion is specific to the chosen radius; larger radii may lead to more pronounced differences in the posterior predictive.

\subsection{Bayesian Neural Network}\label{appsubsec:bayesian_neural_network} 
Additional results for \Cref{subsec:bayesian_neural_network}.
Our experiments are based on the setup and code of \citet{fortuin2022bayesian}, which can be found at \url{https://github.com/ratschlab/bnn_priors/tree/main}.

\paragraph{Reference priors.}
For both the Gaussian and Student-$t$ reference priors, $\sigma_{\mathrm{ref},L}=1.41/\sqrt{\mathrm{fan\_in}_L}$ follows He initialisation
\citep{he2015delving}, with $\mathrm{fan\_in}$ being the layer input size. We consider regression for five UCI datasets \citep{ucidataset}, obtaining $m=10^4$ posterior samples per reference prior using Verlet SGLD with Metropolis–Hastings correction and 
$60$ learning-rate cycles.

\paragraph{Sensitivity calculation.}
We use a single set of centres  per weight layer, and another set of
centres for the biases.
Since the constraint matrix $\hat A_c$ depends only on kernel geometry within a layer or bias block, it is computed once per block, while the objective matrix $\hat A^{(j)}$ must be recomputed per parameter. This reduces the computational complexity to
$O\big(B\,lK^2 + \paramdim(mK^2+K^3)\big)$, where $B=4$ is the number of
blocks ($3$ weight layers and $1$ bias block).

Theoretical sensitivity from \Cref{eq:exact_sensitivity} is infeasible in this setting as both $Z_{\mathrm{ref}}$
and $\|\ell(\cdot;x_{1:n})\|_{L^\infty(\Pi_{\mathrm{ref}})}$ include the likelihood, which couples all $\paramdim$ parameters jointly and does not inherit the per-parameter factorisation of $\pi_\mathrm{ref}$. Thus, $Z_{\mathrm{ref}}$ must be estimated as a single high-dimensional marginal and $\|\ell(\cdot;x_{1:n})\|_{L^\infty(\Pi_{\mathrm{ref}})}$ requires a certified global minimum
of the training loss over the full $\paramdim$-dimensional parameter space, for which no
optimiser can guarantee the required gap to the true essential supremum.

\paragraph{Feature-level sensitivity.}
To interpret the heatmap in \Cref{fig:bnn_weight_heatmaps_boston_gaussian},
we define the sensitivity of input feature $f$ as the share of Layer~0
normalised sensitivity attributable to its weights,
$\sum_{j\in\mathcal{I}_{L0,f}}(\widehat{S}_j/r_j)/ \sum_{j\in\mathcal{I}_{L0}}(\widehat{S}_j/r_j)$,
where $\mathcal{I}_{L0,f}\subseteq\mathcal{I}_{L0}$ indexes the Layer~0 weights
connected to feature~$f$. Since each feature connects to the same number of
hidden units, its sensitivity is proportional to the average normalised sensitivity
over $\mathcal{I}_{L0,f}$.

\end{document}